\documentclass[aps,prb,reprint,superscriptaddress]{revtex4-2}

\usepackage{graphicx}
\usepackage[range-phrase = {\textendash}, range-units = single, separate-uncertainty=true]{siunitx}
\usepackage{booktabs}
\usepackage{physics}
\usepackage{hyperref}
\usepackage{array}
\usepackage{multirow}
\usepackage{xcolor}
\usepackage[normalem]{ulem}
\usepackage{titlesec}

\titleformat{\subsubsection}[block]
  {\normalfont\normalsize\centering} %
  {\thesubsubsection.}{1em}{}        %

\titlespacing{\subsubsection}
  {0pt}{3.25ex plus 1ex minus .2ex}{1.5ex plus .2ex} %

\renewcommand{\theparagraph}{\alph{paragraph})}

\titleformat{\paragraph}[block]
  {\normalfont\normalsize\itshape} %
  {\theparagraph}{1em}{}

\titlespacing{\paragraph}
  {0pt}{3.25ex plus 1ex minus .2ex}{1ex}

\newcommand{\nohang}{\texorpdfstring{\global\hangindent=0pt\relax}{}}

\newcommand{\ra}[1]{\renewcommand{\arraystretch}{#1}}

\newcommand{\Ndfeb}{\ensuremath{\text{Nd}_2\text{Fe}_{14}\text{B}}}
\newcommand{\BHmax}{\ensuremath{BH_\text{max}}}
\newcommand{\Hext}{\ensuremath{H_\text{ext}}}
\newcommand{\Rcoh}{\ensuremath{R_\text{coh}}}
\newcommand{\Dcoh}{\ensuremath{D_\text{coh}}}

\newcommand{\Rcohsphere}{\ensuremath{R_\text{coh}^\text{sphere}}}
\newcommand{\Rsd}{\ensuremath{R_\text{SD}}}
\newcommand{\mun}{\ensuremath{\mu_0}}
\newcommand{\Aex}{\ensuremath{A_\text{ex}}}

\newcommand{\Bloch}{\ensuremath{\delta_0}}
\newcommand{\Hc}{\ensuremath{H_c}}
\newcommand{\Hctherm}{\ensuremath{H_c^\text{therm}}}
\newcommand{\Vact}{\ensuremath{V_\text{act}}}

\newcommand{\HN}{\ensuremath{H_\text{N}}}
\newcommand{\Ha}{\ensuremath{H_a}}
\newcommand{\Hsw}{\ensuremath{H_\text{sw}}}
\newcommand{\HSW}{\ensuremath{H_\text{sw}^\text{coh}}}
\newcommand{\Hdperp}{\ensuremath{H_{d}^{\perp}}}
\newcommand{\Ku}{\ensuremath{K_u}}
\newcommand{\Kshape}{\ensuremath{K_\text{shape}}}

\newcommand{\kB}{\ensuremath{k_\text{B}}}
\newcommand{\alphaG}{\ensuremath{\alpha_\text{G}}}
\newcommand{\sigmax}{\ensuremath{\sigma_\text{max}}}

\newcommand{\mH}{\ensuremath{\overline{m}(\Hext)}}

\begin{document}

\title{Role of Size and Shape in Reversal of Single Permanent Magnetic Particles}

\author{Juliana Lisik}
\email[Contact author: ]{jbesler@sfu.ca}
\affiliation{Department of Physics, Simon Fraser University, Burnaby, British Columbia, Canada}

\author{Afan Terko}
\affiliation{Department of Physics, Simon Fraser University, Burnaby, British Columbia, Canada}

\author{Thomas Schrefl}
\email[Contact author: ]{thomas.schrefl@donau-uni.ac.at}
\affiliation{Department for Integrated Sensor Systems, University for Continuing Education Krems, Wiener Neustadt, Austria}

\author{Erol Girt}
\email[Contact author: ]{egirt@sfu.ca}
\affiliation{Department of Physics, Simon Fraser University, Burnaby, British Columbia, Canada}

\date{\today}

\begin{abstract}

To establish physical principles for designing magnetic particles, we present a systematic micromagnetic study of magnetization reversal and the coercive field in single \Ndfeb{} particles. We simulate thirteen shapes with volumes corresponding to sphere diameters from \SI{5}{nm} to \SI{1}{\micro m}. We investigate the interplay between particle size, shape, thermally assisted reversal, and uniaxial magnetocrystalline anisotropy, including the often-neglected second anisotropy constant. As particle size increases, reversal evolves from coherent rotation to localized curling in spheroids and to nucleation and expansion in non-ellipsoidal particles. This transition changes the influence of particle geometry: without thermal effects, aspect ratio governs the coercive field at small sizes, whereas roundness becomes increasingly important at larger sizes. The second anisotropy constant substantially increases the coercive field only in non-ellipsoidal particles that reverse by nucleation and expansion. In large particles, the influence of both rounding and the second anisotropy constant on the coercive field can be explained by a single local quantity, the maximum demagnetizing field perpendicular to the easy axis. Thermally assisted reversal, which we study up to \SI{50}{nm}, reduces the coercive field and generally shifts its maximum to larger sizes, where reversal is incoherent. As particles grow, this thermal reduction shrinks for spheroids but persists for non-ellipsoidal particles. We attribute this persistence to localized reversal with an activation volume that grows much more slowly than the particle volume. When thermal effects are included, the second anisotropy constant increases the thermal stability, and thus the coercive field, of all studied particles, not only those that reverse by nucleation and expansion. These results reveal relationships between particle geometry, magnetocrystalline anisotropy, and thermally assisted reversal, providing fundamental guidelines for tailoring magnetization reversal and the coercive field of magnetic particles.

\vspace{1.5ex}
\noindent{\footnotesize\raggedright This article has been submitted to \textit{Physical Review Applied}.\par}
\end{abstract}

\maketitle

\section{Introduction\label{sec:intro}}

Magnetic particles play important roles across a wide range of technologies \cite{puntes2001colloidal}.
In biomedical applications, magnetic nanoparticles are typically used as isolated particles dispersed in fluids for imaging, drug delivery, biosensing, and therapy \cite{krishnan2010biomedical}.
In spintronics, magnetic nanoparticles or nanopillars provide the stable magnetization states needed to store data, while their controlled reversal enables data writing and their response to external fields enables magnetic sensing \cite{bader2010spintronics}.
In permanent magnets, magnetic grains form a bulk magnetic solid, acting collectively to produce a persistent magnetic field that generates forces and torques without requiring an external energy source \cite{kirchmayr1996permanent,fischbacher2018micromagnetics}.
Because of these capabilities, permanent magnets are essential to many modern technologies, ranging from household appliances and electronic devices to clean-energy and energy-efficient systems such as wind turbines and electric vehicle motors \cite{poudyal2013advances,gutfleisch2011magnetic,kirchmayr1996permanent,fischbacher2018micromagnetics,mohapatra2018rare,skokov2018heavy,dirba2023grain,cui2018current,sepehri2011microstructure,coey2011hard}.

A fundamental understanding of single-particle magnetization behaviour is essential for advancing magnetic materials across these applications.
In permanent magnets, for instance, the grain with the lowest nucleation field switches first, and this event can trigger nearby grains to switch due to the accompanying change in stray field \cite{moustafa2025graph,exl2019magnetic}.
Predicting and increasing the nucleation field of individual grains is thus a prerequisite for improving bulk magnetic performance \cite{hono2012strategy}.

Particle size and shape are key factors governing magnetization reversal.
As size increases, particles move from being superparamagnetic to reversing by coherent rotation, and finally to incoherent reversal, such as curling or nucleation and expansion.
Particle shape determines the strength and spatial uniformity of the demagnetizing field inside the particle.
In ellipsoids, for instance, the demagnetizing field is uniform when the particle is uniformly magnetized; curling is favoured above the coherent rotation size.
Non-ellipsoidal shapes, especially those with sharp edges and corners, exhibit highly nonuniform demagnetizing fields even when uniformly magnetized \cite{joseph1965demagnetizing}. These nonuniformities create localized regions of large demagnetizing field that are susceptible to nucleation, which is followed by propagation of a domain wall (i.e., nucleation and expansion).
Therefore, particle size and shape affect not only the magnitude of the coercive field, \Hc{}, but also the reversal mechanism itself.

Previous micromagnetic studies have examined magnetization reversal in a variety of single-particle geometries, including spheroids, dodecahedra, prisms, cylinders, and rounded cylinders \cite{bance2014grain,gong2019multiscale,yi2016micromagnetic,thielsch2013dependence,sepehri2016micromagnetic,fischbacher2018micromagnetics,bance2014micromagnetics,mohapatra2022coercivity,cowburn2000property}.
However, these studies use different material constants, aspect ratios, particle size definitions, simulation procedures, and analysis methods.
This makes direct comparison across studies difficult, and isolating the individual effects of size and shape remains challenging.
It is also not fully understood how size and shape act together with magnetocrystalline anisotropy and thermally assisted reversal to determine the reversal mechanism and coercive field.
In particular, the influence of the second magnetocrystalline anisotropy constant on reversal remains unclear.

In this work, we present a comprehensive finite-element micromagnetic study of the coercive field and reversal mechanisms of single, ideal \Ndfeb{} particles as a function of size and shape.
Although the methodology is broadly applicable to magnetic nanoparticles, we focus on \Ndfeb{} for two reasons.
First, it is the material of choice for commercial high-performance permanent magnets, as it exhibits the largest achieved maximum energy product, \BHmax{} \cite{sagawa1984new,croat1984pr,kirchmayr1996permanent,fischbacher2018micromagnetics,mohapatra2018rare,sepehri2011microstructure,coey2011hard,coey2020perspective}. \BHmax{} quantifies the energy stored in the magnetic field generated by the magnet.
Second, in addition to the first uniaxial magnetocrystalline anisotropy constant $K_1$, it possesses a substantial second uniaxial magnetocrystalline anisotropy constant $K_2$, which allows us to investigate the influence of higher-order anisotropy on reversal behaviour.

We simulate thirteen particle shapes, including spheroids, a dodecahedron, rectangular prisms, rounded rectangular prisms, and cylinders, across volumes corresponding to sphere diameters from \SI{5}{nm} to \SI{1}{\micro m}.
This range spans reversal regimes from coherent rotation to curling and nucleation-and-expansion.
Because all particles are studied using identical material parameters and simulation procedures, direct quantitative comparison is possible.
For every particle, we determine \Hc{} and characterize the reversal mode. This allows us to identify shape and size trends, for which we provide physical explanations. For instance, in the nucleation-and-expansion regime, the transverse demagnetizing field is connected to \Hc{}.

A further contribution of this work is a systematic investigation of the role of $K_2$.
Micromagnetic studies of \Ndfeb{} often neglect $K_2$, yet we show that it can significantly increase \Hc{} for non-ellipsoidal particles in the nucleation-and-expansion regime, especially those with sharp edges and corners.
To understand this effect, we examine the $K_2$-dependent Stoner-Wohlfarth switching field as a function of field angle. Its angular dependence, when combined with the transverse demagnetizing field, helps explain the enhanced coercive field of non-ellipsoidal particles.

We also evaluate the influence of room-temperature thermal effects on \Hc{} through energy-barrier calculations.
Thermally assisted magnetization reversal prevents the coercive field from reaching the Stoner-Wohlfarth limit for a coherently rotating single particle.
This reduction in \Hc{} is strongest for the smallest particles.

Finally, because the accuracy of micromagnetic simulations relies on the parameters used, we perform detailed analyses of the dependence of \Hc{} on Gilbert damping, mesh size, and external field angle, direction, and sweep rate. These analyses provide practical guidance for future studies.

This article is organized as follows.
Section~\ref{sec:theory} reviews the theory underlying the size dependence of magnetization reversal, including the superparamagnetic limit and thermal effects, coherent rotation, curling, nucleation and expansion, and the role of higher-order magnetocrystalline anisotropy.
Section~\ref{sec:methods} describes the particles and micromagnetic simulation methodology, together with the numerical choices and the tests supporting their validity.
Section~\ref{sec:results} presents the results and discussion on how particle size and shape govern \Hc{}, including the associated reversal mechanisms and nucleation sites, the role of the transverse demagnetizing field in explaining these trends, the effects of grain rounding and $K_2$, and the corresponding behaviour under thermally assisted reversal.
Section~\ref{sec:conclusion} summarizes the findings.
Additionally, Appendix~\ref{app:angle} primarily examines the dependence of the switching field on external field angle and direction, Appendix~\ref{app:demag} addresses the calculation of shape anisotropy, Appendix~\ref{app:K2} derives the $K_2$-dependent reversal energy barrier and switching field, and the Time Dependence and Mesh Size Dependence sections of the Supplemental Material~\cite{supplemental} analyze the magnetic-field sweep rate and mesh size, respectively.

\section{Theory\label{sec:theory}}

The magnetization reversal of permanent magnetic particles can be categorized into three size-dependent regimes: superparamagnetism, coherent rotation, and incoherent reversal \cite{mohapatra2022coercivity}.
For each regime, we describe the magnetization reversal with an emphasis on the coercive field (or coercivity), \Hc{}.
\Hc{} is defined as the external magnetic field required to reduce the magnetization along the field direction to zero after the magnetization is saturated in the opposite direction.
Throughout this article, \Hc{} is presented as a positive value.
We first neglect the second magnetocrystalline anisotropy constant, $K_2$, in the theory of magnetization reversal and introduce its effects separately in Sec.~\ref{sec:K2theory}.

\subsection{Superparamagnetism and Thermal Effects}
\label{sec:super}

For a single particle with uniaxial anisotropy whose magnetization rotates coherently, the energy barrier for magnetization reversal in the absence of an external field, $\Delta E_0$, is equal to $\Ku V$, where $\Ku=K_1+\Kshape$ is the uniaxial anisotropy constant (combining magnetocrystalline and shape anisotropy and neglecting $K_2$) and $V$ is the particle volume \cite{coey2010magnetism}.
If the magnetization does not rotate coherently, $\Delta E_0$ is not generally proportional to $V$. For instance, if reversal involves the formation of a domain wall that propagates through the particle, $\Delta E_0$ may instead be approximated by the energy required to form the wall, which is generally proportional to its cross-sectional area \cite{dittrich2002a,bance2015thermal}.

At nonzero temperatures, thermal energy can cause spontaneous fluctuations of the magnetization that can overcome the energy barrier for reversal.
The relaxation time $\tau$ needed to thermally cross an energy barrier of $\Delta E$ is given by the Arrhenius\textendash N\'{e}el law \cite{suess2011calculation,bance2015thermal,neel1949theorie,brown1963thermal},
\begin{equation}
    \tau = \frac{1}{f_0}\exp\left({\frac{\Delta E}{\kB T}}\right),\label{eq:arrhenius}
\end{equation}
where \kB{} is the Boltzmann constant, $T$ is the ambient temperature, and $f_0$ is the attempt frequency. The attempt frequency is often taken to be $f_0=\SI{7.2e10}{Hz}$ for permanent magnets, which, by Eq.~\ref{eq:arrhenius}, means that an energy barrier of $25\kB T$ will be overcome in \SI{1}{s} \cite{fischbacher2017on,mohapatra2022coercivity}.

If a particle has a small enough volume such that $\Delta E_0$ can be overcome by thermal fluctuations in the measurement time, $t_\text{meas}$, the particle is in the superparamagnetic regime \cite{coey2010magnetism, hubert1998magnetic}.
Based on Eq.~\ref{eq:arrhenius}, a common criterion to define this regime is $\Delta E_0\leq25\kB T$ \cite{coey2010magnetism,bean1959superparamagnetism}.
If the criterion is satisfied, the coercive field measured with $t_\text{meas}\geq\SI{1}{s}$ is zero \cite{coey2010magnetism, hubert1998magnetic}.
Setting $\Delta E_0=\Ku V$ to $25 \kB T$ for a coherently rotating \Ndfeb{} sphere at \SI{300}{K} yields a superparamagnetic blocking radius of $R_b = \SI{1.72}{nm}$, below which the measured coercive field is zero for $t_\text{meas}\geq\SI{1}{s}$ \cite{coey2010magnetism}. %

As particle size increases, thermal fluctuations alone cannot overcome $\Delta E_0$. To reverse the magnetization, an external magnetic field \Hext{} must be applied to lower the energy barrier.
Sharrock proposed a simple model expressing that the external field lowers the energy barrier according to \cite{bance2015thermal,sharrock1994time}
\begin{equation}
    \Delta E(\Hext) = \Delta E_0 \left(1 - \frac{\Hext}{\Hc}\right)^{n}.\label{eq:sharrock}
\end{equation}
When $\Hext=\Hc$, the energy barrier is completely eliminated, i.e., $\Delta E(\Hext=\Hc)=0$, meaning that the magnetization reverses even without assistance from thermal energy.
If rotation is coherent and the angle $\alpha$ between \Hext{} and the easy axis of the particle is \SI{0}{\degree}, the exponent $n$ is equal to 2 over the entire \Hext{} range from 0 to \Hc{} \cite{sharrock1994time,weller1999thermal,harrell2001orientation,suess2011calculation}.
Figure~\ref{fig:energybarrier-Hext} in Sec.~\ref{sec:methods-thermal} plots Eq.~\ref{eq:sharrock} for this case.
For coherent rotation and $\alpha\neq\SI{0}{\degree}$, $n$ can deviate significantly from 2 \cite{harrell2001orientation}. %
Moreover, when reversal is incoherent, $n$ generally depends on the magnitude of \Hext{} \cite{harrell2001orientation,bance2015thermal,suess2011calculation,suess2007reliability}; in this case, $\Delta E(\Hext)$ cannot be described by Eq.~\ref{eq:sharrock} with constant $n$.
Even so, $n=1.5$ is commonly used \cite{victora1989predicted}, often for particles reversing by nucleation and expansion \cite{bance2015thermal}, and $n$ typically varies between 1.5 and 2 when measured experimentally \cite{suess2011calculation,skomski2003nanomagnetics}.

When the external field and thermal effects act together to overcome $\Delta E_0$, the external field need only reduce the energy barrier to a threshold where thermal energy can overcome it within the measurement time \cite{bance2015thermal,fischbacher2018micromagnetics,fischbacher2017on}. Therefore, for $t_\text{meas} = \SI{1}{s}$, we define the thermally reduced coercive field, $\Hctherm<\Hc$, as the external field at which $\Delta E(\Hctherm)=25\kB T$ \cite{bance2015thermal,fischbacher2018micromagnetics,fischbacher2017on}.

For coherent rotation with $\alpha=\SI{0}{\degree}$, we can input $\Delta E_0=\Ku V$ and $n=2$ into Eq.~\ref{eq:sharrock} at $\Hext=\Hctherm$, where $\Delta E(\Hctherm)=25\kB T$, to yield
\begin{equation}
    \frac{\Hctherm}{\Hc}=1-\sqrt{\frac{25\kB T}{\Ku V}}, \quad \Ku V \geq 25\kB T.\label{eq:Hctherm-coherent}
\end{equation}
At $\Ku V=25\kB T$, which we used to define the superparamagnetic blocking size, this expression gives $\Hctherm=0$. %
Equation~\ref{eq:Hctherm-coherent} shows that, for a coherently rotating particle, $\Hctherm$ increases from 0 at the superparamagnetic blocking size towards \Hc{} with increasing volume.

For incoherent reversal, however, \Hctherm{} does not necessarily approach \Hc{}. To investigate this, we use the activation volume, $V_\text{act}$, defined by the slope of the energy barrier with respect to the external field \cite{gaunt1986magnetic,bance2015thermally,givord2003the,wernsdorfer1997experimental},
\begin{equation}
    V_\text{act}(\Hext) = -\frac{1}{M_s} \frac{d\Delta E}{d(\mun\Hext)},\label{eq:Vact}
\end{equation}
where $M_s$ is the saturation magnetization.

An equivalent expression for \Vact{} follows from the micromagnetic energy, $E(\mathbf{m}, \Hext) = E_\text{int}(\mathbf{m}) - \mun M_s \Hext \int \mathbf{m}\cdot\hat{\mathbf{H}}_\text{ext}\,dV$ \cite{kronmuller2003micromagnetism,abert2019micromagnetics}, where $\mathbf{m}$ is the normalized magnetization vector field and $\hat{\mathbf{H}}_\text{ext}$ is the unit vector along the external field. The first term is the internal energy $E_\text{int}$, comprising the exchange, magnetocrystalline anisotropy, and magnetostatic energies, and the second term is the Zeeman energy, which contains an integral over the particle volume $V$.
The energy barrier is $\Delta E = E(\mathbf{m}_\text{saddle}) - E(\mathbf{m}_\text{initial})$ \cite{dittrich2002a,weinan2007simplified}, where $\mathbf{m}_\text{initial}$ and $\mathbf{m}_\text{saddle}$ are the relaxed initial and the saddle-point configurations, respectively. Both are stationary points of $E$, i.e., $\delta E/\delta\mathbf{m} = 0$. Therefore, although both configurations change with external field, the total derivative $dE/d(\mun\Hext)$ for each configuration reduces to the partial derivative $\partial E/\partial(\mun\Hext)$. Since $E_\text{int}$ does not depend explicitly on \Hext{}, only the Zeeman energy contributes: $-M_s \int \mathbf{m}\cdot\hat{\mathbf{H}}_\text{ext}\,dV$.
Equation~\ref{eq:Vact} then becomes
\begin{equation}
    V_\text{act}(\Hext) = \int (\mathbf{m}_\text{saddle}-\mathbf{m}_\text{initial})
    \cdot\hat{\mathbf{H}}_\text{ext}\,dV.\label{eq:Vact-moment}
\end{equation}
Thus, \Vact{} is the change in magnetic moment between the initial state and the saddle
point, projected along the external field direction and normalized by $M_s$ \cite{gaunt1986magnetic,toga2020role}.

Equation~\ref{eq:Vact-moment} weights each region of a particle according to its field-projected magnetization change. Consider a particle initially magnetized uniformly along $-\hat{\mathbf{H}}_\text{ext}$ (i.e., $\mathbf{m}_\text{initial}\cdot\hat{\mathbf{H}}_\text{ext} = -1$). If the magnetization at the saddle point has rotated coherently by \SI{90}{\degree}, for example, $\mathbf{m}_\text{saddle}\cdot\hat{\mathbf{H}}_\text{ext} = 0$ and $V_\text{act} = V$. If the saddle-point configuration instead consists of a small reversed region with the rest of the particle largely unchanged, then $V_\text{act} \ll V$. The activation volume may therefore be associated with the initial reversed nucleus \cite{bance2015thermal}, but it should not automatically be interpreted as the physical volume of that nucleus \cite{forster2003energy}.

The activation volume can be directly related to the separation between \Hctherm{} and \Hc{} through Eq.~\ref{eq:Vact}.
Integrating both sides of Eq.~\ref{eq:Vact} from \Hctherm{} (where $\Delta E=25\kB T$) to \Hc{} (where $\Delta E=0$) gives
\begin{equation}
25\kB T = M_s\int_{\mun\Hctherm}^{\mun\Hc} V_\text{act}(\Hext)\,d(\mun \Hext).
\label{eq:Vact-gap}
\end{equation}
Thus, the area under $V_\text{act}(\Hext)$ over this field interval is fixed by the $25\kB T$ barrier. A smaller field-averaged activation volume over the interval consequently requires a larger $\mun\Hc-\mun\Hctherm$ to satisfy Eq.~\ref{eq:Vact-gap} \cite{bance2015thermal,toga2020role}.

\subsection{Coherent Rotation}
\label{sec:coherent}

As particle size increases beyond the superparamagnetic blocking size, the next regime of magnetization reversal is coherent rotation. This regime has the largest \Hc{} if thermal effects are neglected.
The exchange energy density of a magnetic particle is proportional to $1/L^2$, where $L$ is the size, whereas the magnetostatic energy density is independent of size \cite{micromagnetismchapter}. Consequently, the relative contribution of exchange energy increases as particle size decreases, making the formation of nonuniform magnetization energetically less favourable in smaller particles \cite{micromagnetismchapter,fischbacher2018micromagnetics}.
Therefore, in the ideal coherent rotation model, the magnetic moments of a particle remain parallel throughout reversal, expending no exchange energy.

The magnetization reversal of coherently rotating particles follows the Stoner-Wohlfarth model if thermal effects are neglected.
In this model, a uniformly magnetized particle with uniaxial anisotropy has a switching field of \cite{stoner1948a,coey2010magnetism,skomski1999permanent}
\begin{equation}
    \HSW = \Ha[(\cos{\alpha})^{2/3}+(\sin{\alpha})^{2/3}]^{-3/2},\label{eq:HSW}
\end{equation}
where \Ha{} is the anisotropy field and $\alpha$ is the angle between the external magnetic field and the easy axis, defined in the range \qtyrange{0}{90}{\degree}.
On the $M(\Hext)$ curve, which gives the magnetization along the field direction as a function of the field magnitude, the switching field, \Hsw{}, is the external field at which the slope magnitude of $M(\Hext)$ is largest \cite{skomski1999permanent}, whereas \Hc{} is the external field at which $M(\Hext)=0$.
In the Stoner-Wohlfarth model, \Hsw{} and \Hc{} are the same when $\alpha\leq\SI{45}{\degree}$: $\Hc^\text{coh}=\HSW$.
When $\alpha=\SI{0}{\degree}$, Eq.~\ref{eq:HSW} gives $\Hc^\text{coh}=\HSW=\Ha$, the maximum coercive field in the Stoner-Wohlfarth model.
When $\alpha>\SI{45}{\degree}$, however, $\Hc^\text{coh}$ deviates from \HSW{} according to \cite{skomski1999permanent}
\begin{equation}
    \Hc^\text{coh}=\Ha \sin{(2\alpha)}/2.\label{eq:Hcgeq45}
\end{equation}

To use Eq.~\ref{eq:HSW}, one needs the anisotropy field,
\begin{equation}
    \Ha = 2\Ku /(\mun M_s),\label{eq:Ha}
\end{equation}
where the uniaxial anisotropy constant \Ku{} depends on both the magnetocrystalline anisotropy of the material and the shape anisotropy of the particle.
For the particle shapes considered here, whose principal axes are along $x$, $y$, and $z$ with the magnetocrystalline easy axis along $z$, the shape anisotropy constant for coherent rotation from the positive to negative $z$-axis is
\begin{equation}
    \Kshape = \frac{1}{2} \mun M_s^2 (N_\perp - N_z), \quad N_\perp=\min(N_x,N_y), \label{eq:Kshape}
\end{equation}
where $N_x$, $N_y$, and $N_z$ are the demagnetizing factors along the principal axes \cite{mallinson2000damped,kronmuller2003micromagnetism,donahue2002analysis}. $N_\perp$ corresponds to the easiest shape-anisotropy direction perpendicular to $z$, which minimizes the anisotropy energy along the coherent-rotation path. Appendix~\ref{app:demag} derives Eq.~\ref{eq:Kshape} and describes the calculation of the demagnetizing factors.
For example, in a rectangular prism, the principal axes $x$, $y$, and $z$ pass through the center of the particle and are perpendicular to its faces. If the side lengths along $x$, $y$, and $z$ are $a>b>c$, then $N_x<N_y<N_z$, so $N_\perp=N_x$.
When the magnetocrystalline anisotropy is uniaxial with its easy axis along $z$, as for \Ndfeb{} here, $K_1$ and \Kshape{} can simply be added to obtain $\Ku=K_1+\Kshape$. Thus, Eq.~\ref{eq:Ha} becomes $\Ha = 2K_1 /(\mun M_s) + (N_\perp - N_z) M_s$ \cite{mallinson2000damped}.

Stoner and Wohlfarth derived Eq.~\ref{eq:HSW} for prolate spheroids in which the magnetization rotates in the plane containing the external field and the polar (easy) axis, making it a two-dimensional problem \cite{stoner1948a}.
They showed that the same equation applies to a spherical particle with uniaxial magnetocrystalline anisotropy \cite{stoner1948a}.
Donahue and Porter \cite{donahue2002analysis} generalized the Stoner-Wohlfarth model to three dimensions for uniformly magnetized particles of arbitrary shape, allowing an arbitrary external field direction and different demagnetizing factors along all three principal axes.
For all particle shapes considered here, including the non-ellipsoidal ones, Eq.~\ref{eq:HSW} applies when \Hext{} lies in the plane containing the magnetocrystalline easy axis ($z$) and the easiest shape-anisotropy direction perpendicular to it, corresponding to $N_\perp$.
We verified this for coherently rotating particles in Sec.~\ref{sec:Hc} and Appendix~\ref{app:angle}.
When \Hext{} is tilted in a different direction, the three-dimensional model of Donahue and Porter instead applies, which we verified in Appendix~\ref{app:angle} for the rectangular prism.

The maximum particle radius for coherent rotation, \Rcoh{}, can be obtained for a sphere by equating Eq.~\ref{eq:Ha} with the curling nucleation field given by Eq.~\ref{eq:curling} in Sec.~\ref{sec:incoherent}. Using the spherical curling coefficient $c=8.666$ \cite{sellmyer2006advanced}, this gives
\begin{equation}
    \Rcohsphere=\sqrt{\frac{3(8.666)\Aex}{\mun M_s^2}}
    \approx5.099\sqrt{\frac{\Aex}{\mun M_s^2}},\label{eq:Rcoh}
\end{equation}
where \Aex{} is the exchange stiffness and $M_s$ is the saturation magnetization of the material. For room-temperature \Ndfeb{}, $\Aex = \SI{8}{pJ/m}$ and $\mun M_s = \SI{1.61}{T}$ \cite{coey2010magnetism}, yielding $\Rcohsphere=\SI{10.0}{nm}$.
The commonly quoted expression $\Rcohsphere=\sqrt{24\Aex/(\mun M_s^2)}$ uses the approximation $c\approx8$ \cite{coey2010magnetism,skomski1999permanent}.
\Rcoh{} is the size below which the coherent rotation mode initiates reversal rather than an incoherent reversal mode; the subsequent time-dependent trajectory of particles smaller than \Rcoh{} is not required to remain coherent throughout reversal \cite{brown1963micromagnetics,aharoni1986perfect}.

It is important to emphasize the difference between the coherent rotation size, \Rcoh{}, and the single domain size, \Rsd{}.
\Rsd{} is the critical size above which a multi-domain state has lower energy than a single domain state in the absence of an external field \cite{micromagnetismchapter,skomski2008simple,kronmuller2003micromagnetism,kittel1946theory,brown1968the}.
For a sphere with uniaxial magnetocrystalline anisotropy, this radius is $R_\text{SD}^\text{sphere} = 36\sqrt{\Aex K_1}/(\mun M_s^2)$ \cite{sellmyer2006advanced,coey2010magnetism,skomski2008simple,kronmuller2003micromagnetism}, which is \SI{109}{nm} for \Ndfeb{}\textemdash an order of magnitude larger than \Rcohsphere{}.
Crucially, \Rsd{} defines the thermodynamic ground state and does not describe a transition between reversal modes like \Rcoh{} \cite{aharoni1986perfect,micromagnetismchapter,skomski2008simple}.
The multi-domain ground state can be reached if the particle is thermally demagnetized: heated above the Curie temperature and subsequently cooled \cite{skomski2008simple,micromagnetismchapter}.

\subsection{Incoherent Reversal}
\label{sec:incoherent}

Above \Rcoh{}, an incoherent reversal mode has a lower nucleation field than coherent rotation and therefore initiates reversal at a smaller \Hc{}.
A common mode of incoherent magnetization reversal is curling \cite{frei1957critical,aharoni1958magnetization}. Curling expends more exchange energy than coherent rotation, due to the magnetization being nonuniform, but reduces the magnetostatic energy \cite{micromagnetismchapter,coey2010magnetism}. %
For spheroids, the nucleation field for the curling mode is expressed by \cite{skomski2003nanomagnetics,skomski1999permanent,micromagnetismchapter}
\begin{equation}
    \HN^\text{curl} = \frac{2K_1}{\mun M_s} - N_z M_s + \frac{c\Aex}{\mun M_s R^2},\label{eq:curling}
\end{equation}
where $R=R_x=R_y$ is the equatorial radius of the spheroid.
For the ideal single particles considered here, nucleation is followed by reversal without a significant additional increase in external field, so the curling nucleation field closely corresponds to \Hc{}.
For a sphere, $N_z=1/3$ and $c=8.666$. %
For a prolate spheroid (where $R$ is the semi-minor axis), $c\equiv2\pi k$, with $k$ plotted in Ref.~\cite{aharoni1986perfect} for a range of aspect ratios. For the prolate spheroid with an aspect ratio of 3 ($R_z=3R$) simulated in this work, $k\approx1.25$, yielding $c\approx2.5\pi$ \cite{aharoni2000introduction,aharoni1986perfect}.
Ellipsoidal particles typically nucleate by curling for all sizes above \Rcoh{}. Since the last term in Eq.~\ref{eq:curling} approaches 0 as $R$ increases, $\HN^\text{curl}$, and correspondingly \Hc{} for the ideal particles considered here, approaches $2K_1 /(\mun M_s) - N_z M_s$ for large sizes and never decreases below this value. Prolate spheroids can also nucleate by buckling if their semi-major axis exceeds about 4.6 times their semi-minor axis \cite{skomski1999permanent}.

Conversely, non-ellipsoidal particles have a nonuniform demagnetizing field throughout their volume even when uniformly magnetized, leading to a more complicated size dependence of magnetization reversal.
As the reverse field is increased, the metastable magnetic state first becomes unstable to the mode with the smallest nucleation field \cite{brown1963micromagnetics,aharoni1986perfect,zhao2019coercivity}.
For non-ellipsoidal particles above \Rcoh{}, this may be curling, buckling, or another incoherent mode up to a critical size.
Above this size, however, magnetization reversal occurs via the nucleation and subsequent expansion of one or more reversed domains throughout the entire particle \cite{micromagnetismchapter,mohapatra2022coercivity,bance2014grain,sepehri2016micromagnetic}. For particles with sharp edges, the coercive field in the nucleation-and-expansion regime can decrease indefinitely with increasing size.

For particles with sharp edges, the continued decrease in \Hc{} with size in the nucleation-and-expansion regime is driven in part by the size dependence of the local demagnetizing field near these features.
The transverse component of the demagnetizing field (perpendicular to the easy axis), \Hdperp{}, increases toward an ideal sharp edge and becomes singular there \cite{bance2014grain}.
This singularity produces a diverging demagnetizing torque that is balanced by a diverging exchange torque, keeping the magnetization smooth \cite{rave1998corners}.
Nucleation initiates at a distance from a sharp corner or edge on the scale of an exchange length \cite{rave1998corners}.
As the particle grows, this characteristic distance remains approximately fixed, becoming a smaller fraction of the particle dimensions; therefore, the nucleation site becomes relatively closer to the edge.
For uniformly magnetized particles of a given shape, the demagnetizing field is scale invariant: it depends on the relative rather than absolute position within the particle \cite{hubert1998magnetic}.
Consequently, \Hdperp{} is stronger at the nucleation site in larger particles \cite{bance2014grain}. This larger local \Hdperp{} assists magnetization reversal, thereby reducing \Hc{} for larger particles.

Rave et al. \cite{rave1998corners} calculated that, for an infinitely long permanent-magnetic rectangular prism with its easy axis along one of the finite dimensions, the strongest excursion of any magnetic moment occurs approximately one magnetostatic exchange length, $\sqrt{\Aex/(\mun M_s^2/2)}$ (\SI{2.79}{nm} for \Ndfeb{}), from an infinitely long edge perpendicular to the easy axis.
If the external field is applied along the easy axis, the driving force behind nucleation at this distance is the large \Hdperp{}, which tilts the total effective field (the vector sum of the external, demagnetizing, and exchange fields) away from the external field direction \cite{rave1998corners,thielsch2013dependence,bance2014grain}.
Thielsch et al. \cite{thielsch2013dependence} applied the Stoner-Wohlfarth model locally, explaining that a larger tilt angle creates a larger torque on the magnetic moments and thus a smaller \Hc{}.

Bance et al. \cite{bance2014grain} linked the size dependence of \Hc{} directly to that of \Hdperp{} using the analytical demagnetizing field of a uniformly magnetized \Ndfeb{} cube. Evaluating \Hdperp{} at a fixed distance of $1.2\sqrt{\Aex/(\mun M_s^2)}=\SI{2.36}{nm}$ from the center of an edge, they showed that the sharp-edge singularity produces a logarithmic increase in \Hdperp{} with particle size. 
They fit the logarithmic law from Kronm\"uller et al. \cite{kronmuller2003micromagnetism,kronmuller1988analysis},
\begin{equation}
    \Hc=\lambda^* \Ha - \beta\ln{(D/\delta_\text{B})}M_s,\label{eq:log}
\end{equation}
to simulated \Hc{} values for single \Ndfeb{} dodecahedra and cubes and to experimental data for \Ndfeb{} magnets. Here, $\lambda^*$ is an effective microstructural parameter (denoted $\alpha^*$ in Refs.~\cite{kronmuller2003micromagnetism,bance2014grain,kronmuller1988analysis}), $\beta$ is a fitting parameter (denoted $n$ in Ref.~\cite{bance2014grain}), $D$ is the grain size, and $\delta_\text{B}=\pi\sqrt{\Aex/K_1}$ is the Bloch wall width; the slope of $\Hc(\ln D)$ is $-\beta M_s$.
A logarithmic grain-size dependence of coercivity has also been observed experimentally in sintered \Ndfeb{} magnets \cite{ramesh1988magnetization}.
These results support the conclusion that the logarithmic increase in local \Hdperp{} near an edge contributes to the logarithmic decrease in \Hc{} with increasing grain size in the nucleation-and-expansion regime.

By combining the analytical demagnetizing field with the external and exchange fields and comparing the resulting local effective field with the Stoner-Wohlfarth switching field, Bance et al. \cite{bance2014grain} reproduced the coercive fields obtained from micromagnetic simulations of \Ndfeb{} cubes. Fischbacher et al. \cite{fischbacher2018searching} and Exl et al. \cite{exl2019magnetic} extended this approach into the embedded Stoner-Wohlfarth model to predict local switching fields and nucleation sites in multigrain permanent magnets without full micromagnetic simulations. The grains are treated as uniformly magnetized, with evaluation points placed at a fixed distance from their edges. At each external field step, the analytical demagnetizing, exchange, and external fields are combined, and the magnitude and angle of the resulting local effective field are compared with the Stoner-Wohlfarth switching field threshold. The first evaluation point to exceed this threshold identifies the predicted nucleation site and switching field. For a single particle in which nucleation is followed immediately by expansion of the reversed domain, this switching field corresponds to \Hc{}.

When calibrated against micromagnetic simulations, the embedded Stoner-Wohlfarth model can reproduce size-dependent \Hc{} results with substantially lower computational cost and, in most cases, identify the same weakest grains in a magnet as full micromagnetic simulations \cite{fischbacher2018searching,exl2019magnetic,kovacs2023physics}. Its phenomenological parameters include the evaluation distance from the grain edges and a distance parameter entering the exchange field. For cubic \Ndfeb{} particles, Kovacs et al. \cite{kovacs2023physics} obtained an evaluation distance of $1.44\sqrt{\Aex/(\mun M_s^2)}=\SI{2.84}{nm}$ by calibration against full micromagnetic simulations.

\subsection{Higher-Order Magnetocrystalline Anisotropy\label{sec:K2theory}}

We now consider the effect of the second uniaxial magnetocrystalline anisotropy constant, $K_2$, which is commonly neglected in micromagnetic simulations of \Ndfeb{}.
If the second uniaxial magnetocrystalline anisotropy constant, $K_2$, is included, the zero-field energy barrier for coherent rotation changes from $\Delta E_0=\Ku V$ to $(\Ku+K_2)V$ for $K_2>0$, as shown in Appendix~\ref{app:K2}. The superparamagnetic blocking radius therefore decreases. Setting $(\Ku+K_2)V=25\kB T$ yields $R_b^{K_2}\approx\SI{1.65}{nm}$ for a coherently rotating \Ndfeb{} sphere at \SI{300}{K}, corresponding to a diameter of \SI{3.29}{nm}. The inclusion of $K_2$ also changes the field dependence of the coherent-rotation energy barrier. In Appendix~\ref{app:K2}, we derive $\Delta E(\Hext)$ for an external field applied along the easy axis and obtain the corresponding \Hctherm{} from the condition $\Delta E(\Hctherm)=25\kB T$.

When $K_2$ is included, the Stoner-Wohlfarth switching-field expression in Eq.~\ref{eq:HSW} no longer applies. In Appendix~\ref{app:K2}, we apply the parametric construction of Stoner and Wohlfarth to derive the $K_2$-dependent \HSW{} as a function of $\alpha$. For the present work, a relevant result is that, for $K_2\leq K_u/4$, \HSW{} at $\alpha=\SI{0}{\degree}$ is unaffected by $K_2$. This condition is satisfied by room-temperature \Ndfeb{}, where $K_2=\SI{0.65}{MJ/m^3}\approx0.13K_1$ \cite{skomski1999permanent}, for all considered shapes. At nonzero field angles, positive $K_2$ increases \HSW{}, reaching $(2K_u+4K_2)/(\mun M_s)$ at $\alpha=\SI{90}{\degree}$. At $\alpha=\SI{0.01}{\degree}$, which we use in this work, this increase is small. For $K_2>K_u/4$, \HSW{} at $\alpha=\SI{0}{\degree}$ also increases. The calculated $\HSW(\alpha)$ dependence for $K_2\geq0$ agrees with simulations of coherently rotating \Ndfeb{} particles in both the $K_2\leq K_u/4$ and $K_2>\Ku/4$ regimes, as shown in Appendix~\ref{app:K2}. Thus, in the coherent-rotation regime, neglecting $K_2$ is a good approximation only when the magnetic field is applied along or very close to the easy axis and $K_2\leq \Ku/4$; otherwise, $K_2$ increases \HSW{}. As for the curling regime, Ref.~\cite{skomski1999permanent} notes that Eq.~\ref{eq:curling} applies for both zero and nonzero $K_2$. Appendix~\ref{app:K2} also discusses why anisotropy terms beyond $K_2$ can be neglected for \Ndfeb{} at room temperature.

\section{Methodology\label{sec:methods}}

\subsection{Particle Geometry and Material\label{sec:methods-particles}}

\begin{figure*}[tbph]
    \includegraphics[width=1\textwidth]{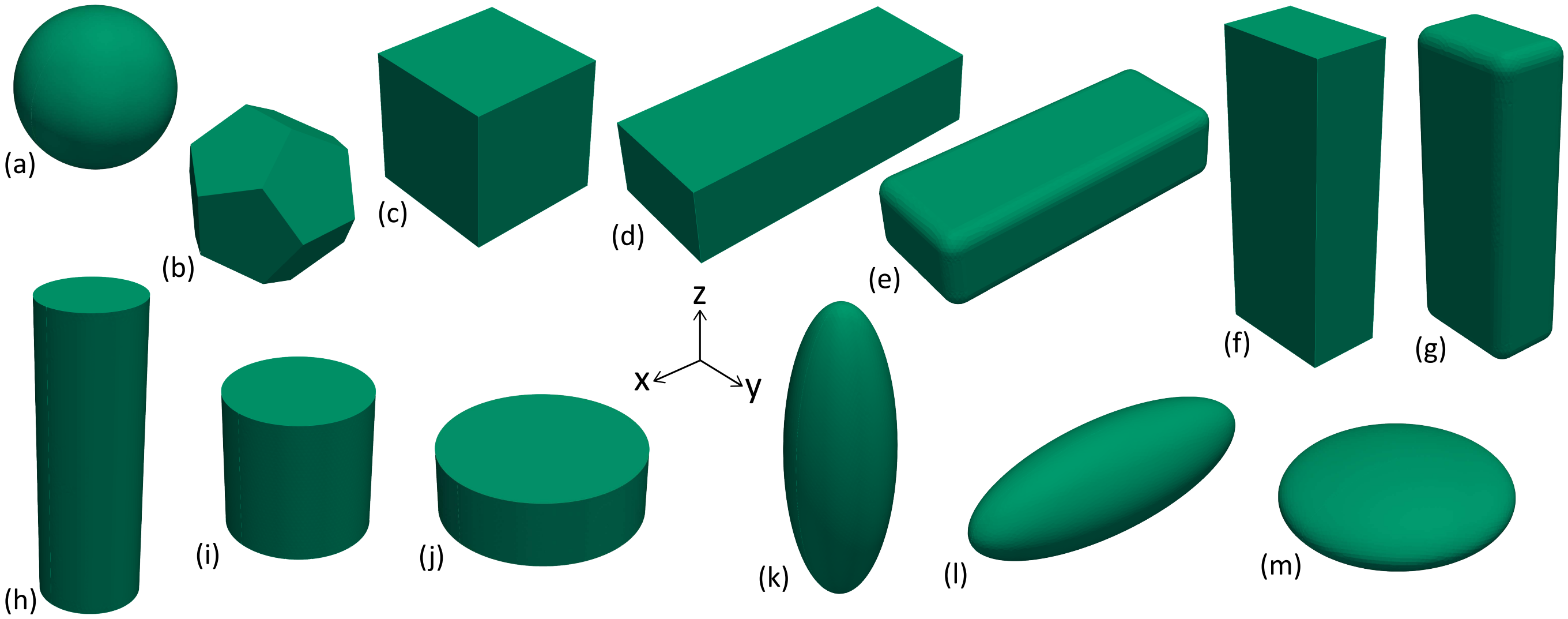}
\caption{Shapes of simulated permanent magnetic particles: (a) sphere, (b) dodecahedron, (c) cube, (d) rectangular prism ($(a,b,c)=(20,8,5)$), (e) rounded rectangular prism, (f) rotated rectangular prism ($(a,b,c)=(5,8,20)$), (g) rounded rotated rectangular prism, (h) elongated cylinder ($h/d=3$), (i) cylinder ($h/d=1$), (j) flattened cylinder ($h/d=1/3$), (k) prolate spheroid ($(a,b,c)=(1,1,3)$), (l) rotated prolate spheroid ($(a,b,c)=(3,1,1)$), and (m) oblate spheroid ($(a,b,c)=(3,3,1)$). The magnetocrystalline easy axis is the $z$-axis.}
    \label{fig:shapes}
\end{figure*}

The magnetization reversal of single \Ndfeb{} particles with the thirteen shapes shown in Fig.~\ref{fig:shapes} was simulated.
We define the particle size as the diameter of a sphere of equivalent volume.
For simulations neglecting thermally assisted reversal, the particle size was varied from \SI{5}{nm} to \SI{1}{\micro m} for each shape, sampling the coherent and incoherent reversal size regimes and the transition between them.
For simulations including thermally assisted reversal, the particle size was varied from 5 to \SI{50}{nm}.

The intrinsic material parameters of room-temperature \Ndfeb{} were taken from literature as $\mun M_s = \SI{1.61}{T}$, $K_1 = \SI{4.9}{MJ/m^3}$, $K_2 = \SI{0.65}{MJ/m^3}$, and $\Aex = \SI{8}{pJ/m}$ \cite{coey2010magnetism,skomski1999permanent}. %
Because these are room-temperature parameters, simulations neglecting thermally assisted reversal still account for the ambient temperature but exclude thermal fluctuations \cite{bance2015thermal}.

The sphere, dodecahedron, and cube were chosen for comparison with theory and previous studies (Sec.~\ref{sec:validation}) and to isolate the effect of introducing corners and edges. The dodecahedron also approximates the polyhedral grains found in commercial \Ndfeb{} magnets \cite{gong2019multiscale}. Cylinders were simulated due to their use in magnetic recording \cite{nolan2007microstructure,hirohata2020review} and sensors \cite{suess2018topologically}, and spheroids, also known as ellipsoids of revolution, were chosen to examine magnetization reversal in particles with a uniform demagnetizing field throughout their volume when uniformly magnetized \cite{fischbacher2018micromagnetics}. For cylinders and spheroids, aspect ratios of 3, 1, and $1/3$ (see Fig.~\ref{fig:shapes}) were used to examine shape-anisotropy effects and permit direct comparison between cylindrical and spheroidal geometries. Previous studies have shown that increasing the aspect ratio along the magnetocrystalline easy axis beyond \qtyrange{3}{5}{} provides no further increase in \Hc{} \cite{mohapatra2022coercivity,fischbacher2018micromagnetics,bance2014micromagnetics,moustafa2024reduced,yi2016micromagnetic,pousthomis2015localized}.

The rectangular prism and rounded rectangular prism were modelled after the platelet-shaped \Ndfeb{} grains studied experimentally by Girt et al. \cite{girt2001coercivity,girt2001optimization} and Crew et al. \cite{crew2002magnetic}. They were magnetically isolated in a paramagnetic Nd matrix and had average dimensions of approximately $100\times40\times\SI{25}{nm}$, with the crystallographic $c$-axis along the shortest dimension. These dimensions provide the aspect ratio and orientation used for the rectangular prism in Fig.~\ref{fig:shapes}(d). To investigate the effect of aspect ratio, we also rotated the shape, yielding the rotated rectangular prism in Fig.~\ref{fig:shapes}(f).
Additionally, motivated by the smooth corners and edges observed experimentally by Girt and Crew et al., we studied the rounded rectangular prism in Fig.~\ref{fig:shapes}(e) and the rounded rotated rectangular prism in Fig.~\ref{fig:shapes}(g). We used a rounding radius of \SI{5}{\%} of the longest edge of the corresponding unrounded prism.
For both rounded prism orientations, we also investigated a wider range of rounding radii for the \SI{50}{nm} size in Sec.~\ref{sec:rounding}.

\begin{table*}\centering
    \ra{1.0}
    \begin{tabular*}{\textwidth}{@{\extracolsep{\fill}} lccccccc }
        \toprule
        Shape Name & Aspect Ratio & $N_\perp$ & $N_z$ & \Kshape{} (MJ/m$^3$) & \Ku{} (MJ/m$^3$) & \mun\Ha{} (T) & \mun\HSW{} (T) \\
        \midrule
        Sphere & & 1/3 & 1/3 & 0 & 4.9 & 7.6491 & 7.6134 \\
        Dodecahedron & & 1/3 & 1/3 & 0 & 4.9 & 7.6491 & 7.6134 \\
        Cube & & 1/3 & 1/3 & 0 & 4.9 & 7.6491 & 7.6134 \\
        Rectangular Prism & $(a,b,c) = (20,8,5)$ & 0.13202 & 0.52774 & -0.40813 & 4.4919 & 7.0120 & 6.9793 \\ %
        Rounded Rect. Prism* & $(a,b,c) = (20,8,5)$ & 0.12993 & 0.52923 & -0.41183 & 4.4882 & 7.0062 & 6.9735 \\ %
        Rotated Rect. Prism & $(a,b,c) = (5,8,20)$ & 0.34024 & 0.13202 & 0.21475 & 5.1147 & 7.9843 & 7.9471 \\ %
        Rounded Rot. Rect. Prism* & $(a,b,c) = (5,8,20)$ & 0.33990 & 0.12990 & 0.21658 & 5.1166 & 7.9872 & 7.9499 \\ %
        Elongated Cylinder & $h/d=3$ & 0.43612 & 0.12777 & 0.31802 & 5.2180 & 8.1455 & 8.1075 \\ %
        Cylinder & $h/d=1$ & 0.34421 & 0.31158 & 0.03366 & 4.9337 & 7.7016 & 7.6657 \\
        Flattened Cylinder & $h/d=1/3$ & 0.21460 & 0.57080 & -0.36737 & 4.5326 & 7.0756 & 7.0426 \\
        Prolate Spheroid & $(a,b,c) = (1,1,3)$ & 0.44565 & 0.10871 & 0.34750 & 5.2475 & 8.1916 & 8.1533 \\
        Rotated Prolate Spheroid & $(a,b,c) = (3,1,1)$ & 0.10871 & 0.44565 & -0.34750 & 4.5525 & 7.1066 & 7.0735 \\
        Oblate Spheroid & $(a,b,c) = (3,3,1)$ & 0.18231 & 0.63539 & -0.46729 & 4.4327 & 6.9196 & 6.8873 \\
        \bottomrule
    \end{tabular*}
    \caption{$N_\perp$, $N_z$, \Kshape{} (Eq.~\ref{eq:Kshape}), \Ku{}, \Ha{} (Eq.~\ref{eq:Ha}), and \HSW{} (Eq.~\ref{eq:HSW} with $\alpha=\SI{0.01}{\degree}$) for magnetization reversal from the positive to negative $z$-axis for \Ndfeb{} particles with the shapes in Fig.~\ref{fig:shapes}.
        Demagnetizing factors were calculated analytically using \texttt{DemagCal} \cite{demagcal} except for shapes marked by *, whose demagnetizing factors were calculated with micromagnetic simulations using \texttt{magnum.pi} (see Appendix~\ref{app:demag}).
        In the aspect ratio column, dimensions $(a,b,c)$ are aligned along the coordinate axes $(x,y,z)$, $h$ is height ($\parallel z$), and $d$ is diameter ($\perp z$).
        The magnetocrystalline anisotropy easy axis is the $z$-axis.
        \label{tab:Kshape}}
\end{table*}

The magnetocrystalline anisotropy easy axis for all particles is the $z$-axis (see Fig.~\ref{fig:shapes}).
\Kshape{} from Eq.~\ref{eq:Kshape} for all shapes along with the corresponding \Ku{} and \Ha{} (Eq.~\ref{eq:Ha}) for magnetization reversal from the positive to negative $z$-axis are shown in Table~\ref{tab:Kshape}.
With the exception of the two rounded prisms, $N_\perp$ and $N_z$ (Table~\ref{tab:Kshape}) were computed using our tool \texttt{DemagCal} \cite{demagcal}, which evaluates demagnetizing factors for a wide range of geometries using analytical solutions where possible and otherwise numerical methods. Appendix~\ref{app:demag} provides further details of the demagnetizing-factor calculations, including the micromagnetic procedure used for the rounded prisms.
In the case of the sphere, dodecahedron, and cube, $N_\perp=N_z$, yielding $\Ku=K_1=\SI{4.9}{MJ/m^3}$.
For the rotated rectangular prism and its rounded counterpart ($(a,b,c)=(5,8,20)$), elongated cylinder ($h/d=3$), cylinder ($h/d=1$), and prolate spheroid ($(a,b,c)=(1,1,3)$), the $z$-axis is the shape anisotropy easy axis, making $\Ku{}>K_1$. The remaining shapes are flattened along the $z$-axis and thus the $z$-axis is the shape anisotropy hard axis, making $\Ku<K_1$.

\subsection{Micromagnetic Simulation\label{sec:methods-micromagnetic}}

This section applies to simulations neglecting thermally assisted reversal. The micromagnetic simulation methodology for those including thermally assisted reversal is discussed in Sec.~\ref{sec:methods-thermal}.

{\textit{Solver and Parameters:}} We used the finite-element micromagnetic simulation code \texttt{magnum.pi} \cite{abert2013magnumfe}, which offers a preconditioned, implicit time integrator with adaptive time stepping to solve the Landau--Lifshitz--Gilbert (LLG) equation \cite{fidler2000micromagnetic,suess2002time,gilbert2004a}.
The deterministic LLG equation was solved without a stochastic thermal field.
To model quasi-static magnetization reversal, the external field was swept slowly relative to the relaxation time of the system \cite{abert2019micromagnetics}.
Most simulations used a Gilbert damping parameter of $\alphaG=1$ to accelerate relaxation, while the more realistic value $\alphaG=0.1$ for \Ndfeb{} \cite{gong2019multiscale} was also studied to examine the influence of stronger precessional dynamics. Precession was retained, so the $\alphaG=1$ simulations are not equivalent to energy minimization; omitting the precession term corresponds to steepest-descent energy minimization \cite{fischbacher2018micromagnetics,abert2019micromagnetics}. At $\alphaG=1$ and the sweep rate used throughout this work, omitting precession changes \Hc{} by less than \SI{0.1}{\%} for the \SI{10}{nm} sphere, as shown in the Time Dependence section of the Supplemental Material~\cite{supplemental}. The effects of damping on \Hc{} and the reversal trajectory are examined in Secs.~\ref{sec:Hc} and \ref{sec:nucsite}, respectively.

{\textit{External Field Sweep:}} Each simulation begins with the particle having uniform magnetization along the positive $z$-axis. A spatially uniform external field \Hext{} is then swept linearly in time toward increasingly negative values at $R=\SI{1.6e6}{T/s}$, equivalent to sweeping a \SI{16}{T} interval in \SI{10}{\micro s}. This rate balances computational cost with adherence to the quasi-static case, keeping \Hc{} within \SI{0.4}{\%} of the slowest completed reference sweep. The Time Dependence section of the Supplemental Material~\cite{supplemental} examines the sweep-rate dependence of \Hc{} for all shapes at representative sizes of 10, 50, and \SI{100}{nm}, and shows how finite sweep time influences magnetization lag and the switching duration of different reversal modes.

For the computationally intensive simulations with $\alphaG=1$, we typically began the sweep approximately \SI{0.2}{T} before the expected \Hc{}. Tests showed that even \SI{0.1}{T} before \Hc{} was usually sufficient for $\alphaG=1$, as $\overline{m_z}>0.99$ at that point for the vast majority of studied particles.
For $\alphaG=0.1$, starting only \SI{0.2}{T} before the true $\mun\Hc$ can yield an artificially high \Hc{}. Thus, for $\alphaG=0.1$, the starting field was moved farther from \Hc{} as necessary until the calculated \Hc{} was independent of the starting field.

{\textit{Data Collection:}} Vector fields of the normalized magnetization, external field, exchange field, demagnetizing field, and magnetocrystalline anisotropy field, as well as the $x$, $y$, and $z$ components of these fields integrated over the particle volume, were recorded throughout reversal.
The data-collection interval was reduced as needed from its typical value of \SI{2.5e-11}{s}, corresponding to a change in $|\mun\Hext|$ of \SI{0.04}{mT}. %

The demagnetization curve is defined as $\mH=\overline{\mathbf{m}}\cdot\hat{\mathbf{H}}_\text{ext}$: the normalized magnetization integrated over the particle volume and projected onto the external field direction. We extracted the coercive field, $\Hc=-\Hext$, at $\mH=0$ and the switching field, $\Hsw=-\Hext$, where $|\dd\mH/\dd\Hext|$ is largest.
To help classify the reversal mode as coherent, quasi-coherent, or incoherent, we extracted the standard deviation of the magnetic moment angles from the vector field data of the magnetization throughout reversal (Sec.~\ref{subsec:transition}).
In the incoherent regime, the vector field data was analyzed to make detailed descriptions of the reversal modes for all particles, e.g., the location of the nucleation site for particles that reverse by nucleation and expansion (Sec.~\ref{subsec:description}).

{\textit{External Field Tilt:}} \Hext{} is applied at $\alpha=\SI{0.01}{\degree}$ from the $z$-axis to avoid numerical artifacts in \Hc{} from exact alignment with the easy axis.
Appendix~\ref{app:angle} examines the dependence of \Hsw{} and \Hc{} on $\alpha$.
For $K_2=0$, Eq.~\ref{eq:HSW} shows that the Stoner-Wohlfarth prediction for coherent rotation, \HSW{}, at $\alpha=\SI{0.01}{\degree}$ is approximately $0.995\Ha$.
For each shape, Table~\ref{tab:Kshape} lists \Ha{} and \HSW{} at $\alpha=\SI{0.01}{\degree}$ for $K_2=0$.
The $K_2$-dependent switching field for coherent rotation is derived in Appendix~\ref{app:K2}. For $K_2=\SI{0.65}{MJ/m^3}$, the value used in the simulations, \HSW{} at $\alpha=\SI{0.01}{\degree}$ for each shape is provided in the Supplemental Material~\cite{supplemental}.
Our simulated \Hc{} values agree with \HSW{} within \SI{0.10}{\%} for coherently rotating particles.

The direction of the \SI{0.01}{\degree} \Hext{} tilt is toward the easiest shape-anisotropy direction perpendicular to the $z$-axis, corresponding to $N_\perp$ in Eq.~\ref{eq:Kshape}.
For coherent rotation, the shape-anisotropy energy favours the plane containing this direction and the $z$-axis, allowing direct comparison with the theoretical \HSW{}.
Appendix~\ref{app:angle} verifies this choice using the rectangular prism, for which \Hext{} is tilted toward the $x$-axis.
With $y$-directed or diagonal field tilts, reversal still initially develops toward the $x$ direction, while the switching field increases in agreement with the three-dimensional model of Donahue and Porter \cite{donahue2002analysis}.
This field orientation does not constrain the subsequent LLG trajectory to remain in that plane.

\subsection{Mesh\label{sec:methods-mesh}}

\texttt{Gmsh} \cite{geuzaine2009gmsh} was used to discretize each particle with an unstructured tetrahedral mesh. The mesh size must be small enough to resolve domain walls and other spatial variations of the magnetization \cite{abert2019micromagnetics,fischbacher2018micromagnetics}. The exchange energy favours parallel alignment of neighbouring magnetic moments and therefore opposes these variations. Its competition with other energy contributions gives rise to characteristic length scales. The stronger the energy competing with exchange, the shorter the characteristic length over which the magnetization can vary. The shortest of these length scales is therefore a natural reference for selecting the mesh size \cite{fischbacher2018micromagnetics,kronmuller2003micromagnetism,hubert1998magnetic}.
In permanent magnetic materials such as \Ndfeb{}, the magnetocrystalline anisotropy energy dominates the magnetostatic energy, making it the strongest energy competing with exchange \cite{kronmuller2003micromagnetism,coey2010magnetism,skomski1999permanent}. The shortest length is then the one defined by this competition, the Bloch wall parameter $\Bloch=\sqrt{\Aex/K_1}=\SI{1.28}{nm}$, which sets the Bloch wall width $\delta_\text{B}=\pi\Bloch$ \cite{hubert1998magnetic,kronmuller2003micromagnetism,skomski2008simple,bance2014grain,fischbacher2018micromagnetics,kovacs2023physics,lewis2013perspectives,zhao2019coercivity}. For comparison, the magnetostatic exchange length, defined by the competition between the exchange and magnetostatic energies, is $\sqrt{\Aex/(\mun M_s^2/2)}$ or $\sqrt{\Aex/(\mun M_s^2)}$, depending on convention (2.79 or \SI{1.97}{nm} for \Ndfeb{}) \cite{coey2010magnetism,hubert1998magnetic,kronmuller2003micromagnetism,bance2014grain,fischbacher2018micromagnetics,kovacs2023physics,rave1998corners,zhao2019coercivity}.
We therefore express the mesh sizes used throughout this work in units of \Bloch{}. These length scales are discussed further in the Mesh Size Dependence section of the Supplemental Material~\cite{supplemental}.

For simulations neglecting thermally assisted reversal, we used \Bloch{} as the baseline mesh size and tested how \Hc{} changes as the mesh size is varied (see the Mesh Size Dependence section of the Supplemental Material~\cite{supplemental}). For the \SI{5}{nm} particles, \Bloch{} yields \Hc{} within \SI{0.95}{\%} of the Stoner-Wohlfarth prediction, \HSW{}, and refining the mesh to $0.2\Bloch$ reduces this error to \SI{0.10}{\%}. For the \SI{50}{nm} particles, reducing the mesh size from \Bloch{} to $0.5\Bloch$ changes \Hc{} by no more than \SI{0.07}{\%}, while increasing memory usage fourfold and simulation time by more than a factor of 100. Unless specified otherwise, we balanced accuracy and computational efficiency by using a mesh size of $0.2\Bloch$ for 5 and \SI{6}{nm} particles, $0.5\Bloch$ for sizes up to \SI{15}{nm}, and \Bloch{} for sizes up to \SI{100}{nm}.

For the 200, 500, and \SI{1000}{nm} particles, a uniform mesh of size \Bloch{} was not computationally feasible. We therefore used coarser uniform meshes of $2\Bloch$, $5\Bloch$, and $8\Bloch$, respectively, as well as graded meshes following Fischbacher et al. \cite{fischbacher2018micromagnetics}.
The graded meshes have a mesh size of \Bloch{} at the surface, where nucleation generally occurs, and coarsen toward the interior according to $\Bloch a^k$, where $k$ is the number of elements from the surface and $a$ is the mesh expansion factor ($a=1$ gives a uniform mesh) \cite{fischbacher2018micromagnetics}.
The graded meshes used expansion factors of $a=1.13$, 1.39, and 1.57 for the 200, 500, and \SI{1000}{nm} particles, respectively. A controlled comparison at \SI{100}{nm} shows that increasing $a$ from 1 to 1.57 changes \Hc{} by at most \SI{0.21}{\%}, whereas increasing a uniform mesh from \Bloch{} to $8\Bloch$ changes \Hc{} by up to \SI{1.2}{\%}, suggesting that grading provides more accurate results than simply increasing the uniform mesh size. For the 200, 500, and \SI{1000}{nm} particles, \Hc{} using the graded and uniform meshes differs by at most \SI{0.23}{\%}, \SI{1.0}{\%}, and \SI{2.0}{\%}, respectively. Where the two mesh strategies give distinguishable results, both are included in the article. Details of the graded-mesh construction and the large-particle convergence tests are provided in the Mesh Size Dependence section of the Supplemental Material~\cite{supplemental}.
We also simulated a \SI{700}{nm} cube with a uniform mesh of size $5\Bloch$, the same as the \SI{500}{nm} uniform mesh, to narrow the size range of its corner-to-edge nucleation site shift (Sec.~\ref{subsec:nucsiteshift}).

For simulations including thermally assisted reversal (\qtyrange{5}{50}{nm}), a mesh size of $0.2\Bloch$ was not computationally feasible for the \SI{5}{nm} particles, so $0.5\Bloch$ was used. Similarly, for the 40 and \SI{50}{nm} particles, we used graded meshes with expansion factors of $a=1.2$ and 1.4, respectively.

\subsection{Transverse Demagnetizing Field Analysis\label{sec:methods-demag}}

We define the transverse demagnetizing field as the component of the demagnetizing field perpendicular to the magnetocrystalline easy axis ($z$-axis), $\Hdperp=\sqrt{(H_d^x)^2+(H_d^y)^2}$. To compare the maximum near-surface \Hdperp{} among particles in Secs.~\ref{sec:Hdperp}--\ref{sec:K2}, we computed the demagnetizing field throughout each particle at $\Hext=0$ after decreasing \Hext{} from positive saturation.
We chose $\Hext=0$ rather than a field closer to nucleation because, over much of the demagnetization curve from positive to negative \Hext{}, the demagnetizing field changes only gradually, as observed both in our simulations and by Thielsch et al. \cite{thielsch2013dependence}. Shortly before nucleation, however, the nonuniformity of the magnetization and demagnetizing field increases abruptly, to a degree that depends on particle shape \cite{rave1998corners,thielsch2013dependence,usov1994flower}.
Consequently, comparisons near nucleation would be highly sensitive to the choice of external field, whereas $\Hext=0$ provides comparable magnetic states.

For particles in the range \qtyrange{50}{1000}{nm} (volumes of \SI{6.5e4}{} to \SI{5.2e8}{nm^3}), we evaluated \Hdperp{} at points located \SI{2.79\pm0.50}{nm} inside the particle surface. This depth, one magnetostatic exchange length $\sqrt{\Aex/(\mun M_s^2/2)}$, was motivated by the nucleation distance from a sharp edge found by Rave et al. \cite{rave1998corners} and by the comparable evaluation distances used in the embedded Stoner-Wohlfarth model \cite{bance2014grain,kovacs2023physics} (Sec.~\ref{sec:incoherent}).
At each evaluation point, \Hdperp{} was averaged over \SI{1000}{nm^3} of particle material, a volume large enough to give a robust average over many mesh elements but small enough to capture the local demagnetizing field at that point.
Each \SI{1000}{nm^3} region was built by progressively adding the mesh elements nearest to the evaluation point. Because the evaluation points are close to the surface, each averaging region extends to the surface.

The near-surface evaluation points were sampled at approximate intervals of \SI{10}{nm}, and the largest volume-averaged \Hdperp{} value and its corresponding evaluation point were retained. The code used for this extraction was written with the assistance of GitHub Copilot (Claude Opus 4.5) and verified against separate calculations in ParaView for the \SI{200}{nm} cube and rounded rectangular prism. Sensitivity tests using averaging volumes of \SI{250}{nm^3}, \SI{500}{nm^3}, and \SI{2000}{nm^3}, as well as extending the search throughout the entire particle volume instead of along the surface, preserved the qualitative shape-family ordering and size-dependent trends reported in Secs.~\ref{sec:Hdperp}--\ref{sec:K2}. As a consistency check, a comparison with \Hdperp{} evaluated immediately before nucleation for representative particles is also given in Sec.~\ref{sec:Hdperp}.

\subsection{Thermal Reversal and Activation Volume\label{sec:methods-thermal}}

In order to calculate the thermally-reduced coercive field, \Hctherm{}, at \SI{300}{K} for Sec.~\ref{sec:thermal}, we followed the energy-barrier approach of Bance et al. \cite{bance2015thermal,bance2015thermally}, implemented using the string method in \texttt{magnum.pi} \cite{abert2013magnumfe}. For the 5, 10, 20, 30, 40, and \SI{50}{nm} particles of all shapes, we calculated the energy barrier for magnetization reversal as a function of external magnetic field, $\Delta E(\Hext)$, and linearly interpolated between the nearest two $\Delta E(\Hext)$ data points to obtain \Hctherm{} from $\Delta E=25\kB T$ at $T=\SI{300}{K}$ (Sec.~\ref{sec:super}). %

\Hext{} was applied at the angle described above and sampled from 0 to $0.95\Hc$ in steps of $0.05\Hc$. At each external field, endpoint configurations were obtained by relaxing magnetization states initialized along the $+z$ and $-z$ directions. The string method represents the reversal path by a string of magnetization configurations, or images \cite{e2002string,weinan2007simplified,abert2019micromagnetics}. With the endpoints held fixed, the intermediate images underwent precession-free micromagnetic relaxation toward a minimum-energy path and were redistributed along the path using cubic interpolation \cite{weinan2007simplified,abert2019micromagnetics}. The energy barrier was calculated as $\Delta E=\max_s[E(s)]-E_\mathrm{initial}$, where $s$ denotes the image along the converged path, $\max_s[E(s)]$ is the energy of the highest-energy image, which approximates the saddle-point configuration, and $E_\mathrm{initial}$ is the energy of the initial relaxed endpoint.

\begin{figure}[t]
    \includegraphics[width=0.48\textwidth]{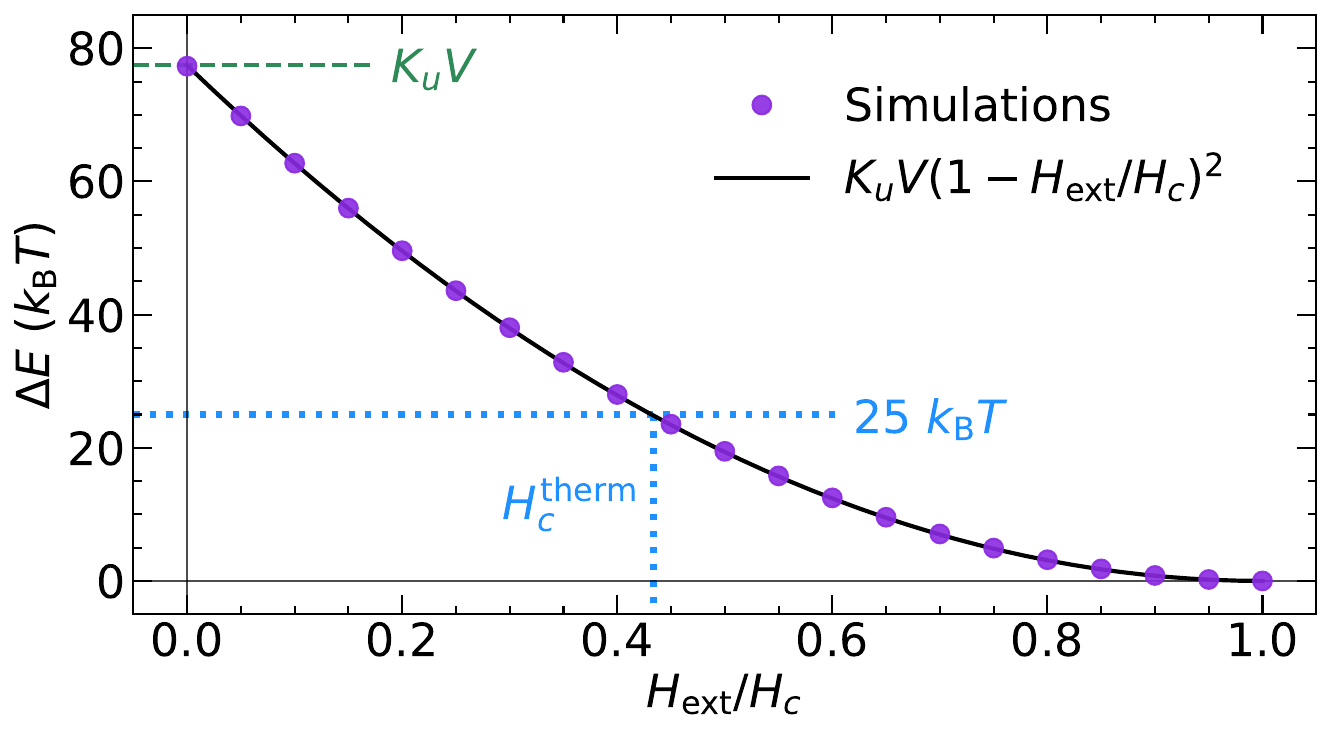}
    \caption{Simulated energy barrier for magnetization reversal, $\Delta E$, as a function of external magnetic field, \Hext{}, of a coherently rotating \SI{5}{nm} \Ndfeb{} cube with $K_2=0$ and $K_u V = 77\kB T$ at $T=\SI{300}{K}$. \Hext{} is plotted as a fraction of \Hc{}, and the angle between \Hext{} and the easy axis is $\alpha=\SI{0.01}{\degree}$. \Hctherm{} is interpolated from the simulations at $\Delta E=25\kB T$. The theoretical $\Delta E(\Hext)=K_u V(1-\Hext/H_c)^2$ for the case of coherent rotation and $\alpha=\SI{0}{\degree}$ (Eq.~\ref{eq:sharrock}) is also plotted.
    }
    \label{fig:energybarrier-Hext}
\end{figure}

For each particle, we performed three sequences of string calculations: one with increasing field ($\Hext=0$ to $0.95\Hc$) and two with decreasing field ($0.95\Hc$ to 0).
At each field, a string calculation consisting of 100 images was performed to find a minimum-energy path.
The increasing-field sequence began at $\Hext=0$ from a string obtained by linear interpolation between the relaxed endpoints, corresponding to coherent rotation. The two decreasing-field sequences began at $\Hext=0.95\Hc$, one from a linearly interpolated string and the other from a string constructed from magnetization snapshots of a precession-free LLG simulation at \Hc{}, spanning approximately $\overline{m_z}=0.99$ to $-0.99$.
Subsequently, in each sequence, the minimum-energy path found at each field was used as the initial guess for the next.
$\Delta E(\Hext)$ was constructed from the lowest energy barrier among the three sequences at each field.

Figure~\ref{fig:energybarrier-Hext} shows $\Delta E(\Hext)$ for a \SI{5}{nm} \Ndfeb{} cube whose minimum-energy reversal path is coherent rotation throughout the field range. Consequently, $\Delta E_0$ agrees with $\Ku V$. Because rotation is coherent and $\alpha$ is near zero, Eq.~\ref{eq:sharrock} with $n=2$ also describes the simulated $\Delta E(\Hext)$ over the field range from 0 to \Hc{}.

To investigate the persistent separation between \Hctherm{} and \Hc{} with increasing size for non-ellipsoidal particles, we evaluated the activation volume, $V_\text{act}$, for the rectangular prism and flattened cylinder at all six sizes and with $K_2=0$.
We used two methods: the local slope of $\Delta E(\Hext)$ near \Hctherm{} (Eq.~\ref{eq:Vact}) and the magnetization change between the initial and saddle-point configurations (Eq.~\ref{eq:Vact-moment}).

The local-slope method used a linear fit to the four $\Delta E(\Hext)$ points closest to the $25\kB T$ crossing. Linear and quadratic fits using up to five nearby points gave no qualitative difference in the results; the range of \Vact{} obtained from these fits is shown in Fig.~\ref{fig:Vact}.
The magnetization change estimate was evaluated from the initial and saddle-point configurations of a separate string calculation performed at the interpolated \Hctherm{} using 100 images. The simulations use a tetrahedral finite-element mesh with the normalized magnetization stored at each mesh vertex. For each tetrahedron, $\mathbf{m}_\text{saddle}-\mathbf{m}_\text{initial}$ was evaluated at its four vertices and averaged, projected onto the external field direction, and multiplied by the tetrahedron volume. The contributions from all tetrahedra were then summed to evaluate the volume integral in Eq.~\ref{eq:Vact-moment}. Because the finite-element magnetization is represented as a piecewise-linear field within each tetrahedron \cite{abert2019micromagnetics}, this procedure evaluates the volume integral exactly.
Although the two expressions are mathematically equivalent (Sec.~\ref{sec:super}), the barrier-slope estimate uses the energy barriers from the string calculations in field steps of $0.05\Hc$, whereas the magnetization-change estimate uses the magnetization configurations from a separate string calculation at \Hctherm{}, so the two may not agree exactly.

\begin{figure*}[tbph]
    \includegraphics[width=\textwidth]{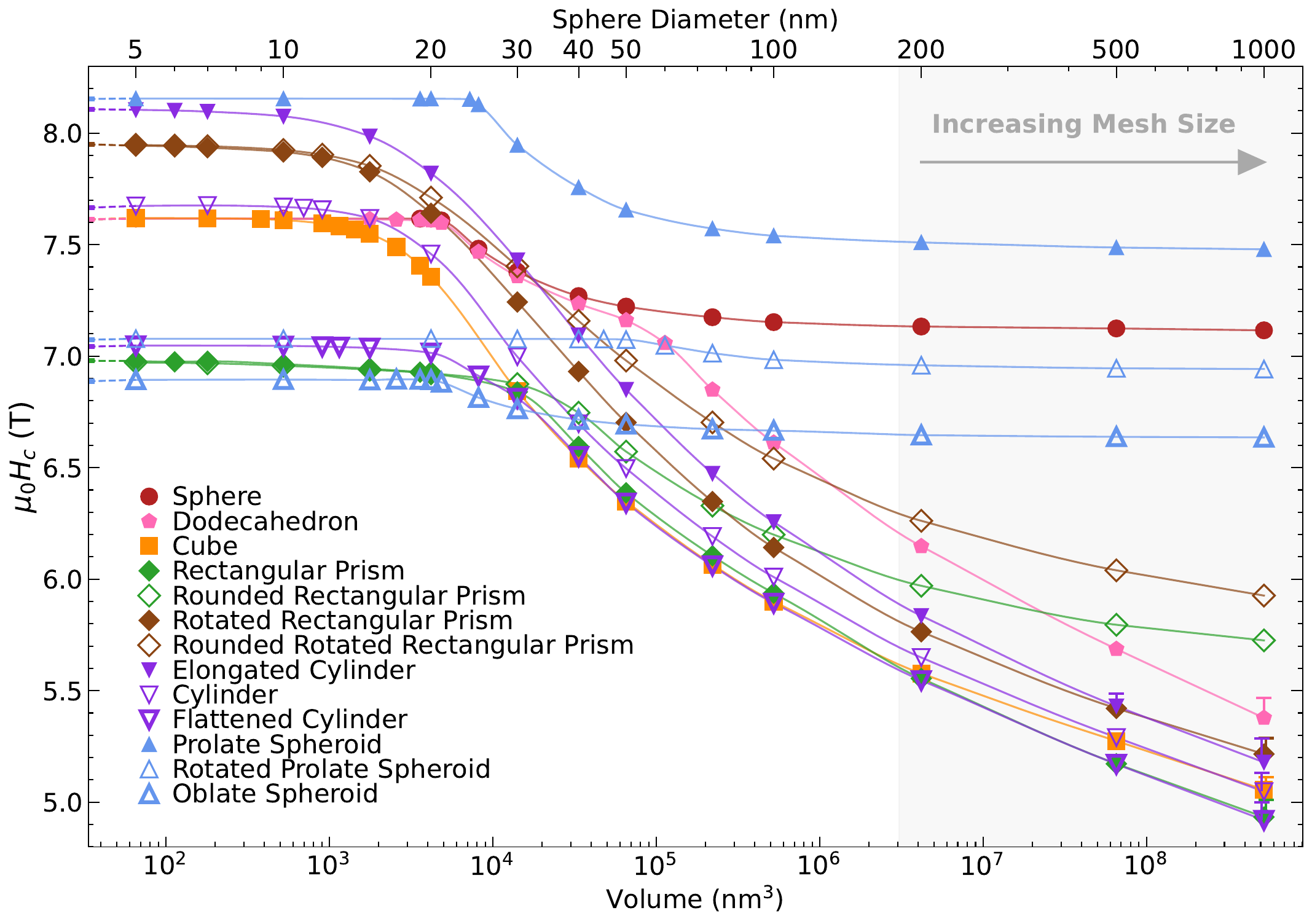}
    \caption{Simulated coercive field of single \Ndfeb{} particles as a function of volume (bottom axis) and diameter of a sphere with the respective volume (top axis), both on logarithmic scales, for each shape in Fig.~\ref{fig:shapes}.
        Dashed lines extend from the leftmost data point of each shape to the Stoner-Wohlfarth switching field, $\mun\HSW$ (Table~\ref{tab:Kshape}), on the $y$-axis.
        Solid curves connecting data points are guides for the eye.
        Sizes of 200, 500, and \SI{1000}{nm} (shaded region) use graded meshes with expansion factors $a=1.13$, 1.39, and 1.57, respectively. Error bars indicate the coercive field obtained instead with uniform meshes of size $2\Bloch$, $5\Bloch$, and $8\Bloch$, respectively; where no error bar is visible, the two results agree to within the marker size.
    }
    \label{fig:HcVSsize}
\end{figure*}

\section{Results and Discussion\label{sec:results}}

\subsection{Coercive Field as a Function of Particle Size and Shape}
\label{sec:Hc}

We first analyze the coercive field and magnetization reversal mechanisms as a function of particle size and shape with $K_2=0$ and without thermally assisted reversal, for damping parameters of $\alphaG=1$ and 0.1 (Secs.~\ref{sec:Hc}\textendash\ref{sec:rounding}).
These sections examine the size and shape dependence of \Hc{} (Sec.~\ref{sec:Hc}), validate the simulations against theoretical models and previous work (Sec.~\ref{sec:validation}), characterize the transition from coherent to incoherent reversal and the resulting reversal mechanisms (Sec.~\ref{sec:nucsite}), investigate the role of the transverse demagnetizing field (Sec.~\ref{sec:Hdperp}), and examine the effect of rounding corners and edges (Sec.~\ref{sec:rounding}).
Section~\ref{sec:K2} examines the increase in coercive field and minor changes to magnetization reversal when $K_2$ is included, while Sec.~\ref{sec:thermal} presents the coercive field with thermally assisted reversal at room temperature, both with and without $K_2$.

Figure~\ref{fig:HcVSsize} shows the coercive field, \Hc{}, as a function of particle size and shape, obtained from simulated \mH{} data.
For all particles, \Hc{}, where $\mH=0$, and the switching field, \Hsw{}, where $|\dd\mH/\dd\Hext|$ is largest, agree within \SI{0.003}{\%}. This follows from the angle between the easy axis and the external field being \SI{0.01}{\degree}.
Additionally, the field at which the first magnetic moments reverse ($\mathbf{m}\cdot\hat{\mathbf{H}}_\text{ext}<0$) is at most \SI{0.006}{\%} smaller than \Hc{}, indicating that reversal proceeds unimpeded once nucleation occurs.
Throughout this work, we use \Hc{} as the primary reversal field.
Figure~\ref{fig:HcVSsize} was obtained using a damping parameter of $\alphaG=1$, which promotes rapid relaxation. Because damping influences the magnetization dynamics and therefore the reversal mechanisms (Sec.~\ref{subsec:description}), the simulations in this work were also performed with $\alphaG=0.1$. As expected, this has a negligible effect on \Hc{} and \Hsw{} for all shapes and sizes; details are provided in the Supplemental Material~\cite{supplemental}.

The dashed lines attached to the leftmost data point for each shape in Fig.~\ref{fig:HcVSsize} extend to the Stoner-Wohlfarth switching field, $\mun\HSW$, plotted on the vertical axis and tabulated in Table~\ref{tab:Kshape}.
The coercive field of all \SI{5}{nm} particles agrees with $\mun\HSW$ to within \SI{0.10}{\%}. %
Here, we define the coherent rotation size, \Dcoh{}, from the coercive field data as the size at which \Hc{} begins to decrease from \HSW{}.
This definition does not necessarily coincide with the size at which the reversal mechanism first becomes incoherent; the two are compared in Sec.~\ref{subsec:transition}.
\Dcoh{} from the \Hc{} data for the sphere agrees with the theoretical value of \SI{20.1}{nm} for a sphere from Eq.~\ref{eq:Rcoh}.

Starting at \Dcoh{}, \Hc{} of the four spheroids initially decreases with size and then approaches a constant value. %
This is the expected behaviour for ellipsoidal particles in the curling regime. As explained in Sec.~\ref{sec:incoherent}, $\HN^\text{curl}$ in Eq.~\ref{eq:curling} approaches $2K_1/(\mun M_s)-N_z M_s$ as particle size increases, and the simulated \Hc{} of the spheroids approaches the same limit. Notably, the sphere continues to follow Eq.~\ref{eq:curling} up to \SI{1000}{nm}, with no change in behaviour at the single-domain size, which is \SI{218}{nm} for the diameter of a \Ndfeb{} sphere (Sec.~\ref{sec:coherent}).
In contrast to the spheroids, starting at \Dcoh{}, \Hc{} of the non-ellipsoidal particles continues to decrease throughout the simulated size range, consistent with reversal in the nucleation-and-expansion regime.
The approximately logarithmic \Hc{} dependence of these particles for large sizes is quantified in Sec.~\ref{sec:validation}.
\Hc{} of the dodecahedron lies between these two behaviours. Up to approximately \SI{40}{nm}, it is very similar to that of the sphere, after which it decreases more rapidly with increasing size. Thus, its coercive-field dependence evolves from sphere-like behaviour at smaller sizes toward the nucleation-and-expansion behaviour of non-ellipsoidal particles at larger sizes.
The reversal mechanisms of all shapes are examined directly in Sec.~\ref{sec:nucsite}.

Figure~\ref{fig:HcVSsize} reveals a change in the influence of particle geometry on \Hc{} as size increases.
In the small-size regime, the ordering of \Hc{} is governed primarily by aspect ratio through the shape anisotropy, \Kshape{}.
Particles elongated along the magnetocrystalline anisotropy easy axis (rotated rectangular prism and its rounded counterpart, elongated cylinder, and prolate spheroid) have the largest \Hc{}, while particles flattened along the easy axis (rectangular prism and its rounded counterpart, flattened cylinder, and rotated prolate and oblate spheroids) have the smallest \Hc{}.
The sphere, dodecahedron, cube, and cylinder, which are equiaxed and thus have \Kshape{} equal or close to zero, have intermediate \Hc{}.
Although \Kshape{} is closely associated with aspect ratio, its exact value is determined by the demagnetizing factors of the shape; consequently, particles with the same aspect ratio do not necessarily have the same \Kshape{}.

\begin{figure}[tbph]
    \includegraphics[width=0.48\textwidth]{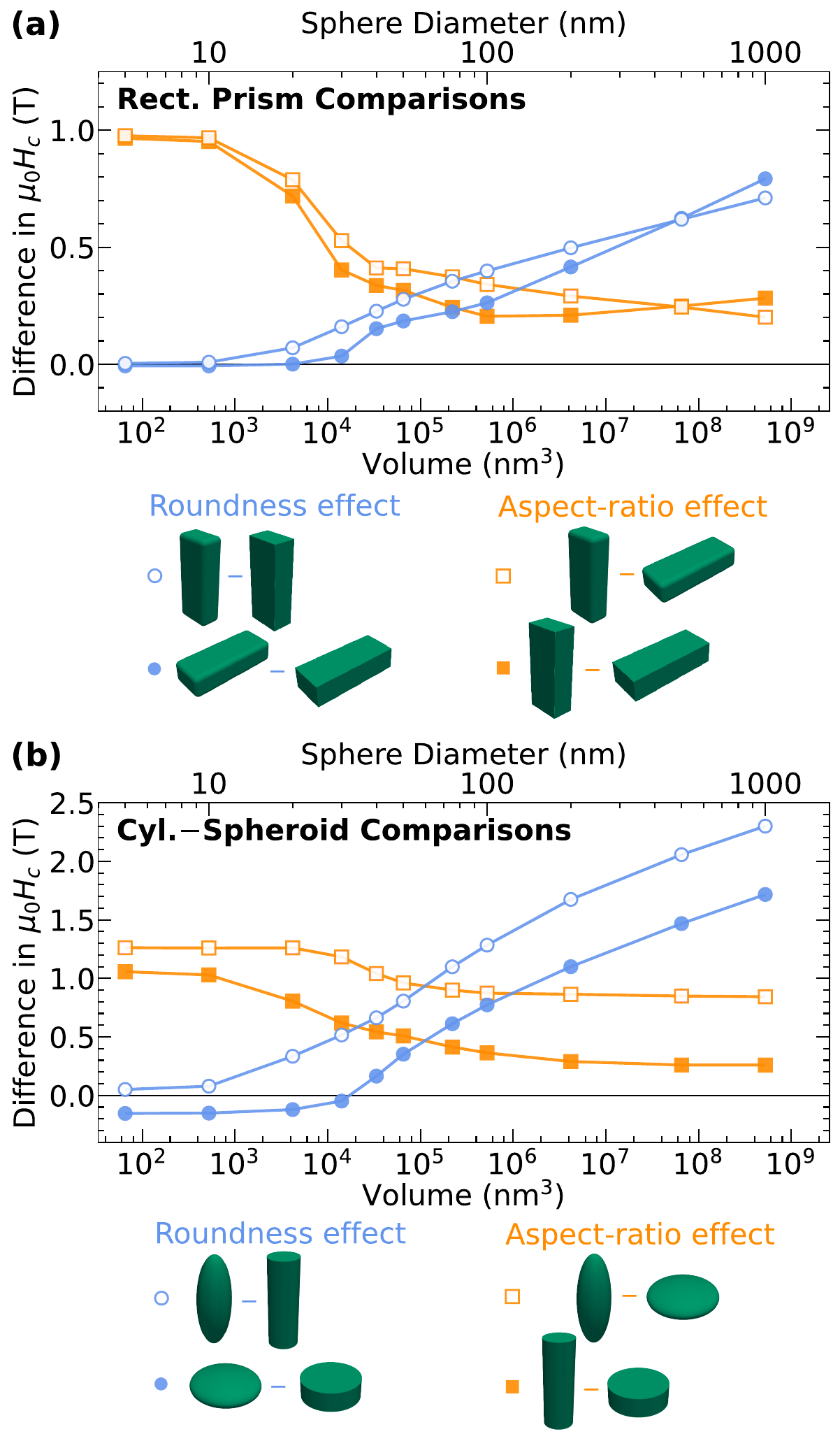}
    \caption{
Effects of aspect ratio and roundness on the coercive field as a function of particle size for (a) rectangular prisms and (b) cylinders and spheroids. Each curve shows the difference in $\mun\Hc$ between two shapes, pictured below each panel. Blue circles show the roundness effect: rounder shape minus sharper shape, plotted for two aspect ratios (open and filled circles). Orange squares show the aspect-ratio effect: shape elongated along the easy axis ($z$) minus shape flattened along it, plotted for two levels of roundness (open and filled squares).
\label{fig:aspectANDrounding}}
\end{figure}

As particle size increases, an organization of \Hc{} based on roundness becomes increasingly apparent.
The smooth spheroids maintain the largest \Hc{}, the rounded rectangular prisms come next, followed by the dodecahedron, and the sharp rectangular prisms and cylinders have the smallest values.
Aspect ratio nevertheless continues to produce variations within individual shape families.

To isolate the effects of aspect ratio and roundness, Fig.~\ref{fig:aspectANDrounding} plots the difference in $\mun\Hc$ between pairs of particles that differ only in aspect ratio or only in roundness; each pair is pictured in the figure.
For the rectangular prisms in Fig.~\ref{fig:aspectANDrounding}(a), the aspect-ratio effect is $\mun\Hc$ of the rotated rectangular prism (elongated along the easy axis, $z$), minus that of the rectangular prism (flattened along the easy axis), as well as the difference for their rounded versions.
The roundness effect is $\mun\Hc$ of the rounded rectangular prism minus that of the rectangular prism, as well as the difference for their rotated versions.
At small sizes, elongating the particle increases $\mun\Hc$ significantly, whereas rounding it has a much smaller effect.
With increasing size, the aspect-ratio effect decreases from approximately \SI{1}{T} at \SI{5}{nm} to \qtyrange{0.2}{0.3}{T} at \SI{1000}{nm}.
The roundness effect, however, increases from nearly zero at \SI{5}{nm} to \qtyrange{0.7}{0.8}{T} at \SI{1000}{nm}.
Thus, the roundness effect becomes more important than the aspect-ratio effect as particle size increases.

In Fig.~\ref{fig:aspectANDrounding}(b), the aspect-ratio effect for spheroids is given by $\mun\Hc$ of the prolate minus the oblate spheroid, and this effect for cylinders is given by $\mun\Hc$ of the elongated minus the flattened cylinder.
The roundness effect is $\mun\Hc$ of a spheroid minus that of a cylinder with the same aspect ratio, for aspect ratios of 3 and $1/3$.
As with the rectangular prisms, aspect ratio is more important at small sizes, whereas roundness is more important at large sizes.
From 5 to \SI{1000}{nm}, the aspect-ratio effect decreases from approximately \SI{1}{T} to \SI{0.25}{T} for the cylinders but only from 1.3 to \SI{0.85}{T} for the spheroids.
The larger aspect-ratio effect for the spheroids at large sizes is consistent with their \Hc{} following the curling nucleation field in Eq.~\ref{eq:curling}, which depends on the demagnetizing factor $N_z$.
At the smallest sizes, the roundness effect is small and can be either positive or negative, as a cylinder and spheroid with the same aspect ratio have different \Kshape{} and therefore different \HSW{} values (Table~\ref{tab:Kshape}).
At \SI{1000}{nm}, however, replacing a cylinder with a spheroid of the same aspect ratio increases $\mun\Hc$ by \qtyrange{1.7}{2.3}{T}.

Together, Figs.~\ref{fig:HcVSsize} and~\ref{fig:aspectANDrounding} show that the relative importance of aspect ratio and roundness on \Hc{} changes with size.
In the small-size regime, \Hc{} is governed primarily by shape anisotropy and therefore depends strongly on aspect ratio.
With increasing size, the ordering of \Hc{} becomes increasingly dominated by roundness, although aspect ratio remains a secondary source of variation within shape families and remains particularly important for spheroids.
The origin of the increasing influence of roundness is examined in Sec.~\ref{sec:Hdperp}.
Ott et al. similarly found that \Hc{} of magnetic nanowires is influenced more strongly by the shape of the nanowire ends than by aspect ratio \cite{ott2009effects}.

\subsection{Validation against Theory and Previous Simulations}
\label{sec:validation}

\begin{figure}[tbph]
    \includegraphics[width=0.48\textwidth]{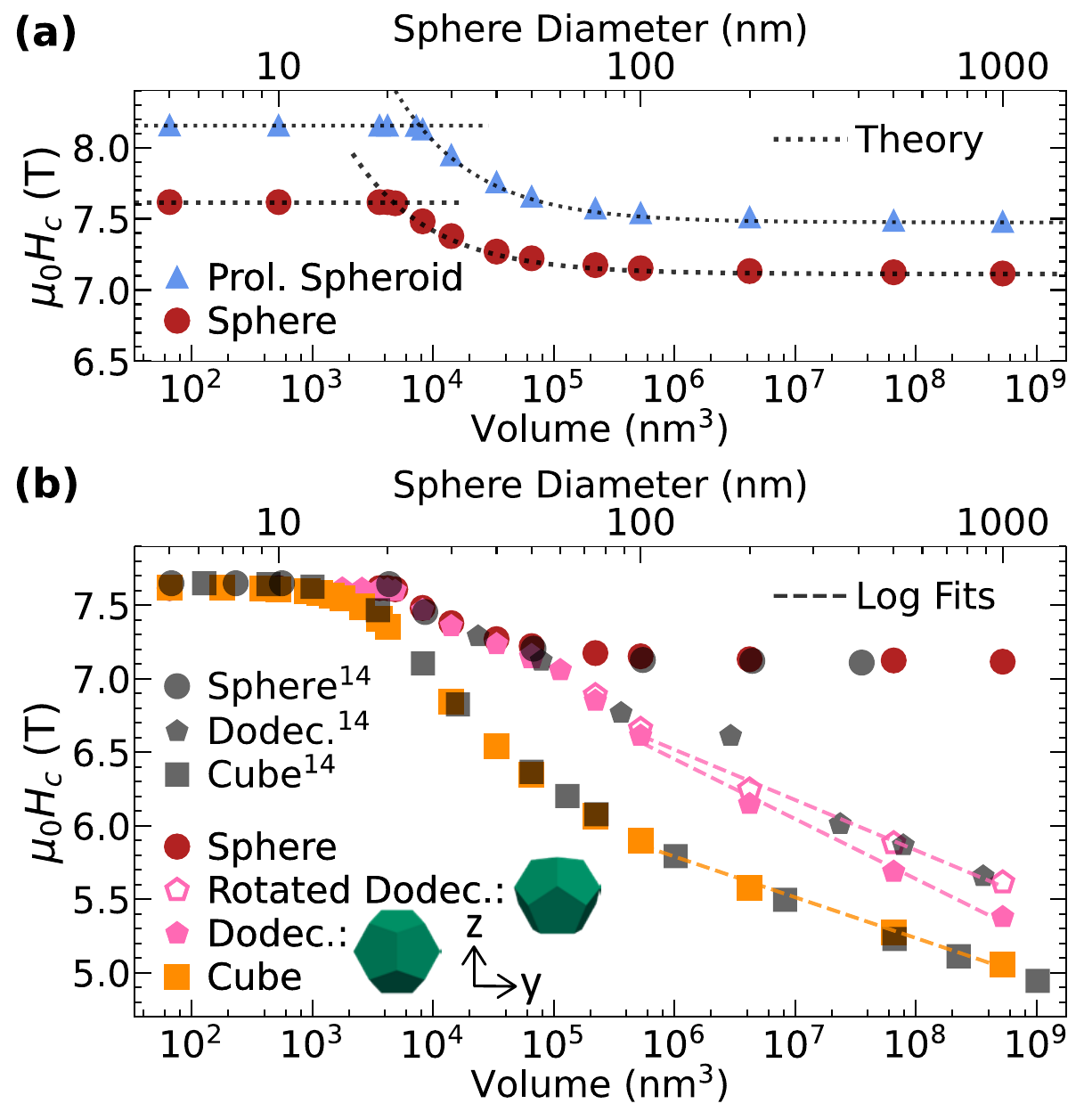}
    \caption{Selected coercive field data from Fig.~\ref{fig:HcVSsize} with (a) theoretical models and (b) logarithmic fits and data from other studies.
	In~(a), dotted horizontal lines show $\mun\HSW$ (Table~\ref{tab:Kshape}) and dotted curved lines show the curling nucleation field (Eq.~\ref{eq:curling}).
        In~(b), dark grey markers represent simulation results from Bance et al.~\cite{bance2014grain} and coloured dashed lines are logarithmic fits to our dodecahedron and cube data at \SI{100}{nm} and above (Table~\ref{tab:lnfits}).
        Data (open markers) and a logarithmic fit for a rotated dodecahedron, pictured in (b) alongside the dodecahedron used in the rest of the article, were added for better comparison with Bance et al.~\cite{bance2014grain}.
        \label{fig:HcVSsizeCOMP}}
\end{figure}

To validate our simulation results for \Hc{} as a function of particle size and shape, we compared with theoretical models and previous micromagnetic simulations.
Figure~\ref{fig:HcVSsizeCOMP} shows our simulated $\mun\Hc$ for the sphere, dodecahedron, cube, and prolate spheroid as a function of sphere diameter, reproduced from Fig.~\ref{fig:HcVSsize}.
Figure~\ref{fig:HcVSsizeCOMP}(a) includes theoretical $\HN^\text{curl}$ curves from Eq.~\ref{eq:curling} for the sphere and prolate spheroid. For the sphere, $N_z=1/3$ and $c=8.666$ \cite{skomski2003nanomagnetics}, and for the prolate spheroid, $N_z=0.10871$ and $c=2.5\pi$ \cite{aharoni1986perfect}. The simulated data follow Eq.~\ref{eq:curling} well.
In addition to the curling curves, horizontal lines at $\mun\HSW$ from Table~\ref{tab:Kshape} are also plotted. Their intersections with the curling curves define \Dcoh{}, and these crossover sizes are well reproduced by the simulations.

Figure~\ref{fig:HcVSsizeCOMP}(b) includes data points from Bance et al. \cite{bance2014grain} (dark grey markers) for a sphere, dodecahedron, and cube, where the material parameters used in the simulations are the same as ours. %
For all sizes, \Hc{} for our sphere and cube agrees very well with their \Hc{} data.
For the dodecahedron, our \Hc{} is lower for sizes above about \SI{100}{nm}.
To reconcile this difference, we rotated our dodecahedron and repeated the simulations. Figures~\ref{fig:shapes} and~\ref{fig:HcVSsizeCOMP} show that the dodecahedron used in the rest of the article has an edge at the very top of the shape (highest $z$ position) that is parallel to the $y$-axis. We rotated this shape about the $y$-axis to obtain a flat face at the very top of the shape that is perpendicular to the $z$-axis, as shown in Fig.~\ref{fig:HcVSsizeCOMP}, which increased \Hc{} for sizes of \SI{75}{nm} and larger.
\Hc{} for the rotated dodecahedron (open markers in Fig.~\ref{fig:HcVSsizeCOMP}) is in good agreement with Bance et al. \cite{bance2014grain}.

\begin{table}\centering
    \ra{1.0}
    \begin{tabular*}{\columnwidth}{l@{\extracolsep{\fill}}ccc}
        \toprule
        Shape & $\lambda^*$ & $\beta$ & $R^2$ \\
        \midrule
        Dodecahedron & 1.09 & 0.33 & 0.99 \\ %
        Rotated Dodecahedron$^\dagger$ & 1.06 & 0.28 & 0.99 \\
        Cube & 0.92 & 0.22 & 0.99 \\ %
        Rectangular Prism & 1.04 & 0.27 & 0.99 \\ %
        Rounded Rectangular Prism & 0.98 & 0.13 & 0.95 \\ %
        Rotated Rectangular Prism & 0.93 & 0.25 & 0.98 \\ %
        Rounded Rotated Rectangular Prism & 0.92 & 0.16 & 0.97 \\ %
        Elongated Cylinder & 0.95 & 0.29 & 0.99 \\ %
        Cylinder & 0.95 & 0.26 & 0.99 \\ %
        Flattened Cylinder & 1.03 & 0.26 & 1.00 \\ %
        \bottomrule
    \end{tabular*}
    \caption{Fit parameters $\beta$ and $\lambda^*$ and coefficient of determination $R^2$ from fitting Eq.~\ref{eq:log} to \Hc{} versus size data for all non-ellipsoidal shapes, using sizes of \SI{100}{nm} and above. $^\dagger$The rotated dodecahedron, shown in Fig.~\ref{fig:HcVSsizeCOMP}, is only included in Sec.~\ref{sec:validation} for comparison with Ref.~\cite{bance2014grain}.
        \label{tab:lnfits}}
\end{table}

We fit Eq.~\ref{eq:log} to our \Hc{} data for all non-ellipsoidal shapes, using sizes of \SI{100}{nm} and above. For sizes of \SI{200}{nm} and above, we used the \Hc{} data points obtained from graded meshes. Table~\ref{tab:lnfits} presents the fitting parameters $\lambda^*$ and $\beta$ and the coefficient of determination, $R^2$, to quantify the goodness of fit. 
Figure~\ref{fig:HcVSsizeCOMP} includes our fits for the rotated dodecahedron, dodecahedron, and cube, which have fitting parameters $\beta=0.28$, 0.33, and 0.22, respectively.
Bance et al.~\cite{bance2014grain} reported fitting parameters of $\beta=0.32$ and 0.27 for a \Ndfeb{} dodecahedron and cube, respectively. As in their results, our $\beta$ is smaller for the cube than for either dodecahedron.
One can see from Table~\ref{tab:lnfits} that the rounded and rounded rotated rectangular prisms have lower $R^2$ values than other shapes (0.95 and 0.97, respectively), reflecting the slower-than-logarithmic decrease of \Hc{} visible in Fig.~\ref{fig:HcVSsize} at larger sizes. As discussed in Sec.~\ref{sec:Hdperp}, the absence of a sharp edge, and therefore of the associated demagnetizing-field singularity, provides a possible physical origin for this slowing decrease.

Bance et al.~\cite{bance2014grain} attributed the lower \Hc{} of the cube relative to the dodecahedron in the nucleation-and-expansion regime to its larger \Hdperp{} at a fixed distance from the edge. We confirm that the cube has a larger maximum near-surface \Hdperp{} than the dodecahedron throughout the studied \qtyrange{50}{1000}{nm} size range in Sec.~\ref{sec:Hdperp}. Bance et al. also showed that the logarithmic size dependence of \Hc{} persists above \SI{1}{\micro m} for real \Ndfeb{} magnets \cite{bance2014grain}. If the logarithmic trends in Fig.~\ref{fig:HcVSsizeCOMP}(b) persist to larger sizes, extrapolation predicts that \Hc{} of the cube may surpass that of the dodecahedron at approximately \SI{6}{\micro m}.

\subsection{Nucleation Sites and Reversal Modes as a Function of Particle Size and Shape}
\label{sec:nucsite}

Here we review the reversal modes as a function of size and shape and make connections with the \Hc{} results. %
This section consists of a detailed study of the transition from coherent to incoherent reversal for each shape in Sec.~\ref{subsec:transition} and descriptions of the reversal mode for each particle in Sec.~\ref{subsec:description}.

\subsubsection{Transition from Coherent to Incoherent Reversal}
\label{subsec:transition}

\begin{table*}[t]
    \centering
    \small
    \renewcommand{\arraystretch}{1}
    \setlength{\tabcolsep}{2.5pt}
    \newcommand{\sym}[1]{\rlap{~${#1}$}}
    \newcommand{\weakrow}[4]{#1 & \textit{#2} & \textit{#3} & \textit{#4}}
    \begin{tabular*}{\textwidth}{@{} p{0.322\textwidth} @{\hspace{0.02\textwidth}} p{0.322\textwidth} @{\hspace{0.02\textwidth}} p{0.322\textwidth} @{}}
        \toprule
        \begin{tabular}[t]{@{}l @{\hspace{0pt}} r @{\hspace{5pt}} r @{\hspace{5pt}} r@{}}
            Shape       & \multicolumn{1}{c}{Size} & \multicolumn{1}{c}{$\sigma_\text{max}$ (\SI{}{\degree})} & \multicolumn{1}{c}{$\sigma_\text{max}$ (\SI{}{\degree})} \\
                        & \multicolumn{1}{c}{(nm)} & \multicolumn{1}{c}{$\alphaG=1$}                          & \multicolumn{1}{c}{$\alphaG=0.1$}                        \\ \midrule
            Sphere
                        & 5                        & 0.001                                                    & 0.001                                                    \\
                        & 10                       & 0.006                                                    & 21\sym{\dagger}                                          \\    %
                        & 19                       & 0.38                                                     & 64\sym{\dagger}                                          \\
                        & 20                       & 10\sym{\dagger}                                          & 67\sym{\dagger}                                          \\   %
                        & 21                       & 68\sym{\dagger}                                          & 70\sym{\dagger}                                          \\     %
            \weakrow{}{25}{61\sym{\dagger}}{66\sym{\dagger}}                                                                                                             \\ %

            \cmidrule(lr){1-4}
            Dodeca-
                        & 5                        & 0.14                                                     & 0.21                                                     \\
            hedron      & 10                       & 1.4\sym{*}                                               & 48\sym{\dagger}                                          \\
                        & 15                       & 3.8\sym{*/\dagger}                                       & 63\sym{\dagger}                                          \\     %
                        & 17                       & 23\sym{\dagger}                                          & 72\sym{\dagger}                                          \\
                        & 19                       & 39\sym{\dagger}                                          & 65\sym{\dagger}                                          \\
 
            \weakrow{}{25}{68\sym{\dagger}}{71\sym{\dagger}}                                                                                                             \\ %

            \cmidrule(lr){1-4}
            Cube
                        & 5                        & 0.66                                                     & 1.9\sym{*}                                               \\
                        & 7                        & 1.6\sym{*}                                               & 9.0\sym{\dagger}                                         \\
                        & 9                        & 6.6\sym{\dagger}                                         & 54\sym{\dagger}                                          \\
                        & 10                       & 11\sym{\dagger}                                          & 45\sym{\dagger}                                          \\
            \weakrow{}{12}{21\sym{\dagger}}{52\sym{\dagger}}                                                                                                             \\                  %
            \weakrow{}{17}{62\sym{\dagger}}{65\sym{\dagger}}                                                                                                               \\ %

            \cmidrule(lr){1-4}
            Rectangular & 5                        & 1.2\sym{*}                                               & 6.8\sym{*/\dagger}                                       \\
            Prism       & 7                        & 5.8\sym{*/\dagger}                                       & 68\sym{\dagger}                                          \\
            \weakrow{}{10}{40\sym{\dagger}}{64\sym{\dagger}}                                                                                                             \\     %
            \weakrow{}{15}{59\sym{\dagger}}{74\sym{\dagger}}                                                                                                             \\             %
            \weakrow{}{20}{72\sym{\dagger}}{77\sym{\dagger}}                                                                                                             \\ %
        \end{tabular} &
        \begin{tabular}[t]{@{}l @{\hspace{0pt}} r @{\hspace{5pt}} r @{\hspace{5pt}} r@{}}
            Shape       & \multicolumn{1}{c}{Size} & \multicolumn{1}{c}{$\sigma_\text{max}$ (\SI{}{\degree})} & \multicolumn{1}{c}{$\sigma_\text{max}$ (\SI{}{\degree})} \\
                        & \multicolumn{1}{c}{(nm)} & \multicolumn{1}{c}{$\alphaG=1$}                          & \multicolumn{1}{c}{$\alphaG=0.1$}                        \\ \midrule

            Rounded     & 5                        & 1.0\sym{*}                                               & 70\sym{\dagger}                                          \\
            Rectangular & 7                        & 6.2\sym{*/\dagger}                                       & 49\sym{\dagger}                                          \\
            \weakrow{Prism}{10}{39\sym{\dagger}}{65\sym{\dagger}}                                                                                                        \\      %
            \weakrow{}{15}{65\sym{\dagger}}{73\sym{\dagger}}                                                                                                             \\                %
            \weakrow{}{20}{78\sym{\dagger}}{79\sym{\dagger}}                                                                                                             \\ %

            \cmidrule(lr){1-4}

            Rotated     & 5                        & 1.7\sym{*}                                               & 69\sym{\dagger}                                          \\
            Rectangular & 6                        & 6.8\sym{*/\dagger}                                       & 65\sym{\dagger}                                          \\
            \weakrow{Prism}{7}{17\sym{\dagger}}{68\sym{\dagger}}                                                                                                         \\       %
            \weakrow{}{10}{50\sym{\dagger}}{64\sym{\dagger}}                                                                                                             \\
            \weakrow{}{15}{79\sym{\dagger}}{74\sym{\dagger}}                                                                                                             \\ %

            \cmidrule(lr){1-4}
            Rounded     & 5                        & 2.7\sym{*}                                               & 67\sym{\dagger}                                          \\
            Rotated     & 6                        & 5.4\sym{*/\dagger}                                       & 65\sym{\dagger}                                          \\
            \weakrow{Rectangular}{7}{9.0\sym{*/\dagger}}{53\sym{\dagger}}                                                                                                \\
            \weakrow{Prism}{10}{43\sym{\dagger}}{66\sym{\dagger}}                                                                                                        \\
            \weakrow{}{15}{80\sym{\dagger}}{75\sym{\dagger}}                                                                                                             \\ %

            \cmidrule(lr){1-4}
            Elongated   & 5                        & 3.4\sym{*}                                               & 53\sym{\dagger}                                          \\
            Cylinder    & 6                        & 3.9\sym{*/\dagger}                                       & 71\sym{\dagger}                                          \\    %
            \weakrow{}{7}{8.3\sym{*/\dagger}}{75\sym{\dagger}}                                                                                                           \\
            \weakrow{}{10}{50\sym{\dagger}}{79\sym{\dagger}}                                                                                                             \\
            \weakrow{}{15}{81\sym{\dagger}}{79\sym{\dagger}}                                                                                                             \\ %

            \cmidrule(lr){1-4}
            Cylinder
                        & 5                        & 0.56                                                     & 1.1\sym{*}                                               \\
                        & 7                        & 1.2\sym{*}                                               & 4.8\sym{*/\dagger}                                       \\   %
                        & 10                       & 5.4\sym{*/\dagger}                                       & 68\sym{\dagger}                                          \\
                        & 11                       & 9.3\sym{\dagger}                                         & 57\sym{\dagger}                                          \\   %
            \weakrow{}{12}{17\sym{\dagger}}{68\sym{\dagger}}                                                                                                             \\                                  %
            \weakrow{}{15}{57\sym{\dagger}}{60\sym{\dagger}}                                                                                                             \\ %
        \end{tabular} &
        \begin{tabular}[t]{@{}l @{\hspace{0pt}} r @{\hspace{5pt}} r @{\hspace{5pt}} r@{}}
            Shape     & \multicolumn{1}{c}{Size} & \multicolumn{1}{c}{$\sigma_\text{max}$ (\SI{}{\degree})} & \multicolumn{1}{c}{$\sigma_\text{max}$ (\SI{}{\degree})} \\
                      & \multicolumn{1}{c}{(nm)} & \multicolumn{1}{c}{$\alphaG=1$}                          & \multicolumn{1}{c}{$\alphaG=0.1$}                        \\ \midrule

            Flattened & 5                        & 0.52                                                     & 1.4\sym{*}                                               \\
            Cylinder  & 10                       & 4.0\sym{*/\dagger}                                       & 71\sym{\dagger}                                          \\
                      & 13                       & 18\sym{\dagger}                                          & 73\sym{\dagger}                                          \\
                      & 15                       & 42\sym{\dagger}                                          & 76\sym{\dagger}                                          \\     %
            \weakrow{}{20}{76\sym{\dagger}}{63\sym{\dagger}}                                                                                                           \\ %
            \weakrow{}{25}{62\sym{\dagger}}{67\sym{\dagger}}                                                                                                           \\ %

            \cmidrule(lr){1-4}

            Prolate
                      & 5                        & 0.003                                                    & 19\sym{\dagger}                                         \\    %
            Spheroid  & 10                       & 0.18                                                     & 72\sym{\dagger}                                          \\
                      & 19                       & 71\sym{\dagger}                                          & 74\sym{\dagger}                                          \\  %
                      & 24                       & 82\sym{\dagger}                                          & 73\sym{\dagger}                                          \\   %
            \weakrow{}{25}{71\sym{\dagger}}{72\sym{\dagger}}                                                                                                           \\ %

            \cmidrule(lr){1-4}
            Rotated
                      & 5                        & 0.002                                                    & 3.0\sym{*/\dagger}                                       \\         %
            Prolate   & 10                       & 0.030                                                    & 64\sym{\dagger}                                          \\
            Spheroid  & 20                       & 0.19                                              & 68\sym{\dagger}                                          \\
                      & 45                       & 2.5\sym{*/\dagger}                                       & 74\sym{\dagger}                                          \\    %
                      & 50                       & 80\sym{\dagger}                                          & 73\sym{\dagger}                                          \\
            \weakrow{}{60}{81\sym{\dagger}}{73\sym{\dagger}}                                                                                                           \\ %
            \cmidrule(lr){1-4}
            Oblate
                      & 5                        & 0.006                                                    & 0.095                                                    \\
            Spheroid  & 10                       & 0.12                                                     & 61\sym{\dagger}                                          \\
                      & 15                       & 0.18                                                     & 73\sym{\dagger}                                          \\
                      & 17                       & 2.2\sym{*/\dagger}                                       & 70\sym{\dagger}                                          \\   %
                      & 19                       & 73\sym{\dagger}                                          & 68\sym{\dagger}                                          \\    %
                      & 21                       & 75\sym{\dagger}                                          & 68\sym{\dagger}                                          \\
            \weakrow{}{25}{67\sym{\dagger}}{73\sym{\dagger}}                                                                                                           \\ %
        \end{tabular} \\
        \bottomrule
    \end{tabular*}
    \caption{For selected particles with \Hc{} above $0.98\HSW$, the maximum standard deviation of the angles between local magnetic moments and the $+z$-axis, \sigmax{}, is recorded for damping parameters $\alphaG=1$ and 0.1. \sigmax{} is evaluated from the beginning of reversal through whichever occurs later: $\overline{\theta}=\SI{90}{\degree}$ or $\overline{m_z}=0$. %
          For this range, particles are marked by no symbol for coherent rotation ($\sigmax < \SI{1}{\degree}$), $*$ for quasi-coherent rotation ($\sigmax \geq \SI{1}{\degree}$ but reversal appears coherent to the eye), $\dagger$ for incoherent reversal, and $*/\dagger$ for difficult to classify as quasi-coherent or incoherent.
        The entries in italics represent particles with \Hc{} below $0.999\HSW$.
    }
    \label{tab:coh-check}
\end{table*}

We investigated the alignment of the magnetic moments of the particles during magnetization reversal
to classify the reversal mode and explore the transition from coherent to incoherent reversal.
Throughout each simulation, the standard deviation, $\sigma$, of the angles between all magnetic moments and the $+z$-axis was recorded as a function of their average angle, $\overline{\theta}$.
The maximum standard deviation, \sigmax{}, presented in Table~\ref{tab:coh-check}, is defined as the maximum $\sigma$ from the beginning of reversal through whichever occurs later: $\overline{\theta}=\SI{90}{\degree}$ or $\overline{m_z}=0$. These conditions coincide for perfectly coherent rotation but can occur at different times when the magnetization is nonuniform. %
Using the later condition ensures that the analysis includes both the $\overline{\theta}=\SI{90}{\degree}$ point and the zero crossing of $\overline{m_z}$, from which \Hc{} is determined, while excluding the subsequent relaxation toward the reversed state.

\begin{figure}[t]
    \includegraphics[width=0.48\textwidth]{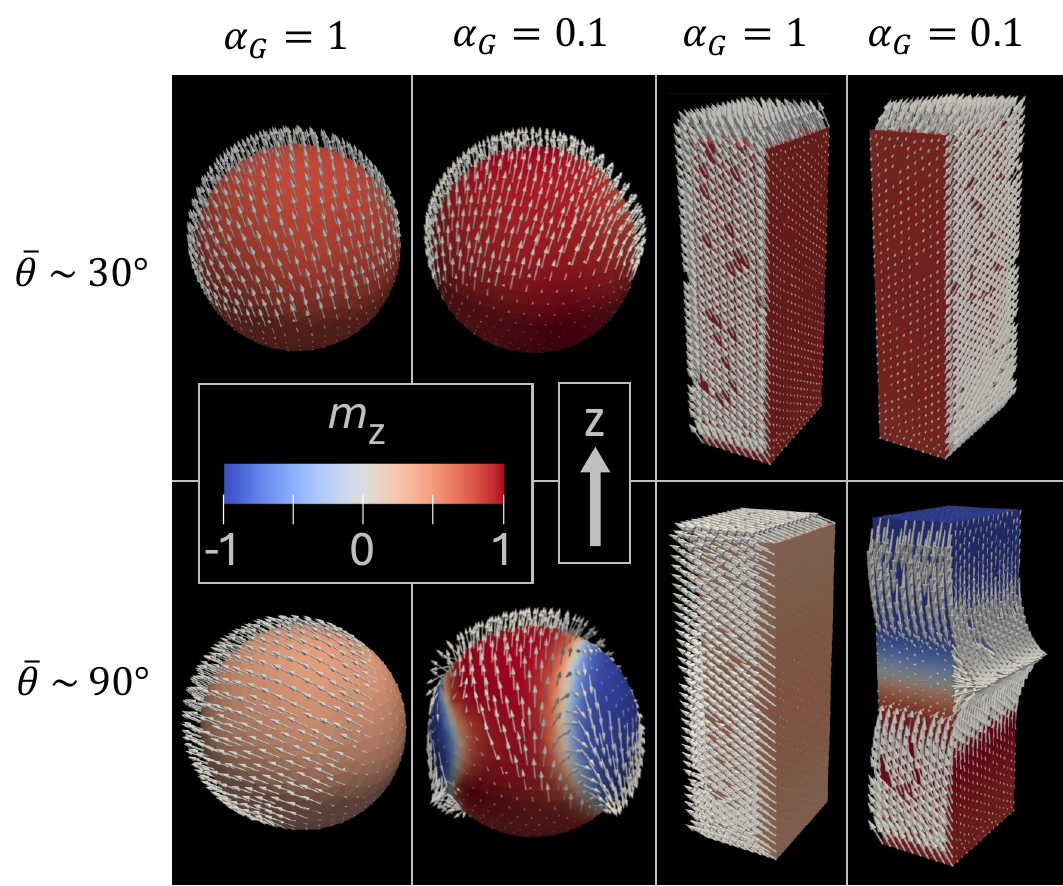}
    \caption{Snapshots during reversal with $\alphaG=1$ and 0.1 at $\overline{\theta}\sim\SI{30}{\degree}$ and $\sim\SI{90}{\degree}$ of the \SI{19}{nm} sphere (left) and \SI{5}{nm} rotated rectangular prism (right).
    }
    \label{fig:dampingcomp}
\end{figure}

We included both the $\alphaG=1$ case and the more realistic case, $\alphaG=0.1$, in Table~\ref{tab:coh-check}.
Although reducing the damping parameter has a negligible effect on \Hc{} (Sec.~\ref{sec:Hc}), the stronger precessional dynamics at $\alphaG=0.1$ can substantially affect \sigmax{} and the reversal mode.
For both \alphaG{} values, Table~\ref{tab:coh-check} classifies the reversal mode using \sigmax{} and visual inspection of the magnetization vector field. Reversal is coherent if $\sigmax<\SI{1}{\degree}$ (no symbol), quasi-coherent if $\sigmax\geq\SI{1}{\degree}$ but the reversal appears coherent to the eye ($*$), and incoherent if it does not ($\dagger$). Cases that are difficult to classify as quasi-coherent or incoherent are marked by $*/\dagger$.
Figure~\ref{fig:dampingcomp} shows snapshots of the reversal process for $\alphaG=1$ and 0.1 at $\overline{\theta}\sim\SI{30}{\degree}$ and \SI{90}{\degree} for the \SI{19}{nm} sphere and \SI{5}{nm} rotated rectangular prism. The $\alphaG=1$ columns illustrate examples of coherent rotation for the sphere and quasi-coherent rotation for the rotated rectangular prism, and the $\alphaG=0.1$ columns depict two examples of incoherent reversal.

For a given shape, \sigmax{} tends to increase with size as the reversal mode transitions from coherent to incoherent reversal. Some shapes reverse coherently at \SI{5}{nm} and pass through quasi-coherent rotation as size increases, whereas others already reverse quasi-coherently or incoherently at \SI{5}{nm}. Especially for $\alphaG=0.1$ in Table~\ref{tab:coh-check}, \sigmax{} eventually plateaus near \SI{60}{\degree} or above as size increases. For reference, the maximum possible $\sigma$ is \SI{90}{\degree}, obtained when \SI{50}{\%} of the magnetic moments point up and \SI{50}{\%} point down. The large \sigmax{} values in Table~\ref{tab:coh-check} are consistent with the highly nonuniform configurations of the curling and nucleation-and-expansion modes. Lowering \alphaG{} from 1 to 0.1 shifts the onset of incoherent reversal to smaller sizes, consistent with the known tendency of smaller damping parameters to favour incoherent reversal \cite{schrefl2006micromagnetic}.
The snapshots of the \SI{19}{nm} sphere and \SI{5}{nm} rotated rectangular prism in Fig.~\ref{fig:dampingcomp} illustrate particles that reverse coherently or quasi-coherently for $\alphaG=1$ but incoherently for $\alphaG=0.1$.

So far, we have identified the onset of incoherent reversal from the alignment of the magnetic moments during reversal.
We now compare this with the coherent-rotation size, \Dcoh{}, defined in Sec.~\ref{sec:Hc} by the size at which \Hc{} decreases below the switching field for coherent rotation, \HSW{}. To determine \Dcoh{} here, we compare \Hc{} to the threshold $0.999\HSW$. This threshold was chosen because all \SI{5}{nm} particles in Fig.~\ref{fig:HcVSsize} have \Hc{} within \SI{0.10}{\%} of the theoretical \HSW{}. Particles with \Hc{} below the threshold have data in italics in Table~\ref{tab:coh-check}, so \Dcoh{} lies between the last entry without italics and the first entry with italics.
Notably, Table~\ref{tab:coh-check} shows that magnetization reversal can be incoherent even below \Dcoh{}, where $\Hc>0.999\HSW$.
For $\alphaG=1$, every shape has at least one size below \Dcoh{} that is marked by either $\dagger$ or $*/\dagger$. For $\alphaG=0.1$, this effect is more pronounced: every shape has at least one such size marked by $\dagger$, and five shapes are already incoherent at the smallest studied size, \SI{5}{nm}.
Thus, \Dcoh{} does not necessarily coincide with the size at which reversal becomes incoherent.

This follows from the distinction between the field at which the initial magnetic state first becomes unstable, which determines \Hc{}, and the reversal path that follows. Below \Dcoh{}, the magnetic state first becomes unstable to the coherent-rotation mode, so the instability occurs at approximately \HSW{} (Sec.~\ref{sec:coherent}) \cite{brown1963micromagnetics,aharoni1986perfect}. The magnetization can subsequently become nonuniform, particularly at lower damping, without appreciably changing \Hc{}. Appendix~\ref{app:angle} similarly shows that the static switching condition does not determine the subsequent reversal path.

Consistent with this, for particles below \Dcoh{}, except for those reversing by curling or curling-like modes, $\sigma$ remains below \SI{5}{\degree} up to $\overline{\theta}=\SI{25}{\degree}$ for both damping parameters, indicating that reversal begins nearly uniformly at a field close to \HSW{}.
This is illustrated in Fig.~\ref{fig:dampingcomp}, which shows that, for $\alphaG=0.1$, the \SI{5}{nm} rotated rectangular prism ($\Hc=1.000\HSW$) remains nearly coherent at $\overline{\theta}\sim\SI{30}{\degree}$ but forms a domain wall later in reversal.
On the other hand, particles just below \Dcoh{} that reverse by curling can exhibit nonuniformity early in reversal. For the \SI{19}{nm} sphere at $\alphaG=0.1$, $\Hc=1.000\HSW$, but $\sigma$ first exceeds \SI{5}{\degree} at $\overline{\theta}=\SI{12}{\degree}$. Figure~\ref{fig:dampingcomp} shows that reversal is incoherent at $\overline{\theta}\sim\SI{30}{\degree}$ and \SI{90}{\degree}. For such particles, the curling nucleation field lies close to \HSW{}, so the two modes compete. The instability still occurs at approximately \HSW{}, but the magnetization rapidly develops into curling or curling-like reversal.
Further details on the curling and curling-like particles are provided in the Supplemental Material~\cite{supplemental}.

\subsubsection{Descriptions of Reversal Modes}
\label{subsec:description}

In this section, we describe the size-dependent reversal modes of the four spheroids, then the dodecahedron, and finally the eight prisms and cylinders, focusing on the $\alphaG=1$ simulations.
As shown in Table~\ref{tab:coh-check}, reducing $\alphaG$ to 0.1 decreases the size at which incoherent reversal first arises. Once localized curling in the spheroids or nucleation and expansion in the other shapes is fully established, however, the reversal process with $\alphaG=0.1$ is very similar to that with $\alphaG=1$. The lower damping parameter produces a more dynamic reversal process: magnetic moments can oscillate between reversed and unreversed orientations, and domain walls propagate less smoothly. %
In many cases, $\alphaG=0.1$ induces multiple primary (initial) or secondary (subsequent) nucleation sites at symmetry-equivalent locations on the particle (e.g., a corner for a prism or a pole for a spheroid). Multiple sites can also occur for $\alphaG=1$ at the sweep rate used in this work; the Time Dependence section of the Supplemental Material~\cite{supplemental} shows that reducing the sweep rate suppresses these additional sites, indicating that their multiplicity can be a dynamical effect. The Supplemental Material~\cite{supplemental} also details the reversal at $\alphaG=0.1$ where it differs from $\alphaG=1$.

For the 200, 500, and \SI{1000}{nm} particles, the graded meshes described in Sec.~\ref{sec:methods-mesh} provide the highest resolution near the particle surface, where nucleation generally occurs, but become increasingly coarse toward the particle interior. The corresponding uniform meshes provide more uniform spatial resolution but are coarser near the surface. We therefore focus below on the graded-mesh results when describing large-particle nucleation sites, while treating differences in the subsequent interior reversal trajectory as mesh-sensitive. Detailed comparisons between the two mesh strategies, together with a controlled comparison at \SI{100}{nm}, are provided in the Supplemental Material~\cite{supplemental}.

\paragraph{Spheroids}

Above the coherent-to-incoherent transition sizes indicated in Table~\ref{tab:coh-check}, all four spheroids reverse via a localized curling mode;
Hertel and Kirschner \cite{hertel2004magnetization} and Forster et al. \cite{forster2003energy} observed a similar mode in simulations of cylinders and columns, where a vortex nucleates at one end and propagates toward the opposite end.
No buckling is detected in this work, as expected for spheroids with these aspect ratios \cite{skomski1999permanent}.
As shown in Fig.~\ref{fig:HcVSsize}, the \Hc{} size dependence of the spheroids settles to a constant value as size increases to \SI{1000}{nm}, following the analytical theory for curling.
Below we describe the variety of reversal processes occurring in this regime.

\begin{figure*}[tbph]
    \includegraphics[width=\textwidth]{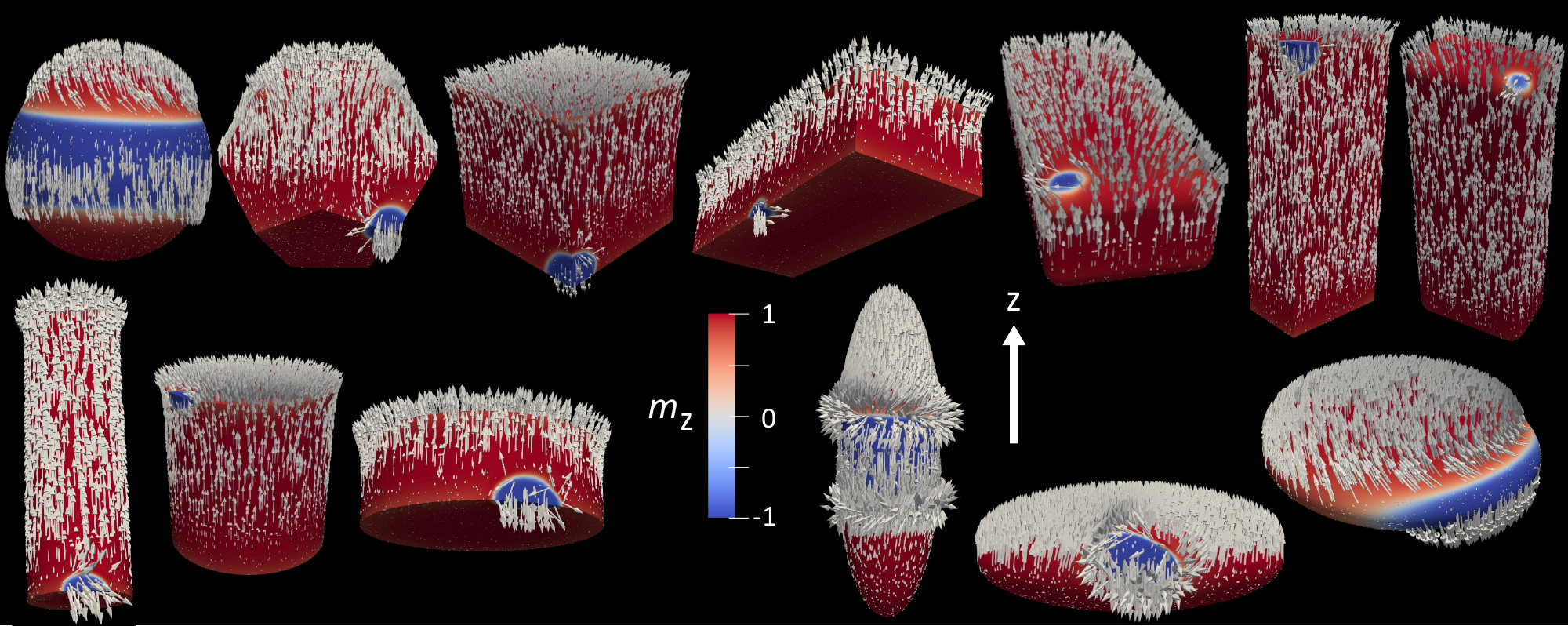}
    \caption{Snapshots of all \SI{100}{nm} particles during reversal with $\alphaG=1$, coloured by local $m_z$ with the $z$-axis pointing upward. Top row, left to right: sphere, dodecahedron, cube, rectangular prism, rounded rectangular prism, rotated rectangular prism, rounded rotated rectangular prism. Bottom row: elongated cylinder, cylinder, flattened cylinder, prolate spheroid, rotated prolate spheroid, oblate spheroid.
    }
    \label{fig:nucsites-100}
\end{figure*}

    {\textit{Oblate Spheroid:}} Table~\ref{tab:coh-check} shows that the smallest studied size exhibiting fully incoherent reversal for the oblate spheroid is \SI{19}{nm}.
For the 19 and \SI{21}{nm} sizes, the magnetization of the entire particle begins curling around the $z$-axis, nucleation initiates on the equator (like the \SI{100}{nm} oblate spheroid in Fig.~\ref{fig:nucsites-100}), and the domain wall propagates across the particle in the $xy$-plane. %
For sizes from 25 to \SI{100}{nm}, nucleation also initiates on the equator, but the domain wall propagates around the equator faster than through the bulk, similar to the sphere shown in Fig.~\ref{fig:nucsites-100}. This stage is not visible for the oblate spheroid in Fig.~\ref{fig:nucsites-100}, as an earlier stage of reversal was captured. A central core along the $z$-axis is the last region to reverse.
At \SI{200}{nm}, initial nucleation occurs on the equator, while the subsequent trajectory depends on the mesh. At 500 and \SI{1000}{nm}, the nucleation site can shift below the equator. The mesh-sensitive results are discussed in the Supplemental Material~\cite{supplemental}.

\begin{figure}[tbph]
    \includegraphics[width=0.48\textwidth]{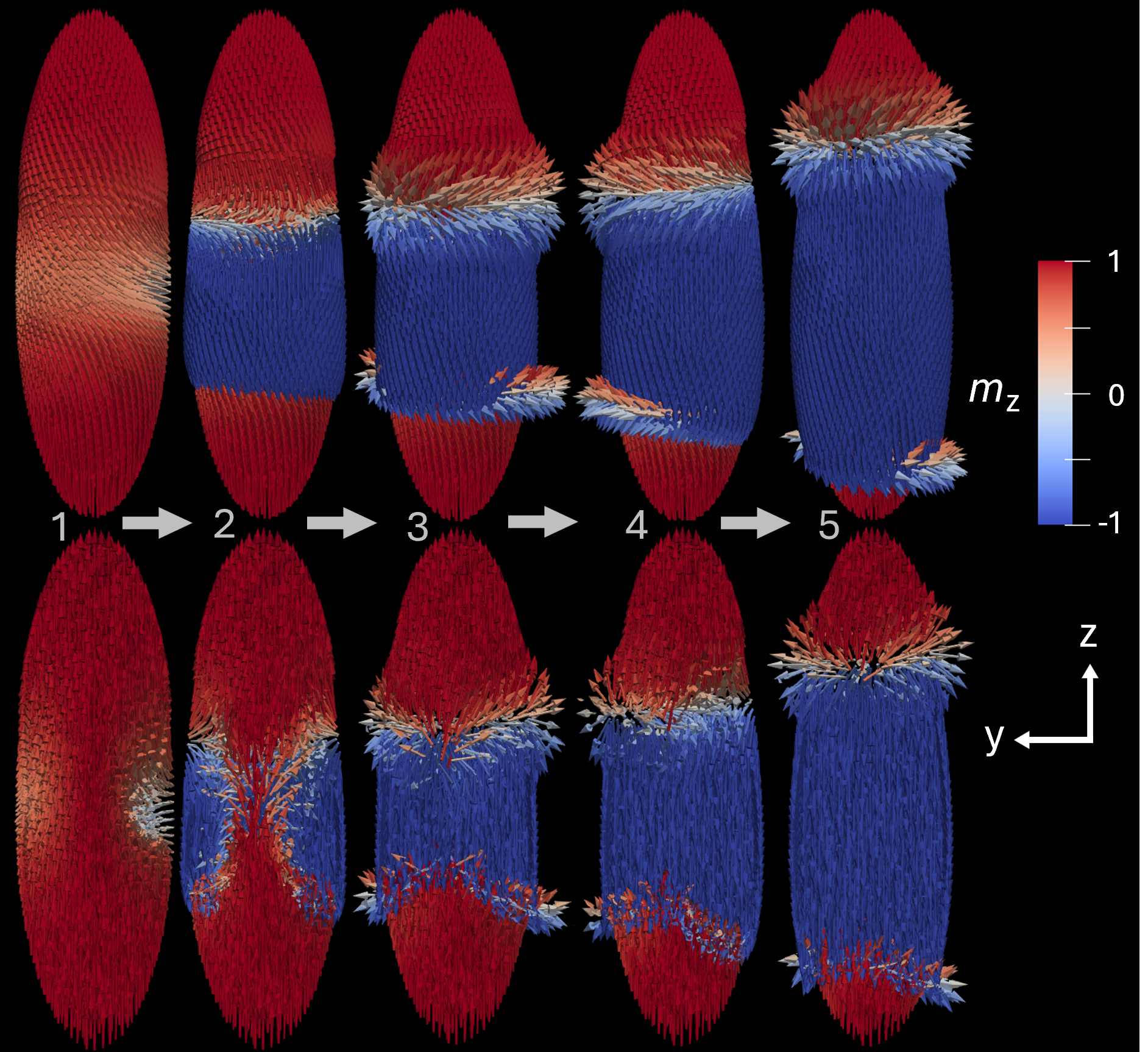}
    \caption{Five selected steps throughout reversal of the \SI{30}{nm} prolate spheroid to exemplify the localized curling mode with two propagating vortex domain walls. The top row displays the surface magnetization and the bottom row displays the corresponding cross-section through the central $yz$-plane. %
    }
    \label{fig:prol-spher}
\end{figure}

{\textit{Prolate Spheroid:}} For the 19 and \SI{24}{nm} sizes of the prolate spheroid, the magnetization of the entire particle begins curling around the $z$-axis, nucleation initiates at the top pole, and a domain wall propagates along the $z$-axis to the bottom pole.
For sizes from 25 to \SI{200}{nm}, exemplified in Fig.~\ref{fig:prol-spher} for \SI{30}{nm}, the magnetic moments begin curling on the surface of the midsection of the particle (step 1 in Fig.~\ref{fig:prol-spher}), leading to nucleation at the equator rather than the top pole (step 2 in Fig.~\ref{fig:prol-spher}).
At this stage, the central core along the $z$-axis has not yet reversed.
As reversal continues, two vortex domain walls on the surface of the particle propagate toward the top and bottom poles (steps 3\textendash5 in Fig.~\ref{fig:prol-spher}), while reversal of the core lags behind. The lower mobility of the core compared to the outer shell creates the ``V" shape visible in the cross-section of step 3 (Fig.~\ref{fig:prol-spher}), a phenomenon also observed in cylinders by Hertel and Kirschner \cite{hertel2004magnetization}. As particle size increases, the lagging reversal of the core becomes more pronounced, sharpening the ``V" and lengthening it relative to the particle height.
At \SI{200}{nm}, this leads to a phenomenon called a magnetic ``drop" by Hertel and Kirschner \cite{hertel2004magnetization}, which forms when the unreversed ``V" shape in the center of the particle pinches off, creating an isolated group of unreversed magnetic moments.
For the 500 and \SI{1000}{nm} particles, the reversal mechanism is similar to that of the \qtyrange{25}{200}{nm} particles, except that the nucleation site progressively shifts toward a pole. A ``drop'' also forms at these sizes, though it is only resolved in the uniform meshes, which have higher resolution inside the particle. Detailed mesh comparisons are provided in the Supplemental Material~\cite{supplemental}.

    {\textit{Rotated Prolate Spheroid:}} The smallest studied size at which the rotated prolate spheroid exhibits fully incoherent rotation is \SI{50}{nm} (Table~\ref{tab:coh-check}).
For the 50 to \SI{100}{nm} sizes, magnetic moments begin curling locally at the midsection on one side of the particle, which becomes the nucleation site (see the \SI{100}{nm} rotated prolate spheroid in Fig.~\ref{fig:nucsites-100}). Domain wall propagation occurs in the plane perpendicular to the $z$-axis, and the two poles (on the left and right in Fig.~\ref{fig:nucsites-100}, or along the $x$-axis in Fig.~\ref{fig:shapes}(l)) are the last regions to reverse.
For \SI{200}{nm} and above, the nucleation site can shift toward a pole; the Supplemental Material~\cite{supplemental} describes the mesh-dependent location and number of primary nucleation sites.

{\textit{Sphere:}} The spheres of diameter \qtyrange{5}{19}{nm} rotate coherently, while, for \SI{20}{nm}, the magnetization of the entire sphere curls at once.
Equation~\ref{eq:Rcoh} yields $2\Rcohsphere=\SI{20.1}{nm}$ for \Ndfeb{}, in close agreement with the observed transition.
At \SI{21}{nm}, reversal transitions to a localized curling mode closely resembling that of the 19 and \SI{21}{nm} oblate spheroids: nucleation initiates near the equator (see the oblate spheroid in Fig.~\ref{fig:nucsites-100}) and propagation continues on the $xy$-plane to the opposite side. %
From 25 to \SI{100}{nm}, initial nucleation is unchanged, but the domain wall propagates around the entire equator during reversal (as shown for the sphere in Fig.~\ref{fig:nucsites-100}), leaving a central core along the $z$-axis as the last region to reverse. The oblate spheroid exhibits this same transition at \SI{25}{nm}.
At \SI{200}{nm}, a portion of the equator is instead the last region to reverse.
At 500 and \SI{1000}{nm}, the nucleation site shifts from the equator toward a pole, where the mesh-dependent locations are described in the Supplemental Material~\cite{supplemental}.

\paragraph{Dodecahedron}

\begin{figure}[tbph]
    \includegraphics[width=0.48\textwidth]{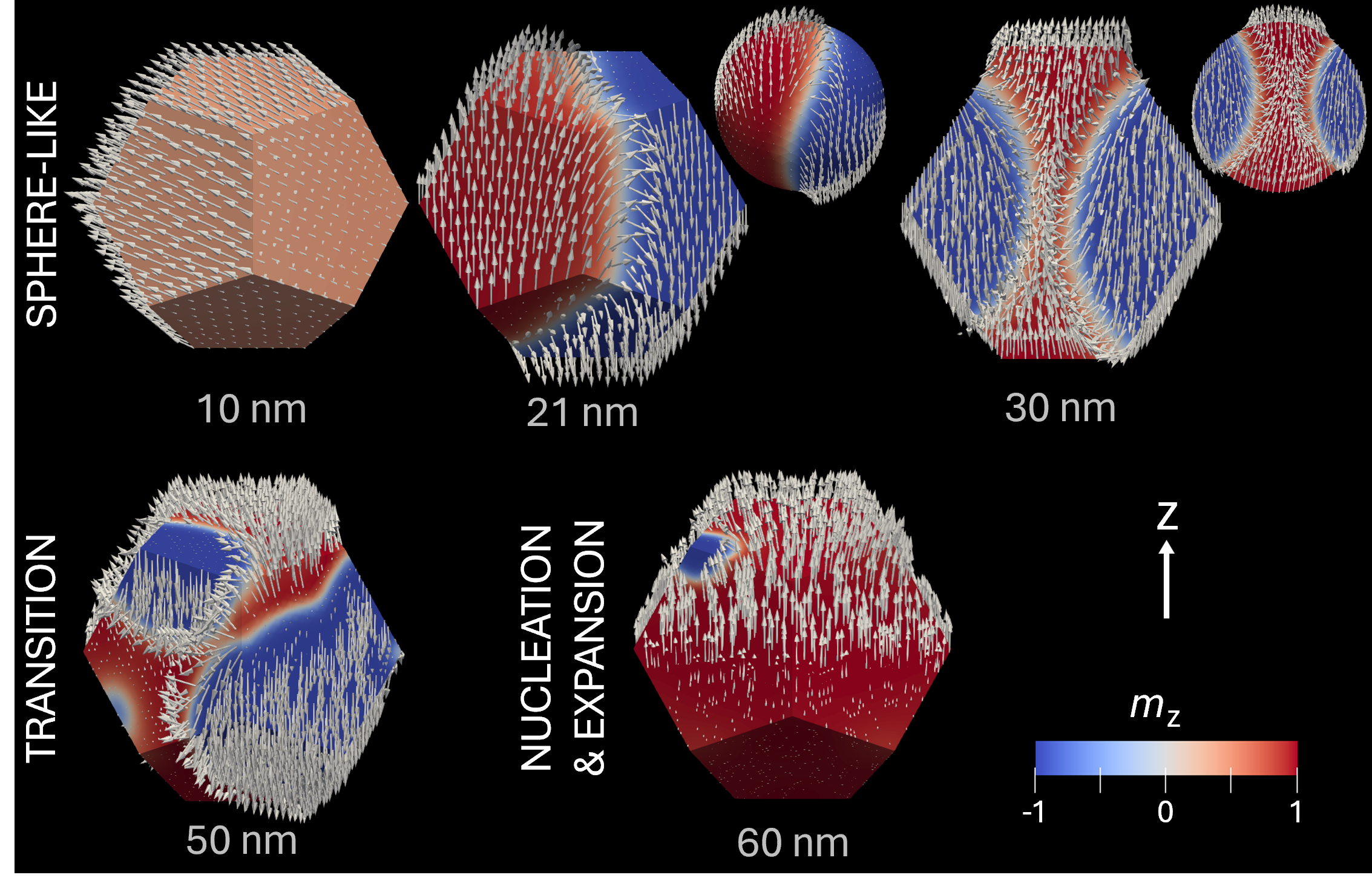}
    \caption{Snapshots illustrating the size-dependent transition of the dodecahedron's reversal type at $\alphaG=1$: from sphere-like (coherent rotation $\to$ localized curling) to a transitional regime to nucleation and expansion. Small snapshots of the 21 and \SI{30}{nm} spheres are included for reference. The $z$-axis is vertical in all snapshots; $x$- and $y$-axis orientations vary.
    }
    \label{fig:dodeca}
\end{figure}

    Figure~\ref{fig:dodeca} presents representative snapshots of the magnetization reversal of the dodecahedron at $\alphaG=1$, illustrating the transition from sphere-like behaviour (\qtyrange{5}{40}{nm}) to a transitional state (\SI{50}{nm}), and finally to nucleation and expansion ($\geq\SI{60}{nm}$).
    Although incoherent rotation onsets at a smaller size in the dodecahedron (between 10 and \SI{17}{nm}) compared to the sphere (between 19 and \SI{20}{nm}), as shown in Table~\ref{tab:coh-check} for $\alphaG=1$, their reversal mechanisms up to \SI{40}{nm} are very similar.
    From 15 to \SI{19}{nm}, the region where the sphere still rotates coherently, large portions of the dodecahedron or multiple vertices nucleate at once. %
This is similar to the \SI{20}{nm} sphere.
    At 20 and \SI{21}{nm} (see \SI{21}{nm} in Fig.~\ref{fig:dodeca}), nucleation initiates on one side and the domain wall propagates perpendicular to the $z$-axis, identical to the \SI{21}{nm} sphere. In the \qtyrange{25}{40}{nm} range (exemplified by the \SI{30}{nm} cross-sections in Fig.~\ref{fig:dodeca}), the localized curling mode for both shapes evolves: nucleation initiates at one or more spots on the surface, and the domain wall propagates around the perimeter of the particle, leaving a central core along the $z$-axis as the final region to reverse.

At \SI{50}{nm}, the sphere retains the localized curling mode, but the dodecahedron enters a transitional state between localized curling and nucleation and expansion. Nucleation begins at a single vertex, and as the domain wall propagates, secondary nucleation sites appear at many other vertices and edges, as shown in Fig.~\ref{fig:dodeca}. The magnetic moment configuration at some points retains features of curling, making this size difficult to categorize. For sizes of 60 to \SI{500}{nm}, reversal occurs via nucleation and expansion from a vertex (see \SI{60}{nm} in Fig.~\ref{fig:dodeca}), with a secondary nucleation site occasionally forming at another vertex during domain wall propagation.
The nucleation site of the \SI{1000}{nm} particle is mesh dependent (see Supplemental Material~\cite{supplemental}).

The evolution of the reversal mechanism\textemdash resembling the sphere from 5 to \SI{40}{nm}, becoming transitional at \SI{50}{nm}, and entering the nucleation-and-expansion regime at \SI{60}{nm}\textemdash correlates strongly with the \Hc{} data in Fig.~\ref{fig:HcVSsize}. \Hc{} closely follows the analytical coherent rotation and curling theories for a sphere up to about \SI{40}{nm}, deviates below the sphere curling theory in the \qtyrange{50}{60}{nm} range, and decreases logarithmically (characteristic of nucleation and expansion) starting at \SI{75}{nm}.

\paragraph{Prisms and Cylinders}

As particle size increases, the five prism variations (including the cube and rounded prisms) and three cylinders share a common trend. They begin with coherent rotation, then enter a transition regime where the bulk magnetization tilts coherently before large regions nucleate simultaneously. %
Finally, they shift into a pure nucleation-and-expansion regime where one or more distinct nucleation sites form and the remaining magnetization does not move significantly until reached by the propagating domain wall.
As explained in Sec.~\ref{sec:incoherent}, the large transverse demagnetizing field creating a torque on the magnetic moments at the nucleation site is what causes them to flip.
Because there are no defects to pin domain walls, the domain wall propagates immediately through the entire particle \cite{exl2019magnetic,coey2010magnetism}.

{\textit{Cube:}} The cube transitions from coherent at \SI{5}{nm}, to quasi-coherent at \SI{7}{nm}, to incoherent at \SI{9}{nm}.
From 9 to about \SI{14}{nm}, the cube exhibits a transitional reversal mode in which a large fraction of the magnetization tilts away from the easy axis before reversal initiates over a broad region including a corner or near multiple corners. %
Earlier micromagnetic studies of ferromagnetic cubes identified nonuniform flower and vortex configurations as characteristic magnetic states \cite{schabes1988magnetization,kronmuller2003micromagnetism,rave1998magnetic,hertel2002finite}. The pre-reversal state of our cube resembles the flower state. Schabes and Bertram \cite{schabes1988magnetization} found approximately coherent rotation at small sizes followed by vortex-mediated reversal at larger sizes, whereas our cube instead enters the transitional reversal regime described above. Newell and Merrill \cite{newell1998the} showed that the flower state can undergo a continuous curling instability before switching, with the largest deviations occurring away from the corners; we do not observe this instability.
From 15 to \SI{19}{nm},
the reversal can be described as nucleation and expansion starting from two corners.
From 20 to \SI{500}{nm}, nucleation and expansion initiates at one corner, as shown in Fig.~\ref{fig:nucsites-100}, but for 700 and \SI{1000}{nm}, it initiates in the middle of an edge.
The shift from corner to edge is discussed in Sec.~\ref{subsec:nucsiteshift}.

    {\textit{Rectangular Prism:}} The rectangular prism exhibits quasi-coherent rotation at \SI{5}{nm} and enters a transitional regime from 7 to about \SI{15}{nm}
where nucleation initiates throughout a central region along the long axis.
From about 15 to \SI{20}{nm}, reversal initiates at the middle of a long transverse edge (parallel to the $x$-axis) and expands through the particle. From 30 to \SI{75}{nm}, nucleation initiates at a corner, and from 100 to \SI{1000}{nm}, it returns to the middle of a long transverse edge (see Fig.~\ref{fig:nucsites-100}).
The \Ndfeb{} square prisms simulated by Thielsch et al. \cite{thielsch2013dependence} with aspect ratios less than or equal to $1/4$ and volumes greater than or equal to \SI{4e6}{nm^3} (equivalent to a sphere with diameter $\geq\SI{200}{nm}$) also nucleated at the middle of a long edge, in agreement with our rectangular prisms.
The shifts between corner and edge are discussed in Sec.~\ref{subsec:nucsiteshift}.

    {\textit{Rounded Rectangular Prism:}} Rounding the corners and edges slightly shifts the edge nucleation site for 15 to \SI{20}{nm} from directly on a long edge toward the adjacent $xy$-face and slightly shifts the corner nucleation site for \SI{40}{nm} and larger to a spot on the $xy$-face near the corner, as shown in Fig.~\ref{fig:nucsites-100}. Unlike the unrounded version, the \SI{30}{nm} size is transitional: its nucleation site is roughly halfway between the middle of a long edge and an adjacent corner.
Furthermore, the nucleation site remains near the corner up to \SI{1000}{nm} rather than transitioning back to the middle of an edge.

{\textit{Rotated Rectangular Prism:}} Rotating the rectangular prism \SI{90}{\degree} so that the long dimension aligns with the $z$-axis practically eliminates edge nucleation.
At \SI{7}{nm}, a central region along the $z$-axis nucleates first and the domain wall propagates to both ends.
At 10 and \SI{12}{nm}, nucleation begins at a corner on each end and the domain walls propagate to the middle. From 15 to \SI{500}{nm}, nucleation initiates at a corner on one end (see Fig.~\ref{fig:nucsites-100}), and the domain wall propagates to the opposite end. For the \SI{1000}{nm} particle, the nucleation site is mesh-dependent (see Supplemental Material~\cite{supplemental}).

    {\textit{Rounded Rotated Rectangular Prism:}} Rounding the rotated rectangular prism hardly changes the nucleation processes and transition sizes observed for the unrounded version. The corner nucleation sites are slightly shifted toward the adjacent $xy$-face, as shown in Fig.~\ref{fig:nucsites-100}, which is consistent with the rounded rectangular prism discussed above. %

    {\textit{Elongated Cylinder:}} The elongated cylinder behaves similarly to the rotated rectangular prism, which shares a similar aspect ratio: nucleation occurs at both ends for \SI{10}{nm} and, for sizes from 15 to \SI{1000}{nm}, it occurs at a spot on the rim at one end (shown in Fig.~\ref{fig:nucsites-100}).

{\textit{Cylinder:}} Similar to the elongated cylinder, the cylinder (equal height and diameter) nucleates at a spot on both rims at 12 and \SI{15}{nm}, and from 20 to \SI{1000}{nm}, nucleation initiates at a spot on one rim (see Fig.~\ref{fig:nucsites-100}).

    {\textit{Flattened Cylinder:}} Following the coherent rotation regime, the first reversal mode of the flattened cylinder involves the flipping of a central core along the $z$-axis. A transitional step toward this mode appears at \SI{10}{nm}, and the mode is fully established at sizes from 13 to \SI{15}{nm}. At \SI{20}{nm}, the flattened cylinder behaves like the oblate spheroid of the same size (these shapes share the same aspect ratio). The bulk magnetization begins curling around the $z$-axis before nucleation initiates at a spot on one rim (see Fig.~\ref{fig:nucsites-100}) and expands toward the opposite side. At 25 and \SI{30}{nm}, the flattened cylinder again behaves similarly to the oblate spheroids of the same size: the domain wall propagates from a spot on one rim around the entire rim, similar to the sphere in Fig.~\ref{fig:nucsites-100}, leaving a central core through the cylinder (along with a section of the opposite rim) as the last to reverse. From 40 to \SI{1000}{nm}, the bulk magnetization no longer curls, and the domain wall again propagates from a spot on a rim to the opposite side of the particle. Figure~\ref{fig:HcVSsize} shows that the \Hc{} size dependence of the flattened cylinder and oblate spheroid are similar up to \SI{30}{nm}. Above this size, \Hc{} of the flattened cylinder decreases significantly while that of the oblate spheroid settles to a constant value. This suggests that, up to \SI{30}{nm}, the flattened cylinder exhibits a localized curling mode, acting as an intermediate state between coherent rotation and nucleation-and-expansion.

\subsection{Transverse Demagnetizing Field}
\label{sec:Hdperp}

Section~\ref{sec:Hc} showed that, as particle size increases, the \Hc{} values become increasingly grouped by local roundness rather than by aspect ratio. As discussed in Sec.~\ref{sec:incoherent}, the local transverse demagnetizing field, \Hdperp{}, is expected to play an important role in nucleation at geometric features such as corners and edges of a rectangular prism. We therefore examine whether the size- and shape-dependence of \Hdperp{} can explain the trends in \Hc{} observed in Fig.~\ref{fig:HcVSsize}.
Additionally, in Sec.~\ref{subsec:nucsiteshift}, we use \Hdperp{} to analyze the corner-to-edge shift in the nucleation site of rectangular prisms.

\begin{figure}[tbph]
    \includegraphics[width=0.48\textwidth]{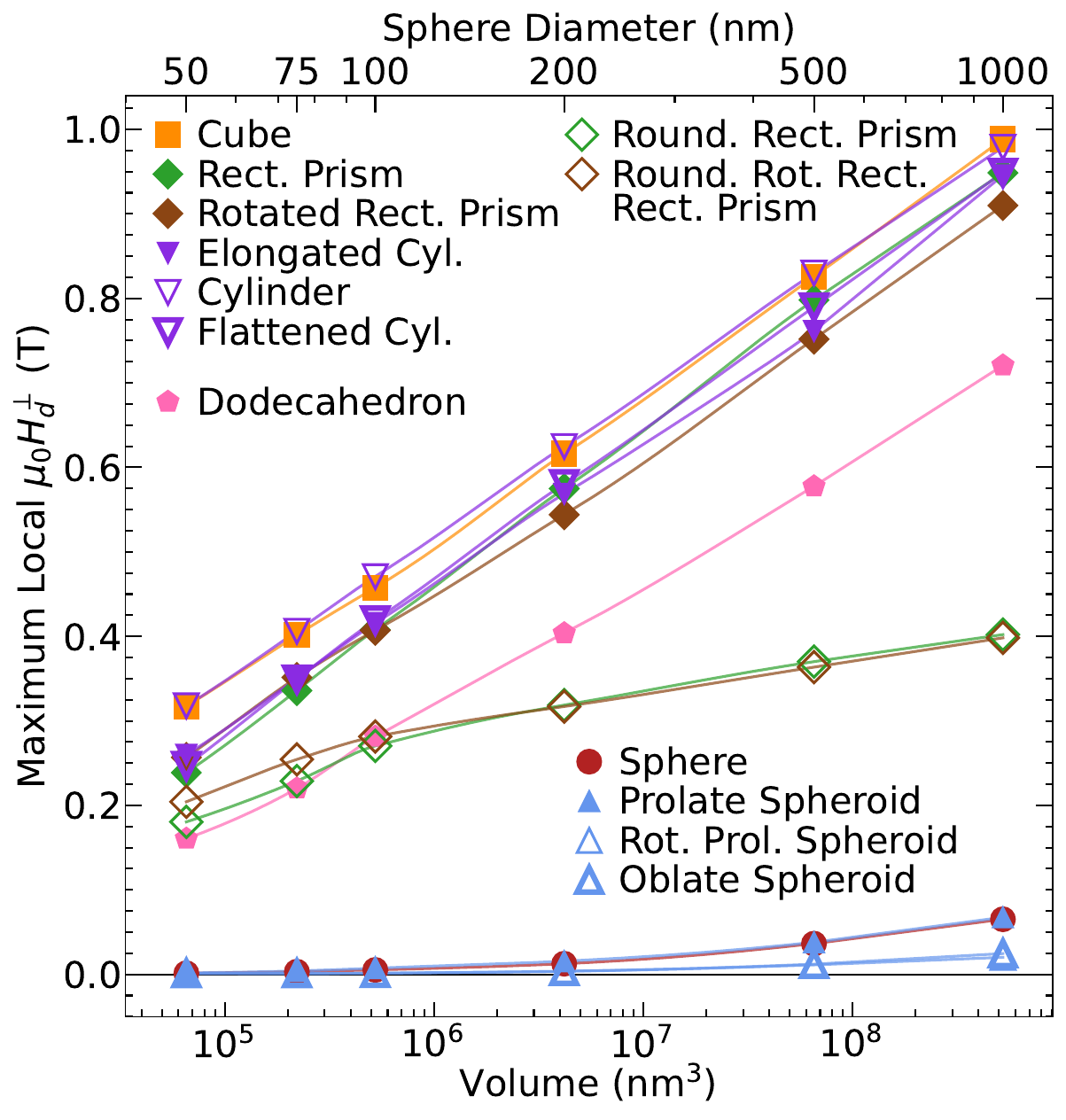}
    \caption{Maximum local transverse demagnetizing field, \Hdperp{}, at zero external field as a function of particle size.
Each value is the largest \SI{1000}{nm^3} volume average obtained from the near-surface search described in Sec.~\ref{sec:methods-demag}.
Solid curves connecting data points are guides for the eye.
The legend is grouped according to the shape families that emerge at large sizes: sharp prisms and cylinders, the dodecahedron, rounded prisms, and spheroids.
    }
    \label{fig:Hdtrans}
\end{figure}

Figure~\ref{fig:Hdtrans} shows the maximum near-surface local transverse demagnetizing field, $\mun\Hdperp$, at zero external field for all particle shapes from 50 to \SI{1000}{nm}. The near-surface search and choice of zero external field are described in Sec.~\ref{sec:methods-demag}. Extending the search throughout the entire particle volume does not change the qualitative shape-family ordering or size-dependent trends reported in this section.

The shape-family organization observed for \Hc{} in Fig.~\ref{fig:HcVSsize} reappears in Fig.~\ref{fig:Hdtrans}, with larger \Hdperp{} generally associated with smaller \Hc{}.
Throughout the plotted size range, the four spheroids have very small \Hdperp{}, while the six sharp prisms and cylinders have the largest values. The two rounded prisms and the dodecahedron lie between these groups.
Thus, with increasing size, the separation of \Hdperp{} according to local roundness becomes increasingly clear, mirroring the separation of \Hc{} in Fig.~\ref{fig:HcVSsize}.

Compared with local roundness, aspect ratio changes \Hdperp{} only slightly within a shape family and not in a consistent order. For example, the two rounded prisms have nearly identical \Hdperp{} over much of the plotted size range despite their opposite orientations, and \Hdperp{} of the three cylinders does not order monotonically with aspect ratio.
In contrast, \Hc{} is consistently ordered by aspect ratio throughout the entire studied size range for the cylinders, the spheroids, the sharp rectangular prisms (including the cube), and the rounded rectangular prisms.
Aspect ratio can thus influence \Hc{} without producing a corresponding systematic change in \Hdperp{}, because \Hdperp{} alone does not determine \Hc{}, as discussed below.

For the non-ellipsoidal particles, we refer to the geometric features with particularly large local \Hdperp{} as weak spots, since these are regions where nucleation is inclined to occur (Sec.~\ref{sec:incoherent}). The largest local \Hdperp{} generally occurs at the same types of geometric features where nucleation is observed in Sec.~\ref{subsec:description}: corners or edges perpendicular to the $z$-axis in rectangular prisms, rims in cylinders, vertices or edges in the dodecahedron, and spots on an $xy$-face near the rounded corners of the rounded rectangular prisms.
At these locations, the enhanced \Hdperp{} tilts the total effective field (the vector sum of the external, demagnetizing, and exchange fields) away from the easy axis, applying a torque on the magnetic moments and promoting nucleation.
Whether nucleation occurs, however, depends on a local switching condition: the magnitude of the local total effective field must exceed the Stoner-Wohlfarth switching field evaluated at its tilt angle (embedded Stoner-Wohlfarth model, Sec.~\ref{sec:incoherent}). By increasing this tilt, a larger \Hdperp{} lowers the local switching threshold and allows nucleation at a smaller reverse external field. This provides a general physical explanation for why sharp corners and edges reduce \Hc{} in the nucleation-and-expansion regime.
Because nucleation depends on the total effective field rather than on \Hdperp{} alone, the location of the maximum \Hdperp{} does not always coincide with the observed nucleation site, as examined further for corner and edge sites in rectangular prisms in Sec.~\ref{subsec:nucsiteshift}.

\Hdperp{} of the spheroids requires a different interpretation. Above the coherent rotation size, they reverse through localized curling rather than nucleation and expansion from a weak spot, and their aspect-ratio dependence is captured directly by the demagnetizing factor $N_z$ in the curling nucleation field, Eq.~\ref{eq:curling}. Consequently, the near-surface location of the maximum \Hdperp{} for a spheroid should not be interpreted as its nucleation site. 
Including the spheroids in Fig.~\ref{fig:Hdtrans} is meant to demonstrate that ellipsoidal particles generate much smaller local \Hdperp{} than non-ellipsoidal shapes.

The size dependence of \Hdperp{} for the non-ellipsoidal shapes is consistent with the logarithmic behaviour expected from the work of Bance et al. \cite{bance2014grain} (see Sec.~\ref{sec:incoherent}). Motivated by Eq.~\ref{eq:log}, we fitted $\mun\Hdperp = s_1\ln(D/\delta_\text{B})+s_0$ to the data in Fig.~\ref{fig:Hdtrans} from 100 to \SI{1000}{nm}, the same size range used for the logarithmic fits of \Hc{} versus size in Sec.~\ref{sec:validation}. Here, $D$ is still the particle size in terms of sphere diameter and $s_0$ and $s_1$ are fitting parameters.

The fits give coefficients of determination $R^2\geq0.993$ for every non-ellipsoidal shape, comparable to or higher than those obtained from the \Hc{} fits in Table~\ref{tab:lnfits}. This is consistent with the proposed physical origin of the approximately logarithmic \Hc{} dependence: near-surface \Hdperp{} itself increases logarithmically with particle size, whereas \Hc{} depends on the local switching condition described above and therefore need not follow this dependence exactly. Thus, our simulations are consistent with the logarithmic increase of near-surface \Hdperp{} previously proposed to underlie the logarithmic decrease of \Hc{} in the nucleation-and-expansion regime. Although our \Hdperp{} is averaged over a near-surface material volume rather than evaluated at a single point at fixed distance from an edge, as done by Bance et al.~\cite{bance2014grain}, the logarithmic size dependence is retained.

The fitted slopes show that the growth rate of \Hdperp{} depends strongly on local roundness. As size increases from 100 to \SI{1000}{nm}, \Hdperp{} increases by approximately \SI{0.52}{T} for the sharp prisms and cylinders, compared with only \SI{0.12}{T} for the rounded prisms.
The dodecahedron increases by approximately \SI{0.44}{T} over the same range.
This difference becomes substantial at large sizes: for the \SI{1000}{nm} rectangular prisms, rounding the corners and edges by only \SI{5}{\%} of the longest edge reduces \Hdperp{} by approximately \SI{60}{\%}.
The more rapid growth of \Hdperp{} for sharper particles is consistent with their more rapid decrease in \Hc{} with increasing size.

For particles with sharp edges and corners, this size dependence arises because the demagnetizing field becomes singular at these features, increasing logarithmically as they are approached \cite{rave1998corners,bance2014grain}.
As the particle grows, our averaging volume used to calculate \Hdperp{}, which has a fixed size and extends to the surface (Sec.~\ref{sec:methods-demag}), is effectively brought closer to the singularity, so that the averaged \Hdperp{} increases approximately logarithmically.

This singularity, which arises only at sharp edges and corners \cite{rave1998corners}, is removed in the rounded rectangular prisms, so the demagnetizing field is finite on their smooth surfaces. Because the rounding radius scales with particle size, the corners and edges do not become relatively sharper as the particle grows.
Thus, although the near-surface \Hdperp{} of the rounded prisms is well described logarithmically over \qtyrange{100}{1000}{nm}, it is expected to approach the finite value at the surface at larger sizes. The corresponding \Hc{} curves in Fig.~\ref{fig:HcVSsize} already decrease more slowly than logarithmically at larger sizes, resulting in the rounded prisms having the lowest $R^2$ values in the \Hc{} fits (Table~\ref{tab:lnfits}).

As a consistency check, we compared our zero-field \Hdperp{} values with those measured just before nucleation for the 75 and \SI{100}{nm} particles. The latter measurements were taken with $\mun\Hext$ approximately \SI{0.2}{mT} before $\mun\Hc$, when no reversed magnetic moments were present in the particle. The broad shape ordering was retained: \Hdperp{} of the spheroids remained well below the non-ellipsoidal particles, and rounding the prisms continued to significantly reduce \Hdperp{} for both prism orientations. However, the separation between the non-ellipsoidal shape families became less distinct as the particles approached nucleation, consistent with their increasingly geometry-dependent local magnetic states. The zero-field measurements therefore provide a cleaner comparison of the geometry-dependent demagnetizing fields that influence the ordering of \Hc{} between shapes.

A similar influence of local geometric features was reported by Sepehri-Amin et al.~\cite{sepehri2016micromagnetic}, who found that the demagnetizing field near the nucleation site of \SI{2.4e4}{nm^3} \Ndfeb{} grains increased as the particle geometry changed from a sphere toward sharper shapes, consistent with our results.

Together, these results show that the maximum local \Hdperp{} connects particle geometry to \Hc{} in the nucleation-and-expansion regime.
Sharp corners, edges, and rims generate a large \Hdperp{} that promotes nucleation, whereas rounding these features suppresses \Hdperp{} and increases the external field required for nucleation.

\subsubsection{Corner-to-Edge Shift in Nucleation Site}
\label{subsec:nucsiteshift}

For six of the nine non-ellipsoidal shapes,
the type of geometric feature at which nucleation occurs
remains the same across particle sizes in the nucleation-and-expansion regime, although the particular corner, edge, vertex, or rim can vary.
For the cube, rectangular prism, and rounded rectangular prism, on the other hand,
the nucleation site varies between a corner and the middle of an edge.
The rectangular and rounded rectangular prisms undergo a change from edge to corner nucleation in the ranges \qtyrange{20}{30}{nm} and \qtyrange{20}{40}{nm}, respectively. The rectangular prism subsequently experiences a change from corner back to edge in the range \qtyrange{75}{100}{nm}. The cube undergoes a change from corner to edge in the range \qtyrange{500}{700}{nm}.
In all cases of edge nucleation, the nucleating edge is perpendicular to the $z$-axis, consistent with the square prisms of Thielsch et al. \cite{thielsch2013dependence}.
Moreover, when the edges perpendicular to the $z$-axis have different lengths, nucleation occurs on one of the longer edges.

To investigate the preference for particular corner and edge nucleation sites for rectangular prisms,
we used the analytical cuboid expressions of Engel-Herbert and Hesjedal~\cite{engel2005calculation} to calculate the demagnetizing field of a rectangular prism uniformly magnetized along the $z$-axis.
The transverse component, \Hdperp{}, was probed inside the prism along evaluation lines parallel to the edges but displaced diagonally inward by $\sqrt{\Aex/(\mun M_s^2/2)}=\SI{2.79}{nm}$. The evaluation lines join near corners, producing a smaller, concentric rectangular prism with a diagonal displacement of \SI{3.42}{nm} from each corner and a perpendicular distance of \SI{1.97}{nm} from each face.

\begin{figure}[t]
    \includegraphics[width=0.48\textwidth]{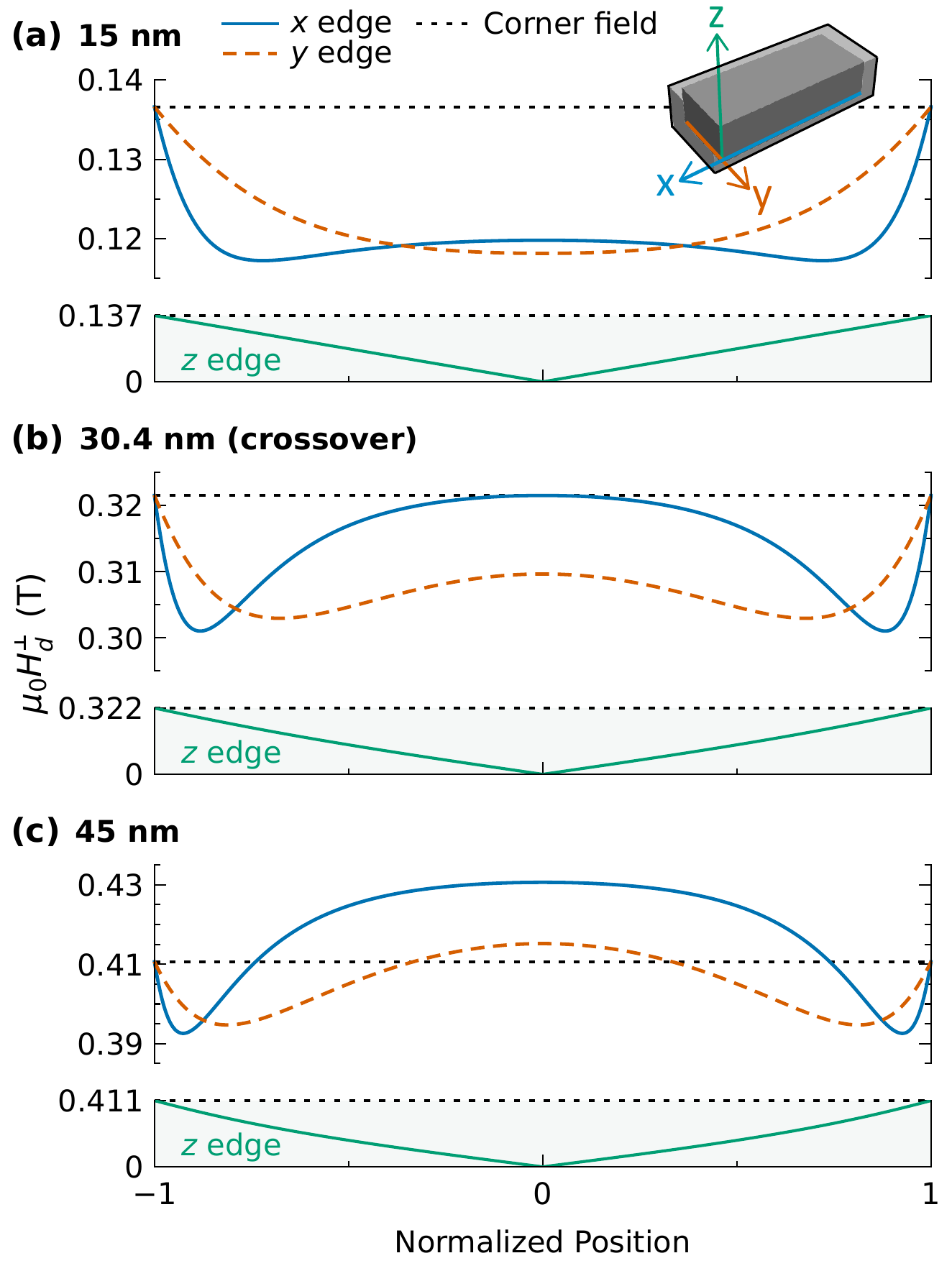}
	\caption{
Analytical local transverse demagnetizing field, \Hdperp{}, calculated using the expressions of Ref.~\cite{engel2005calculation}, of a (a) 15, (b) 30.4, and (c) \SI{45}{nm} rectangular prism uniformly magnetized along the $+z$-axis. \Hdperp{} is evaluated along paths parallel to the $x$ edges (solid blue), $y$ edges (dashed orange), and $z$ edges (green, on separate vertical axes) of an inner, concentric rectangular prism, whose edges are a diagonal distance of \SI{2.79}{nm} from the main prism edges and whose corners are a diagonal distance of \SI{3.42}{nm} from the main prism corners. The inset in (a) shows the main prism (outlined in black) and the inner prism (dark grey) with the evaluation paths, not to scale. Normalized positions $0$ and $\pm1$ denote the edge midpoint and corners, respectively, of the inner prism. The horizontal black line (corner field) indicates \Hdperp{} at the corners of the inner prism, where all three paths meet.
}
    \label{fig:HdperpEdges}
\end{figure}

Figure~\ref{fig:HdperpEdges} shows the resulting \Hdperp{} profiles along an $x$, $y$, and $z$ edge of our rectangular prism ($(a,b,c)=(20,8,5)$, Fig.~\ref{fig:shapes}(d)).
At the midpoint of an edge parallel to the $z$-axis, \Hdperp{} vanishes for every size. The torque on the magnetic moments at these locations is therefore small, explaining why edge nucleation is not observed on $z$ edges.
For edges perpendicular to the $z$-axis, \Hdperp{} is larger at the midpoint of the longer edge, i.e., the $x$ edge in Fig.~\ref{fig:HdperpEdges}. This is consistent with our simulations, in which edge nucleation in the rectangular prism occurs at the midpoint of an $x$ edge.

For the \SI{30.4}{nm} rectangular prism, labelled as the crossover size in Fig.~\ref{fig:HdperpEdges}, the analytical \Hdperp{} near a corner and near the midpoint of an $x$ edge become equal, with $\mun\Hdperp=\SI{0.322}{T}$. For smaller particles, represented by the \SI{15}{nm} panel in Fig.~\ref{fig:HdperpEdges}, \Hdperp{} is largest near the corners. For larger particles, represented by the \SI{45}{nm} panel, \Hdperp{} is largest at the $x$ edge midpoint.
We performed the same calculations for the cube and rotated rectangular prism ($(a,b,c)=(5,8,20)$, Fig.~\ref{fig:shapes}(f)).
For all three aspect ratios, the Supplemental Material~\cite{supplemental} provides plots of \Hdperp{} near a corner and near the midpoint of the longest edge perpendicular to the $z$-axis as a function of particle size. Each shape has one crossover size at which \Hdperp{} of the edge midpoint surpasses that of the corner. As the aspect ratio is varied from $(a,b,c)=(20,8,5)$ to $(1,1,1)$ to $(5,8,20)$, this crossover size increases from 30.4 to 40.1 to \SI{67.6}{nm}.

Though \Hdperp{} heavily influences both \Hc{} and the nucleation site, the crossover sizes from the analytical \Hdperp{} calculations are not quantitative predictions of the size at which the nucleation site transitions from corner to edge.
For instance, the rectangular prism changes from corner to edge nucleation at \qtyrange{75}{100}{nm} in the simulations, while its calculated crossover size is only \SI{30.4}{nm}. Likewise, the cube transitions at \qtyrange{500}{700}{nm} rather than near \SI{40.1}{nm}. The rotated rectangular prism remains nucleating at the corner up to \SI{1000}{nm}, despite its crossover size of \SI{67.6}{nm}.
Therefore, a change in which location has the largest \Hdperp{} at our fixed evaluation distance is not, by itself, sufficient to determine the nucleation site.

To account for the full local switching condition rather than \Hdperp{} alone, we also applied a simplified single-particle implementation of the embedded Stoner-Wohlfarth model described in Sec.~\ref{sec:incoherent}. For sizes from 50 to \SI{1000}{nm}, the model reproduces our simulated \Hc{} of the three rectangular-prism aspect ratios reasonably well, underestimating it by between \SI{1.5}{\%} and \SI{5.4}{\%}. It also consistently identifies either a corner or the midpoint of a longer edge perpendicular to the $z$-axis as the nucleation site. However, it does not quantitatively reproduce the simulated particle sizes at which the nucleation site transitions from corner to edge. Further details of our implementation and results are included in the Supplemental Material~\cite{supplemental}.

These results show that \Hdperp{} and the local total-effective-field criterion successfully identify geometric weak spots and help explain the overall \Hc{} magnitude and shape ordering, but the corner-to-edge transition depends on additional details, such as the nonuniform magnetization that develops before switching \cite{exl2019magnetic}.

\subsection{Rounding Edges and Corners}
\label{sec:rounding}

From Fig.~\ref{fig:HcVSsize}, we find that the increase in coercive field due to rounding the corners and edges of the rectangular and rotated rectangular prisms (with a radius of \SI{5}{\%} of the longest edge) grows with particle size. At \SI{50}{nm}, rounding increases $\mun\Hc$ for these two shapes by \qtyrange{0.2}{0.3}{T} (\qtyrange{2.9}{4.2}{\%}), whereas at \SI{1000}{nm}, the increase reaches \qtyrange{0.7}{0.8}{T} (\qtyrange{14}{16}{\%}).
This makes rounding the edges and corners of grains an attractive strategy for increasing the coercive field of commercial permanent magnets, which typically have micron-scale grains. %
If the particles are packed in a regular grid with infinitesimally thin grain boundaries, the particular rounding radius used here reduces the packing fraction from 1 (a fully filled volume) to only 0.965. Thus, a substantial increase in \Hc{} can be achieved with only a small reduction in magnetic volume.

\begin{figure}[tbph]
    \includegraphics[width=0.48\textwidth]{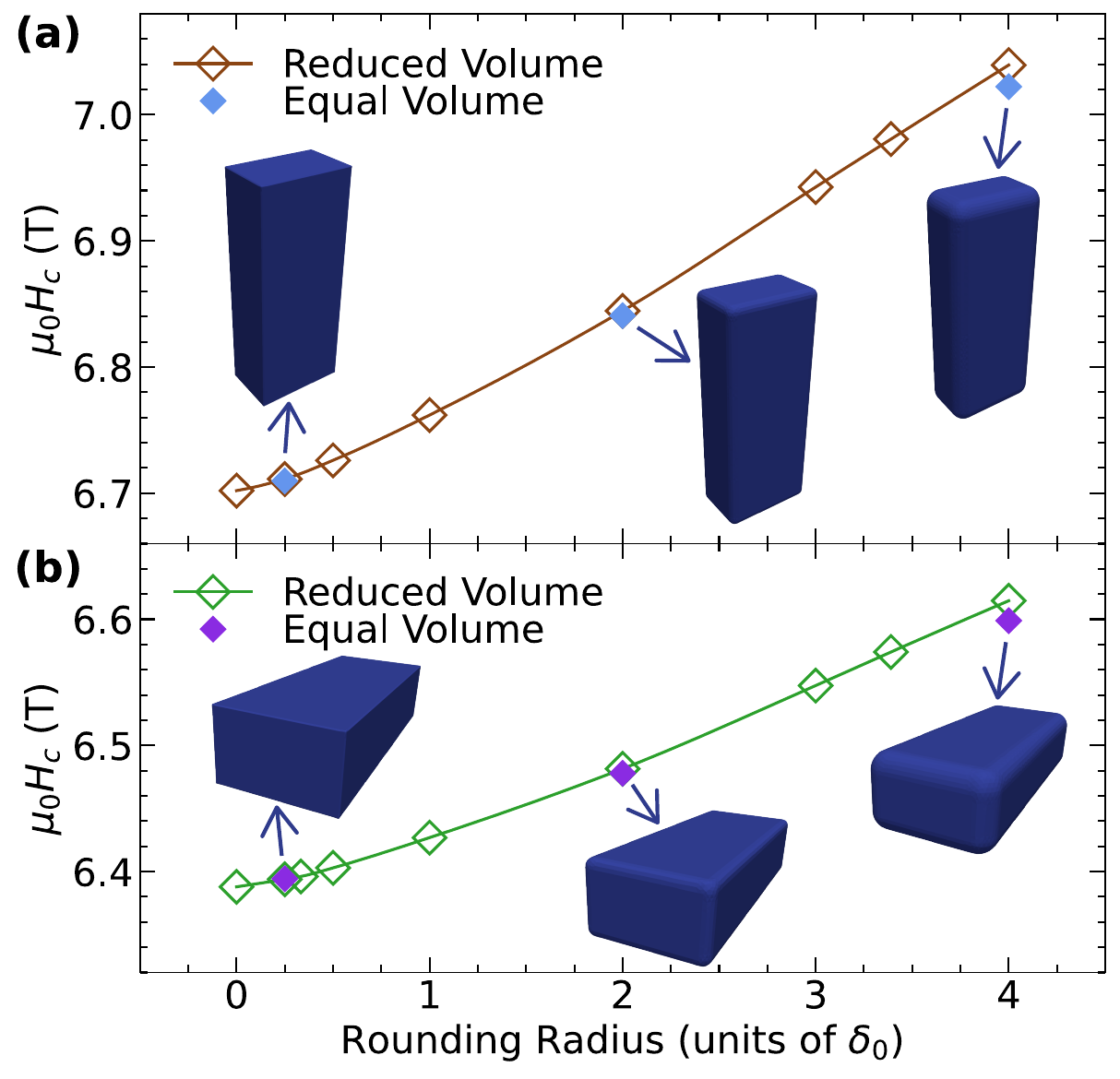}
    \caption{Coercive field of the \SI{50}{nm} (a)~rotated rectangular prism and (b)~rectangular prism as a function of rounding radius (in units of $\Bloch=\SI{1.28}{nm}$). Open points represent prisms with reduced volume; filled points represent prisms scaled to have a volume equal to that of the unrounded prism. Solid curves connecting data points are guides for the eye. Inset shapes illustrate rounding radii of $\Bloch/4$, $2\Bloch$, and $4\Bloch$.
}
    \label{fig:rounded}
\end{figure}

In Fig.~\ref{fig:rounded}, we show the effect of rounding the corners and edges of the \SI{50}{nm} rotated rectangular and rectangular prisms as a function of rounding radius between 0 and $4\Bloch=\SI{5.1}{nm}$. The rounding radius used in the rest of the article is $3.39\Bloch=\SI{4.3}{nm}$ for the \SI{50}{nm} size. As the rounding radius increases, \Hc{} increases. One can imagine that increasing the rounding radius even further would make the prisms look like ellipsoids. The \SI{50}{nm} prolate spheroid (long axis is the $z$-axis like the prism in Fig.~\ref{fig:rounded}(a)) has $\mun\Hc=\SI{7.66}{T}$, roughly half a tesla larger than the $4\Bloch$ point in Fig.~\ref{fig:rounded}(a), and the \SI{50}{nm} rotated prolate spheroid (long axis is the $x$-axis like the prism in Fig.~\ref{fig:rounded}(b)) has $\mun\Hc=\SI{7.09}{T}$, also roughly half a tesla larger than the $4\Bloch$ point in Fig.~\ref{fig:rounded}(b).

It is important to know how much of the increase in \Hc{} is due to the reduction in volume of the particle when the edges and corners are rounded off. The three filled points in Fig.~\ref{fig:rounded}(a) and (b) represent \Hc{} of a rounded prism that has been scaled up to have the same volume as the unrounded prism.
As the rounding radius increases, more volume is removed, and the resulting increase in \Hc{} of the ``reduced volume" prisms compared to the ``equal volume" prisms becomes larger. However, these results show that the removal of sharp edges and corners has a much larger effect on \Hc{} than the volume reduction.

Rave et al.~\cite{rave1998corners} showed that the strongest excursion of any magnetic moment during nucleation occurs at a distance of approximately $\sqrt{\Aex/(\mun M_s^2/2)}$ (\SI{2.79}{nm} for \Ndfeb{}) from a sharp edge. They concluded that rounding a sharp edge is not expected to affect \Hc{} if the rounding radius is small compared to this value.
Figure~\ref{fig:rounded} shows that \Hc{} increases continuously with rounding radius, with no critical radius at which rounding begins to matter. Nevertheless, our results agree with the conclusion of Rave et al., as the increase in \Hc{} is slow at radii that are small compared to \SI{2.79}{nm} and more rapid at larger radii. The smallest studied rounding radius, $\Bloch/4=\SI{0.32}{nm}$, increases \Hc{} by only \SI{0.1}{\%} (less than \SI{0.01}{T}), whereas interpolation to a radius of \SI{2.79}{nm} gives an increase of about \SI{2}{\%} (\qtyrange{0.10}{0.16}{T} for the two prism orientations).

The reversal mode remains the same for the \SI{50}{nm} rotated rectangular and rectangular prisms with rounding radii from 0 to $4\Bloch$: nucleation and expansion, with nucleation starting at one corner.
Using the same method as in Sec.~\ref{sec:Hdperp} to obtain the maximum near-surface local transverse demagnetizing field, \Hdperp{}, at zero external field, we found that \Hdperp{} decreases monotonically with increasing rounding radius from 0 to $4\Bloch$ at \SI{50}{nm}. This suggests that the progressive suppression of \Hdperp{} near the original sharp corners and edges is responsible for the monotonic increase in \Hc{}.
Similarly, Bance et al. \cite{bance2014micromagnetics} and Fischbacher et al. \cite{fischbacher2018micromagnetics} obtained an increase in \Hc{} by rounding the ends of a circular cylinder and explained that the rounding lowers the demagnetizing field, strengthening the ends against nucleation.

\subsection{Effect of Second Magnetocrystalline Anisotropy Constant $\mathbf{K_2}$}
\label{sec:K2}

\subsubsection{Coercive Field}

\begin{figure}[tbph]
    \includegraphics[width=0.48\textwidth]{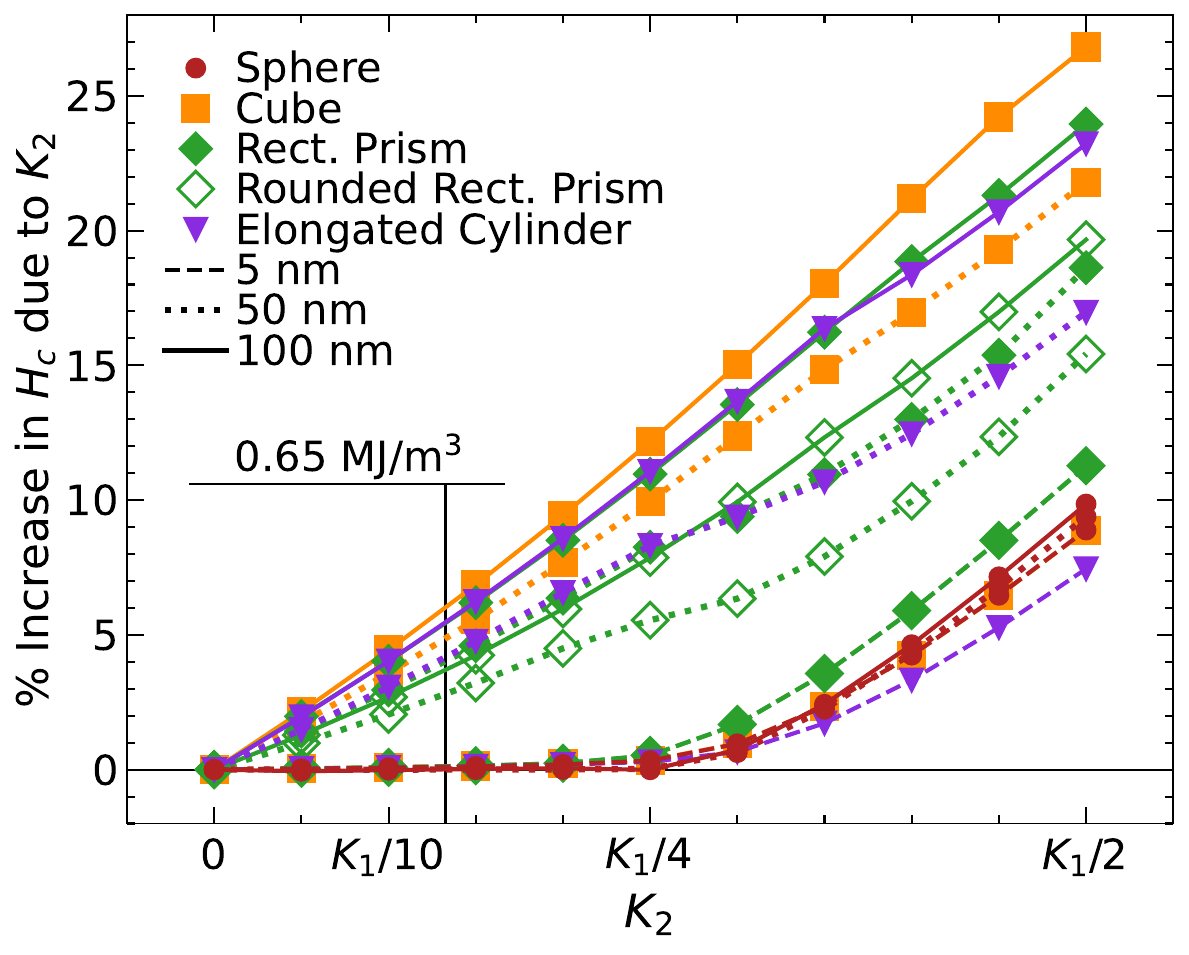}
    \caption{Percent increase in \Hc{} as a function of $K_2$, compared to \Hc{} at $K_2=0$, for five different shapes. The 5, 50, and \SI{100}{nm} sizes are represented by dashed, dotted, and solid lines (guides for the eye), respectively. Note that the curves for the sphere are nearly the same for all sizes, and the \SI{5}{nm} curves for the rectangular and rounded rectangular prisms are nearly the same.
    }
    \label{fig:HcK2range}
\end{figure}

To motivate simulations of \Ndfeb{} particles with $K_2$ in addition to $K_1$, Fig.~\ref{fig:HcK2range} presents the percent increase in \Hc{} due to $K_2$ for five representative shapes and three particle sizes, with $K_1=\SI{4.9}{MJ/m^3}$ and $K_2$ varied from 0 to $K_1/2$.
For the \Ndfeb{} results throughout the remainder of this work, we use $K_2=\SI{0.65}{MJ/m^3}\approx0.13K_1$, marked in Fig.~\ref{fig:HcK2range}.
These simulations use a damping parameter of $\alphaG=1$, as the effect of damping on \Hc{} is negligible (Sec.~\ref{sec:Hc}).

For the \SI{5}{nm} particles (dashed lines in Fig.~\ref{fig:HcK2range}), \Hc{} changes very little for $K_2\leq K_1/4$.
These particles reverse coherently or quasi-coherently and thus follow the Stoner-Wohlfarth switching field, \HSW{}. As shown in Appendix~\ref{app:K2}, for $K_2\leq \Ku/4$, \HSW{} is unaffected by $K_2$ at $\alpha=\SI{0}{\degree}$ and increases only slightly at the external field angle $\alpha=\SI{0.01}{\degree}$ used here.
For $K_2>K_u/4$, however, \HSW{} increases significantly for all $\alpha$. Figure~\ref{fig:HcK2range} correspondingly shows an increase in \Hc{} as $K_2$ increases above $K_1/4$ for the \SI{5}{nm} particles.

At 50 and \SI{100}{nm}, the sphere retains approximately the same $K_2$ dependence as at \SI{5}{nm}, whereas the four non-ellipsoidal shapes show an increase in \Hc{} beginning from $K_2=0$. For these shapes, the percent increase in \Hc{} grows monotonically with $K_2$ and becomes larger with particle size.
At the largest $K_2$ value simulated, $K_2=K_1/2$, the \SI{50}{nm} non-ellipsoidal particles exhibit \Hc{} increases of \qtyrange{15}{22}{\%}, the \SI{100}{nm} non-ellipsoidal particles exhibit even larger increases of \qtyrange{20}{27}{\%}, and the sphere of both sizes experiences an increase of only about \SI{10}{\%}.
Thus, the influence of $K_2$ depends strongly on the particle geometry as well as on the magnitude of $K_2$.

\begin{figure}[tbph]
    \includegraphics[width=0.48\textwidth]{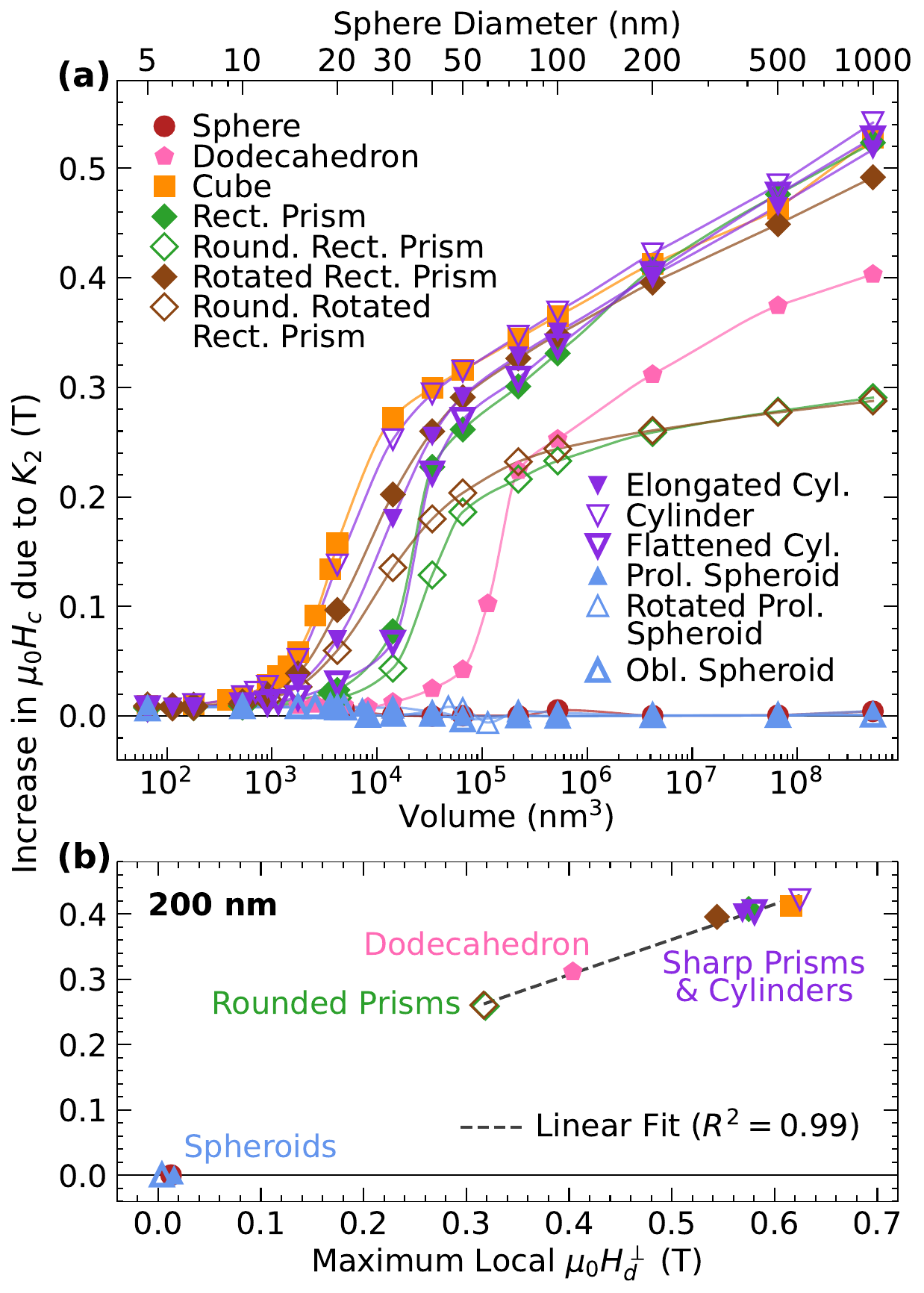}
    \caption{Increase in coercive field due to the inclusion of $K_2=\SI{0.65}{MJ/m^3}$, plotted as $\mun\Hc(K_2)-\mun\Hc(K_2=0)$, as a function of (a) particle size for each shape and (b) maximum local \Hdperp{} at $\Hext=0$ from the $K_2=0$ simulations for the \SI{200}{nm} particles (see Fig.~\ref{fig:Hdtrans}). Graded meshes were used for sizes of \SI{200}{nm} and above. Solid curves connecting data points in (a) are guides for the eye.
The dashed line in (b) is a linear fit to the nine non-ellipsoidal shapes, yielding $R^2=0.99$.
    }
    \label{fig:HcVSsizeK2diff}
\end{figure}

Figure~\ref{fig:HcVSsizeK2diff}(a) focuses on the room-temperature \Ndfeb{} value $K_2=\SI{0.65}{MJ/m^3}$ and shows $\mun\Hc(K_2)-\mun\Hc(K_2=0)$ as a function of size and shape for all particles studied in this work. The full \Hc{} versus size and shape data with $K_2=\SI{0.65}{MJ/m^3}$ are provided in the Supplemental Material~\cite{supplemental}.
A damping parameter of $\alphaG=1$ was used, and for 200, 500, and \SI{1000}{nm}, the same graded meshes used for Fig.~\ref{fig:HcVSsize} were employed. 

Figure~\ref{fig:HcVSsizeK2diff}(a) shows that $K_2$ has very little effect on \Hc{} of the 5 and \SI{10}{nm} particles, which was addressed above. %
For $\alpha=\SI{0.01}{\degree}$, $\HSW/\Ha$ increases from 0.9953 for $K_2=0$ to \qtyrange{0.9963}{0.9965}{} for $K_2=\SI{0.65}{MJ/m^3}$, with the small range arising from the shape dependence of \Ku{} (Appendix~\ref{app:K2}).
Figure~\ref{fig:HcVSsizeK2diff}(a) shows that the \SI{5}{nm} particles exhibit a small increase in \Hc{}. At \SI{5}{nm}, the simulated \Hc{} values agree with the corresponding $K_2$-dependent \HSW{} values to within \SI{0.11}{\%}.
As size increases up to \SI{1000}{nm}, \Hc{} of the four spheroids remains practically unaffected by $K_2$, while \Hc{} of all nine non-ellipsoidal shapes is improved by $K_2$.
For the non-ellipsoidal shapes, the increase in \Hc{} grows rapidly through the transition to incoherent reversal and then continues to grow more gradually in the nucleation-and-expansion regime.
Starting at \SI{40}{nm}, a pattern emerges: the sharp rectangular prisms and cylinders have the largest increase in \Hc{}, the dodecahedron and rounded rectangular prisms are intermediate, and the spheroids have practically no increase.
The dodecahedron, which we found earlier to have sphere-like behaviour up to \SI{40}{nm} and to transition to nucleation-and-expansion at \SI{60}{nm} and above, follows the same pattern here. It has only a small increase in \Hc{} in its sphere-like regime, a transitional increase at 50 and \SI{60}{nm}, and a similar increase to the other non-ellipsoidal shapes at \SI{75}{nm} and above.

The increase in \Hc{} of the non-ellipsoidal particles due to $K_2$ can be understood using the embedded Stoner-Wohlfarth model (Sec.~\ref{sec:incoherent}). In this model, nucleation occurs where the magnitude of the total effective field exceeds the switching field for coherent rotation, \HSW{}, evaluated at the tilt angle of the total effective field. \HSW{} is evaluated with $K_1$ in place of $K_u$, since the shape anisotropy is included through the demagnetizing field. We calculate \HSW{} with $K_2>0$ in Appendix~\ref{app:K2}. For $K_2\leq K_1/4$, including $K_2$ does not change \HSW{} at a field angle of \SI{0}{\degree}, but it increases \HSW{} at all nonzero angles. The increase is largest at \SI{90}{\degree}, where $\HSW=(2K_1+4K_2)/(\mun M_s)$. The total effective field near the nucleation site is tilted from the easy axis in part by the transverse demagnetizing field, \Hdperp{}. Therefore, $K_2$ raises the local switching threshold, \HSW{}, requiring a larger reverse external field to initiate nucleation.

Figure~\ref{fig:HcVSsizeK2diff}(b) demonstrates the connection between the local \Hdperp{} and the increase in \Hc{} due to $K_2$.
Using \SI{200}{nm} as a representative size, the maximum near-surface \Hdperp{} at $\Hext=0$ from the $K_2=0$ simulations, previously presented in Fig.~\ref{fig:Hdtrans} and discussed in Sec.~\ref{sec:Hdperp}, is plotted against the increase in \Hc{} due to $K_2$.
\Hdperp{} here provides a measure of the baseline geometry-dependent local \Hdperp{} before $K_2$ is introduced.
The nine non-ellipsoidal shapes exhibit a strong linear relationship, with a linear fit yielding $R^2=0.99$.
The rounded rectangular prisms have a relatively small \Hdperp{} and a correspondingly small increase in \Hc{}, the dodecahedron is intermediate, and the sharp rectangular prisms and cylinders have both the largest \Hdperp{} and the largest $K_2$-induced increase in \Hc{}.
The four spheroids are included for comparison and cluster near the origin, illustrating both their very small \Hdperp{} and the negligible effect of $K_2$ on their \Hc{}. They are not included in the fit because they reverse through curling rather than nucleation and expansion.
The linear relationship between the $K_2$-induced increase in \Hc{} and \Hdperp{} is not unique to the \SI{200}{nm} example shown in Fig.~\ref{fig:HcVSsizeK2diff}(b).
It is already visible at \SI{50}{nm} ($R^2=0.79$) and becomes strong from \SI{75}{nm} onward, with $R^2=0.97$ and 0.98 for 75 and \SI{100}{nm}, respectively, and $R^2=0.99$ for 200, 500, and \SI{1000}{nm}.

This strong relationship is consistent with the embedded Stoner-Wohlfarth explanation and shows that $K_2$ does not increase \Hc{} simply by strengthening the overall magnetocrystalline anisotropy.
Sharper particles have larger geometry-induced \Hdperp{}, which contributes to a larger tilt of the local total effective field from the easy axis at weak spots.
Because including $K_2$ raises \HSW{} only for nonzero field angles, it increases \Hc{} more in sharper particles than in rounder particles.
As a result, $K_2$ partially reduces the differences in \Hc{} between sharp and rounded particles.
For example, for the 50, 100, and \SI{1000}{nm} rectangular prisms, rounding increases \Hc{} by 2.9, 4.4, and \SI{16}{\%}, respectively, when $K_2=0$; when $K_2$ is included, the corresponding increases are reduced to 1.7, 2.7, and \SI{10}{\%}.
In absolute terms, for \SI{1000}{nm}, rounding increases $\mun\Hc$ by \SI{0.79}{T} when $K_2=0$ and by \SI{0.56}{T} when $K_2=\SI{0.65}{MJ/m^3}$.
Thus, $K_2$ reduces but does not eliminate the benefit of rounding.

\subsubsection{Nucleation Sites and Reversal Modes}

The inclusion of $K_2=\SI{0.65}{MJ/m^3}$ does not significantly alter the reversal behaviour described in Sec.~\ref{sec:nucsite}. Here, we summarize the small differences that do occur.
The Supplemental Material~\cite{supplemental} includes a table mirroring Table~\ref{tab:coh-check} for simulations performed with $K_2$, including \sigmax{} for $\alphaG=1$ and 0.1 and reversal-mode classifications for $\alphaG=1$.
For $\alphaG=1$, $K_2$ causes only three minor differences in the reversal-mode classification.
For the \SI{7}{nm} rectangular and rounded rectangular prisms, reversal is more clearly incoherent with $K_2$ than without and, therefore, $*/\dagger$ is replaced by $\dagger$. Similarly, but in the opposite sense, the \SI{11}{nm} cylinder changes from $\dagger$ to $*/\dagger$ when $K_2$ is included. These borderline differences may reflect the sampling of the saved magnetization vector field data and do not affect our conclusions.

The overall trends in \sigmax{} remain the same with and without $K_2$.
As for $K_2=0$, except for particles reversing by curling or curling-like modes, $\sigma$ remains below \SI{5}{\degree} up to $\overline{\theta}=\SI{25}{\degree}$ for both damping parameters.
Including $K_2$ also increases the smallest size for which $\Hc<0.999\HSW$ for three shapes: from 12 to \SI{17}{nm} for the cube, from 12 to \SI{20}{nm} for the cylinder, and from 20 to \SI{25}{nm} for the flattened cylinder.

For some shapes, $K_2$ also shifts the transition sizes between the reversal mechanisms described in Sec.~\ref{subsec:description}. These changes include the competition between corner and edge nucleation in the rectangular prism and cube and the size range of localized curling in the flattened cylinder; smaller changes in nucleation site location or multiplicity also occur for some spheroids. The differences are detailed in the Supplemental Material~\cite{supplemental}.

\subsection{Thermal Effects}
\label{sec:thermal}

\begin{figure*}[tbph]
    \includegraphics[width=\textwidth]{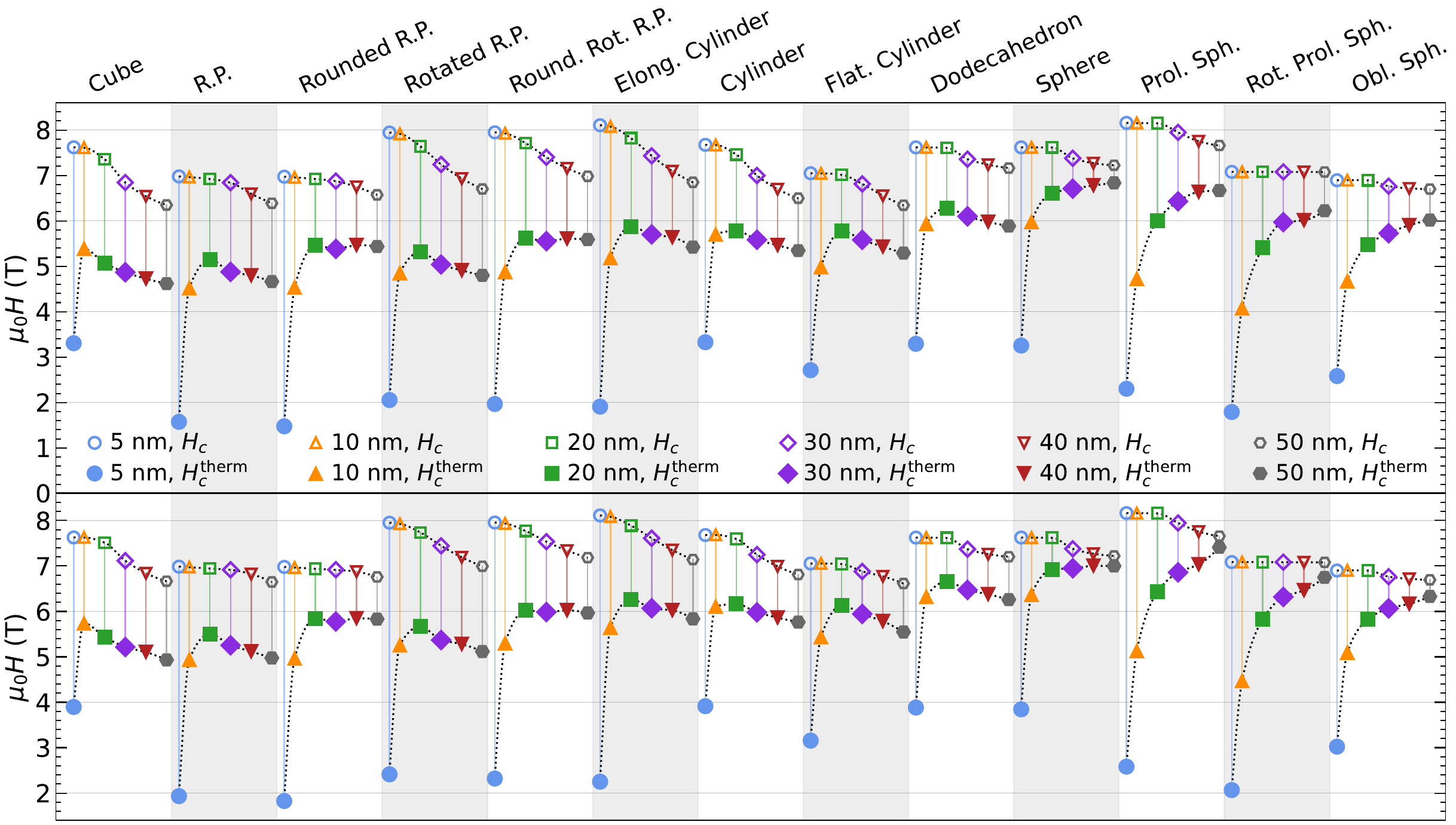}
    \caption{Coercive field for all shapes at sizes of 5, 10, 20, 30, 40, and \SI{50}{nm} for $K_2=0$ (top) and $K_2=\SI{0.65}{MJ/m^3}$ (bottom), with thermally assisted reversal (filled markers, $\mun\Hctherm$) and without thermally assisted reversal (open markers, $\mun\Hc$). The $\mun\Hc$ values in the top panel are from Fig.~\ref{fig:HcVSsize}; the bottom panel uses the corresponding $\mun\Hc$ values from the Supplemental Material~\cite{supplemental}. R.P. represents rectangular prism and Sph. represents spheroid. In each of the thirteen columns, data points are horizontally offset proportional to size and connected by dotted curves (guides for the eye) to show the size dependence.
    }
    \label{fig:HcVSsize-thermal}
\end{figure*}

Thermally assisted reversal at $T=\SI{300}{K}$ lowers the coercive field from \Hc{} to \Hctherm{}, the external field at which the energy barrier for magnetization reversal satisfies $\Delta E(\Hctherm)=25\kB T$ (Sec.~\ref{sec:super}). Figure~\ref{fig:HcVSsize-thermal} shows \Hctherm{} below \Hc{} for all shapes at sizes of 5, 10, 20, 30, 40, and \SI{50}{nm}, for $K_2=0$ (top) and \SI{0.65}{MJ/m^3} (bottom).
With and without $K_2$, \Hctherm{} increases sharply from \SI{5}{nm} (blue circles) to \SI{10}{nm} (orange triangles), while \Hc{} hardly changes. This is consistent with the rapid increase in the energy barrier with particle size above the superparamagnetic blocking radius, $R_b$, where $2R_b = \SI{3.4}{nm}$ for a spherical \Ndfeb{} particle at \SI{300}{K} with $K_2=0$ (Sec.~\ref{sec:super}). For the sharp prisms, cylinders, and dodecahedron, \Hctherm{} reaches a maximum at \SI{10}{nm} for the cube and \SI{20}{nm} for the others and then decreases as size increases to \SI{50}{nm}. For the two rounded prisms, \Hctherm{} instead remains approximately constant from 20 to \SI{50}{nm}. For the spheroids, \Hctherm{} continues to increase up to \SI{50}{nm}, narrowing the gap between \Hctherm{} and \Hc{}.

Both with and without $K_2$, the maximum \Hctherm{} for the majority of shapes occurs above the coherent rotation size, where \Hc{} drops below the switching field for coherent rotation, \HSW{}. Thermally assisted reversal thus shifts the particle size with the highest single-particle coercive field into the incoherent reversal regime.
For the spheroids at $K_2=0$, the maximum plotted \Hctherm{} (at \SI{50}{nm}) is \qtyrange{82}{90}{\%} of \HSW{} (Table~\ref{tab:Kshape}). The non-ellipsoidal shapes reach lower values, with the maximum \Hctherm{} (at 10 or \SI{20}{nm}) being only \qtyrange{67}{82}{\%} of \HSW{}. The rounded prisms do not reach a higher $\Hctherm/\HSW$ ratio than the other non-ellipsoidal shapes, but because \Hctherm{} plateaus, they retain their maximum value from 20 to \SI{50}{nm}.
The same results hold with $K_2$, though the maximum $\Hctherm/\HSW$ ratios increase to \qtyrange{91}{95}{\%} for the spheroids and \qtyrange{71}{87}{\%} for the non-ellipsoidal shapes, using the $K_2$-dependent \HSW{} values in the Supplemental Material~\cite{supplemental}.

Unlike for the spheroids, \Hctherm{} of the non-ellipsoidal shapes does not converge quickly toward \Hc{} as particle size increases, for both $K_2$ values (Fig.~\ref{fig:HcVSsize-thermal}). In particular, from 20 to \SI{50}{nm}, the separation $\Hc-\Hctherm$ changes relatively little compared with that of the spheroids. To understand this, we calculated the activation volume, \Vact{}, of the rectangular prism and flattened cylinder with $K_2=0$ as representative cases. We used both the local slope of $\Delta E(\Hext)$ near \Hctherm{} (Eq.~\ref{eq:Vact}) and the change in magnetization from the initial state to the saddle point (Eq.~\ref{eq:Vact-moment}), as described in Sec.~\ref{sec:methods-thermal}.

\begin{figure}[tbph]
    \includegraphics[width=0.48\textwidth]{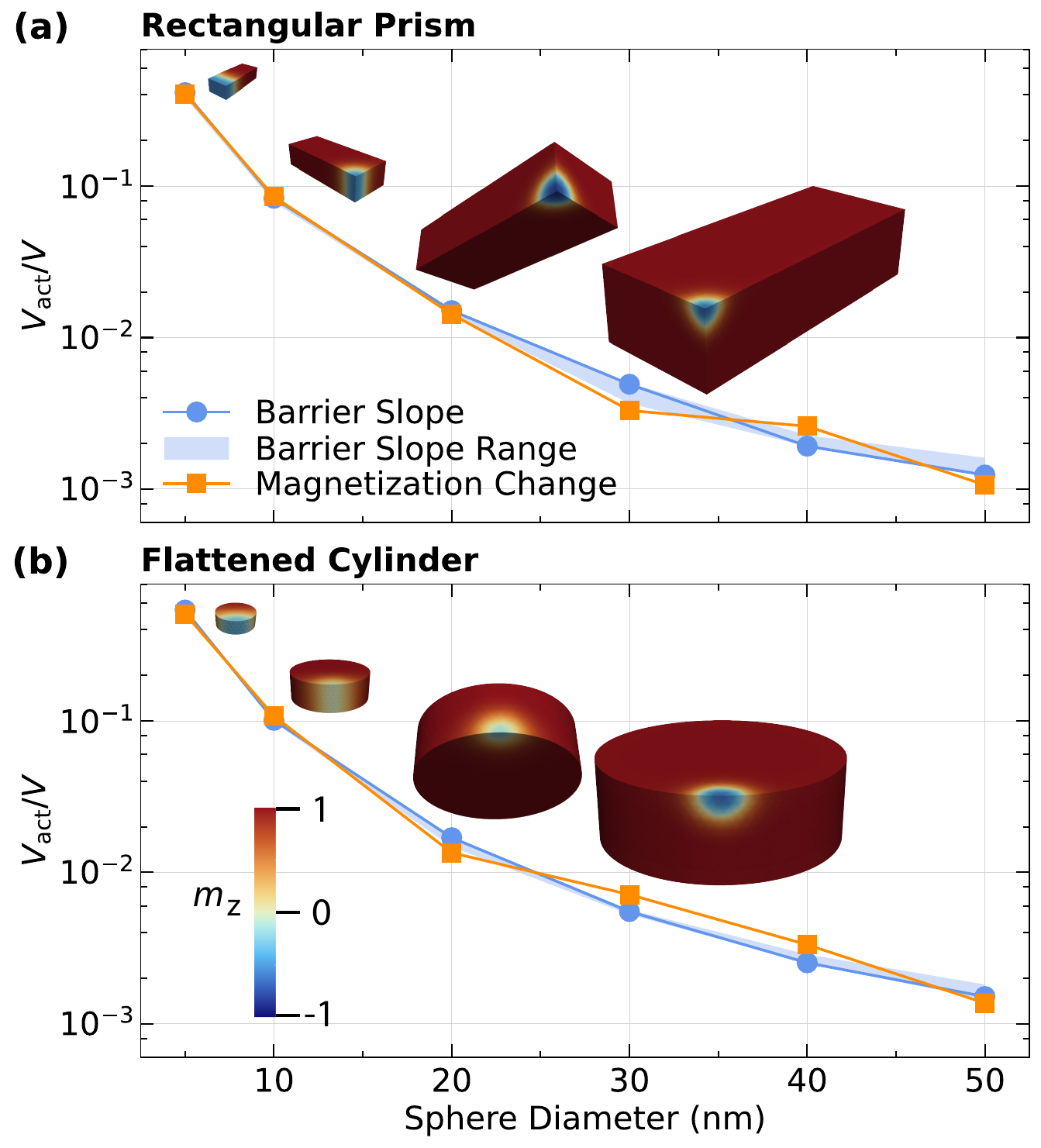}
    \caption{
Activation volume fraction of total particle volume, $V_\text{act}/V$, as a function of particle size for the rectangular prism and flattened cylinder with $K_2=0$. The blue circles give \Vact{} from the local-slope method (Eq.~\ref{eq:Vact}), using a linear fit to the four $\Delta E(\Hext)$ points closest to \Hctherm{}, while the shaded region spans the values obtained from the other local-slope fits (Sec.~\ref{sec:methods-thermal}). The orange squares show \Vact{} from the magnetization-change method (Eq.~\ref{eq:Vact-moment}).
Saddle-point magnetization configurations at \Hctherm{} with local $m_z$ colour bar are shown for representative particle sizes of 5, 10, 20, and \SI{30}{nm}, at a common scale to preserve relative size differences.
The 40 and \SI{50}{nm} configurations are omitted to save space; they show localized reversal similar to 20 and \SI{30}{nm}, with the reversed region becoming a progressively smaller fraction of the particle.
    }
    \label{fig:Vact}
\end{figure}

From 20 to \SI{50}{nm}, the particle volume $V$ increases by a factor of approximately 16, but \Vact{} increases by only a factor of 1.2\textendash1.6 for both shapes and both \Vact{} methods (individual \Vact{} values are provided in the Supplemental Material~\cite{supplemental}). As a result, $\Vact/V$ decreases strongly with size, as shown in Fig.~\ref{fig:Vact}, and this decrease continues over the entire analyzed range from 5 to \SI{50}{nm}. The saddle-point magnetization configurations in Fig.~\ref{fig:Vact} show what this means physically. At 5 and \SI{10}{nm}, reversal is distributed over a large fraction of the particle for both shapes. From \SI{20}{nm} onward, it is localized at a geometric weak spot (Sec.~\ref{sec:Hdperp}), namely a corner of the rectangular prism and a spot on the rim of the flattened cylinder, with this region becoming a progressively smaller fraction of the particle as size increases to \SI{50}{nm}.

The weak growth of \Vact{} with particle size explains why \Hctherm{} stays well below \Hc{}. Equation~\ref{eq:Vact-gap} states that the activation volume integrated over the field interval from \Hctherm{} to \Hc{} accounts for the $25\kB T$ barrier. From Eq.~\ref{eq:Vact-gap}, the average activation volume over this interval, $\overline{\Vact}$, satisfies
\begin{equation}
25\kB T = M_s\,\overline{\Vact}\,\mun(\Hc-\Hctherm).\label{eq:Vact-average}
\end{equation}
Because the left side is fixed, a smaller activation volume requires a larger separation between \Hctherm{} and \Hc{}. If \Vact{} grew in proportion to $V$, this separation would shrink rapidly with increasing size.
Instead, for the representative non-ellipsoidal particles from 20 to \SI{50}{nm}, reversal is localized, so \Vact{} grows only weakly and the separation changes little. The local \Vact{} estimates are consistent with $\overline{\Vact}$ calculated using Eq.~\ref{eq:Vact-average}. Contrasting the non-ellipsoidal particles, the more rapid approach of \Hctherm{} toward \Hc{} for the spheroids would be consistent with reversal involving a larger fraction of the particle and, consequently, an activation volume that grows more strongly with particle size.

Thermally assisted reversal changes the effect of aspect ratio, both with and without $K_2$. The shapes that have high \Hc{} due to elongation along the easy axis generally have a larger thermal penalty, $\Hc-\Hctherm$. At 5 and \SI{10}{nm}, this larger penalty outweighs the gain in \Hc{} from elongation. The prolate spheroid, rotated rectangular prism, and elongated cylinder have higher \Hc{} than the equiaxed sphere, cube, and cylinder, respectively, but their \Hctherm{} is lower by up to \SI{43}{\%} at \SI{5}{nm} and \SI{21}{\%} at \SI{10}{nm}.
Overall, the equiaxed sphere, cube, cylinder, and dodecahedron have the highest \Hctherm{} of all shapes at both sizes.

In the range \qtyrange{20}{50}{nm}, the effect of aspect ratio differs between the non-ellipsoidal shapes and the spheroids. For the non-ellipsoidal shapes, the elongated particles no longer have a lower \Hctherm{} than their equiaxed counterparts, and aspect ratio affects \Hctherm{} much less than \Hc{}. For every size in this range, all three cylinders have pairwise differences in \Hctherm{} of about \SI{5}{\%} or less, while their pairwise differences in \Hc{} are up to \SI{11}{\%}. The same bounds hold among the three sharp prisms (cube, rectangular prism, and rotated rectangular prism) and between the two rounded prisms.
For the spheroids, aspect ratio still matters. Because their \Hctherm{} approaches \Hc{} with increasing size, the ordering of \Hc{} by the demagnetizing factor $N_z$ partially reappears: from 30 to \SI{50}{nm}, \Hctherm{} is highest for the prolate spheroid, followed by the rotated prolate spheroid and then the oblate spheroid, both with and without $K_2$. The sphere is the exception. Since its \Hctherm{} approaches \Hc{} most closely, it has the highest \Hctherm{} of the spheroids at every size without $K_2$ and up to \SI{30}{nm} with $K_2$.

In contrast to aspect ratio, roundness generally becomes more beneficial with thermally assisted reversal from 20 to \SI{50}{nm}. At \SI{50}{nm}, for instance, rounding the two rectangular prisms increases \Hctherm{} by about \SI{17}{\%}, compared with only \qtyrange{2}{4}{\%} for \Hc{}, for both $K_2$ values.

Finally, although our method of obtaining \Hctherm{} requires only local interpolation of $\Delta E(\Hext)$, we also fit Eq.~\ref{eq:sharrock} to the simulated curves for $K_2=0$. For the \SI{5}{nm} particles, Sharrock's model (Eq.~\ref{eq:sharrock}) describes $\Delta E(\Hext)$ well over the entire field range, $0\leq\Hext\leq\Hc$. The fitted $n$ parameter is $2\pm0.02$ for the shapes that rotate coherently throughout the entire field range, as expected from theory (Sec.~\ref{sec:super}), and $2\pm0.2$ for the remaining shapes. For particles larger than \SI{5}{nm}, a constant $n$ describes $\Delta E(\Hext)$ only in the upper half of the field range ($0.5\Hc\leq\Hext\leq\Hc$), which contains \Hctherm{}, with $n$ generally between 1.5 and 2 \cite{bance2015thermal,suess2011calculation,skomski2003nanomagnetics}. Details are provided in the Supplemental Material~\cite{supplemental}.

\subsubsection{Effect of $K_2$}

The $K_2$-induced increase in \Hctherm{} has two contributions, which can be understood from the field-dependent energy barrier curve, $\Delta E(\Hext)$, shown in Fig.~\ref{fig:energybarrier-Hext}, where \Hc{} is the external field at which $\Delta E=0$ and \Hctherm{} is the lower field at which $\Delta E=25\kB T$. First, $K_2$ can increase \Hc{} (Fig.~\ref{fig:HcVSsizeK2diff}). If this were the only contribution, $\Delta E(\Hext)$ would shift to higher fields, and \Hctherm{} would increase by the same amount as \Hc{}. However, $K_2$ also changes $\Delta E(\Hext)$ at external fields below \Hc{} and can therefore affect \Hctherm{} differently from \Hc{}. At $\Hext=0$, for instance, positive $K_2$ increases the coherent-rotation energy barrier from $\Delta E_0=\Ku V$ (Sec.~\ref{sec:super}) to $\Delta E_0=(\Ku+K_2)V$ (Sec.~\ref{sec:K2theory}).

This is clearly shown at \SI{5}{nm}, where $K_2$ changes $\mun\Hc$ by only about \SI{0.1}{\%} (less than \SI{0.01}{T}) but increases $\mun\Hctherm$ by \qtyrange{12}{24}{\%} (\qtyrange{0.28}{0.59}{T}). Because \Hc{} is nearly unchanged, the \Hctherm{} increase must arise almost entirely from the change in $\Delta E(\Hext)$.
Thus, $K_2$ can substantially improve thermal stability even when it barely changes \Hc{}.
The largest increases for \SI{5}{nm} (approximately \SI{0.59}{T}) occur for the equiaxed sphere, cube, cylinder, and dodecahedron, the only particles studied whose minimum-energy paths exhibit coherent rotation at zero field. For these four particles, the simulated zero-field energy barriers agree with the coherent-rotation values, $K_uV$ and $(K_u+K_2)V$, to within \SI{5}{\%}.
Appendix~\ref{app:K2} derives $\Delta E(\Hext)$ for coherent rotation at $\alpha=\SI{0}{\degree}$ with positive $K_2$. Using this to approximate the simulated $\alpha=\SI{0.01}{\degree}$, we predict that $K_2$ increases $\mun\Hctherm$ by approximately \SI{0.59}{T} for coherently rotating particles, in excellent agreement with the simulations.
For all other \SI{5}{nm} particles, the minimum-energy path is not coherent rotation, and a domain wall is present at the saddle point. Their zero-field barriers lie below the coherent-rotation values.

At larger sizes, the change in $\Delta E(\Hext)$ still contributes substantially to the $K_2$-induced increase in \Hctherm{}. For most particles from 10 to \SI{50}{nm}, $K_2$ increases $\mun\Hctherm$ by approximately \qtyrange{0.3}{0.45}{T}, and this increase generally does not grow with particle size. In contrast, the $K_2$-induced increase in \Hc{} grows strongly with size over this range for most shapes (Fig.~\ref{fig:HcVSsizeK2diff}(a)). For all \SI{10}{nm} particles and for the spheroids and dodecahedron up to \SI{50}{nm}, $K_2$ hardly affects \Hc{}, so the increase in \Hctherm{} again must arise almost entirely from the change in $\Delta E(\Hext)$.

\subsubsection{Comparison with Experiment}

We can compare our results for the rectangular and rounded rectangular prisms with the platelet-shaped \Ndfeb{} grains with smooth corners and edges studied experimentally by Girt et al. and Crew et al. \cite{girt2001coercivity,girt2001optimization,crew2002magnetic}. For their most dilute sample, which had the highest degree of magnetic isolation, they obtained $\mun\Hc\approx\SI{2.83}{T}$, the largest coercive field reported for randomly oriented \Ndfeb{} particles.
Crew et al. \cite{crew2002magnetic} reported that this sample had no substantial pinning sites due to the lack of intergranular interactions and reversed through incoherent reversal of individual grains.
The grains had average dimensions of approximately $100\times40\times\SI{25}{nm}$ \cite{girt2001coercivity}, corresponding to a volume of \SI{1e5}{nm^3} or a particle size of approximately \SI{58}{nm}. By extrapolating the simulated $\mun\Hctherm$ data in Fig.~\ref{fig:HcVSsize-thermal}, we estimate $\mun\Hctherm$ at \SI{58}{nm} to be \qtyrange{4.6}{4.9}{T} for the unrounded and \qtyrange{5.4}{5.8}{T} for the rounded rectangular prism, where the lower and higher values in each range correspond to $K_2=0$ and $K_2=\SI{0.65}{MJ/m^3}$, respectively.

A distribution of randomly oriented, non-interacting Stoner-Wohlfarth particles is predicted to have $\Hc=0.482\Ha$ \cite{coey2010magnetism}.
As a rough comparison only, we apply this random-orientation factor to our room-temperature $\mun\Hctherm$ values to estimate that an array of randomly oriented, non-interacting rectangular prisms would have a coercive field of approximately \qtyrange{2.2}{2.4}{T} and, if rounded,
\qtyrange{2.6}{2.8}{T}.
The coercive field achieved by Girt et al., \SI{2.83}{T}, is therefore similar to our rough random-orientation estimate of \SI{2.8}{T} for the rounded rectangular prism with $K_2$ included.
Girt et al. attributed their high value in part to the smooth corners and edges of their \Ndfeb{} platelets that reduced strong local demagnetizing fields \cite{girt2001coercivity}.
Within our simulations, the corresponding sharp and rounded prism estimates differ by almost \SI{20}{\%}, supporting that smoothing the corners and edges can produce a substantial coercive field enhancement.

\section{Conclusion}
\label{sec:conclusion}

We performed finite-element micromagnetic simulations of single, ideal \Ndfeb{} permanent magnetic particles with thirteen distinct shapes and with volumes corresponding to sphere diameters from \SI{5}{nm} to \SI{1}{\micro m}. By systematically varying particle shape and size, we mapped the coercive field, \Hc{}, across the coherent rotation, curling, and nucleation-and-expansion regimes and described the corresponding nucleation sites and reversal mechanisms. We also investigated the influence of the second uniaxial magnetocrystalline anisotropy constant $K_2$, thermally assisted reversal at \SI{300}{K}, and precessional dynamics.
Detailed studies on the external magnetic field angle and direction, mesh size, and external field sweep rate are provided in the appendices and Supplemental Material~\cite{supplemental} to guide the selection of simulation parameters in future micromagnetic studies. %
We begin by summarizing the baseline results with $K_2=0$ and without thermally assisted reversal.

At the smallest studied size, \SI{5}{nm}, \Hc{} of all particles agrees with the Stoner-Wohlfarth switching field for coherent rotation, \HSW{}, to within \SI{0.10}{\%}.
To characterize the transition to incoherent reversal, we tracked the standard deviation of the magnetic moment angles, $\sigma$, during reversal. We found that the coherent-rotation size, \Dcoh{}, above which \Hc{} drops below \HSW{}, does not strictly coincide with the size at which reversal becomes incoherent. Reversal can be strongly incoherent while still yielding $\Hc\approx\HSW$.
For such particles, reversal typically begins nearly coherently, with $\sigma$ remaining small as the magnetization first tilts, and becomes incoherent only later in the reversal process.
As explained by nucleation theory, \Hc{} is determined by the external field at which the magnetic state first becomes unstable, which is \HSW{} below \Dcoh{}. After the initial instability, the magnetization can become nonuniform without changing \Hc{}.
Reducing the Gilbert damping parameter from $\alphaG=1$ to 0.1 has a negligible effect on \Hc{}, but it shifts the onset of incoherent reversal to smaller sizes, increases precessional dynamics, and can induce multiple nucleation sites without generally changing the overall reversal mechanism.

Once incoherent reversal is fully established, the particles follow two distinct branches. Ellipsoidal particles nucleate by a localized curling mode, where \Hc{} settles at a constant value determined by the demagnetizing factor, in agreement with analytical curling theory. In contrast, non-ellipsoidal particles undergo nucleation and expansion of a reversed domain, with \Hc{} decreasing approximately logarithmically over the studied size range. The dodecahedron serves as a bridge between these two behaviours, exhibiting sphere-like localized curling at small sizes before shifting to nucleation-and-expansion as size increases.

In the curling regime, ellipsoidal particles exhibit intricate reversal mechanisms, typically beginning with the nucleation of a vortex. In spheres and oblate spheroids, reversal sometimes initiates at one spot on the equator and wraps around the perimeter, leaving a central core as the last region to reverse.
Similarly, in prolate spheroids, the reversal of the core lags behind the surface, forming a ``V"-shaped unreversed region inside the particle.
In the nucleation-and-expansion regime, reversal initiates at distinct weak spots of non-ellipsoidal particles, such as corners, rims, or edges, followed by domain wall propagation. However, in the size regime where the reversal mechanism transitions from coherent rotation to nucleation-and-expansion, non-ellipsoidal shapes typically exhibit a transitional mode where the bulk magnetization tilts coherently before large regions nucleate simultaneously. %

A key finding is that the role of particle geometry in determining \Hc{} changes with size. In the coherent-rotation regime, \Hc{} is governed by aspect ratio through shape anisotropy, whereas with increasing size, \Hc{} is increasingly governed by local roundness.
By isolating the effects of aspect ratio and roundness, we showed that the influence of aspect ratio on \Hc{} decreases with size strongly for rectangular prisms and cylinders and moderately for spheroids, whereas the influence of roundness increases strongly with size for all of these shapes.
As size increases to \SI{1000}{nm}, smooth spheroids maintain the highest \Hc{}, rounded rectangular prisms and the dodecahedron are intermediate, and sharp rectangular prisms and cylinders have the lowest \Hc{}. This ordering is mirrored inversely by the maximum transverse demagnetizing field near the particle surface, \Hdperp{}, which we compared at zero external field: the spheroids have very small \Hdperp{}, the rounded prisms and dodecahedron have intermediate values, and the sharp prisms and cylinders have the largest values.

For non-ellipsoidal shapes, large local \Hdperp{} values are associated with geometric weak spots. A larger local \Hdperp{} increases the transverse component of the total effective field (the vector sum of the demagnetizing, exchange, and external fields), tilting it further from the easy axis and thereby increasing the torque on the local magnetic moments. In the embedded Stoner-Wohlfarth model, nucleation occurs where the magnitude of this local field exceeds the switching field for coherent rotation, \HSW{}, evaluated at the tilt angle of this local field. A larger tilt lowers \HSW{}, allowing nucleation to occur at a smaller reverse external field.
In the nucleation-and-expansion regime, the maximum near-surface \Hdperp{} at zero external field increases approximately logarithmically with size over the studied range, contributing to an approximately logarithmic decrease in \Hc{}.
The logarithmic increase in \Hdperp{} is substantially faster for sharp than rounded geometries, providing a physical explanation for their more rapid decrease in \Hc{} with increasing size.

Rounding the corners and edges of rectangular prisms suppresses the local \Hdperp{} at these features and thereby increases \Hc{}.
For the \SI{50}{nm} particles of both rectangular-prism orientations studied, with the long axis either parallel or perpendicular to the magnetocrystalline anisotropy easy axis, increasing the rounding radius produces a monotonic decrease in the maximum near-surface \Hdperp{} at zero external field, accompanying a monotonic increase in \Hc{}.
At the \SI{1}{\micro m} scale, comparable to the grain size in commercial magnets, a rounding radius equal to \SI{5}{\%} of the longest edge increases \Hc{} by about \SI{15}{\%} for $K_2=0$ and \SI{10}{\%} for $K_2=\SI{0.65}{MJ/m^3}$, while reducing \Hdperp{} by approximately \SI{60}{\%} for $K_2=0$.
If the particles are tightly packed in a regular grid with infinitesimally thin grain boundaries, this degree of rounding only reduces the packing fraction from 1 (a fully filled volume) to 0.965. Thus, substantial \Hc{} enhancement can be achieved with only a small reduction in magnetic volume.

For the three rectangular-prism aspect ratios, the particle size associated with a shift from corner to edge nucleation increases with elongation along the magnetocrystalline easy axis. The rectangular prism ($(a,b,c)=(20,8,5)$) and cube undergo this transition at progressively larger sizes within the simulated range, whereas the rotated rectangular prism ($(a,b,c)=(5,8,20)$) continues to nucleate at a corner up to \SI{1000}{nm}. Analysis of the analytical local \Hdperp{} and application of the embedded Stoner-Wohlfarth model showed why corners and the midpoints of long edges perpendicular to the initial magnetization direction are competing nucleation sites. The relative strength of the analytical \Hdperp{} at these sites changes with particle size and aspect ratio in a manner consistent with the observed ordering of the corner-to-edge transitions.

At the small field angle $\alpha=\SI{0.01}{\degree}$ used in our simulations, $K_2=\SI{0.65}{MJ/m^3}$ only slightly increases \HSW{}, as reflected in \Hc{} of the coherently rotating particles.
For non-ellipsoidal particles in the nucleation-and-expansion regime, however, $K_2$ substantially increases \Hc{}, by as much as \SI{0.54}{T} for the \SI{1000}{nm} particles. In the embedded Stoner-Wohlfarth model, the local total effective field at the nucleation site is tilted from the easy axis, and the local switching threshold, \HSW{}, is evaluated at this angle. We calculated that the $K_2$-induced increase in \HSW{} grows with field angle, explaining why $K_2$ raises \Hc{} of these particles.
Consistent with this explanation, the increase in \Hc{} due to $K_2$ for the non-ellipsoidal particles is strongly correlated with the maximum near-surface \Hdperp{} at zero external field, as \Hdperp{} increases the tilt of the total effective field. For sizes from 75 to \SI{1000}{nm}, a linear fit of the $K_2$-induced increase in \Hc{} versus \Hdperp{} yields $R^2\geq0.97$. Sharper particles have larger \Hdperp{} and therefore experience a larger increase in the local switching threshold from $K_2$ than rounder particles, while the completely smooth spheroids have very small \Hdperp{} and remain practically unaffected by $K_2$ throughout the studied size range. Consequently, including $K_2$ partially reduces the differences in \Hc{} between sharp and rounded particles, though the benefit of rounding is preserved.
Thus, in the nucleation-and-expansion regime, the effects of both rounding and $K_2$ on \Hc{} can be explained by the same local quantity, the maximum near-surface \Hdperp{}.

Our results confirm that, in the absence of thermally assisted reversal, reducing particle size toward the coherent rotation regime is the most effective strategy for maximizing \Hc{}. 
However, this small-size regime is where the energy barrier for magnetization reversal is low enough for thermal fluctuations to instigate reversal at a substantially reduced coercive field, \Hctherm{}.
By computing the energy barrier as a function of external field, we found that thermally assisted reversal at \SI{300}{K} generally shifts the maximum achievable \Hctherm{} of single \Ndfeb{} particles outside the coherent rotation regime.
Hence, the coercive field is limited by both thermally assisted and incoherent reversal.
The thermal reduction in \Hc{} calculated here applies to isolated particles. Single-particle simulations can approximate the behaviour of a magnet consisting of many nanoscale grains in the limit of weak intergranular coupling \cite{skomski1999permanent}; however, intergranular interactions can modify the energy barrier for reversal and therefore the resulting \Hctherm{}.

Increasing particle size does not reduce the thermal penalty in the same way for all shapes. From 20 to \SI{50}{nm}, \Hctherm{} moves progressively toward \Hc{} for the spheroids, whereas for most non-ellipsoidal shapes, the separation between \Hctherm{} and \Hc{} remains appreciable.
To understand this persistent separation, we examined the activation volume, $V_\text{act}$, both from the field dependence of the energy barrier and independently from the magnetization change between the initial state and saddle point.
$V_\text{act}(\Hext)$ over the field interval from \Hctherm{} to \Hc{} governs the separation $\Hc-\Hctherm$ required to remove the $25\kB T$ energy barrier.
For representative non-ellipsoidal particles in the \qtyrange{20}{50}{nm} size range, the total particle volume $V$ increases by a factor of approximately 16, while the estimates of $V_\text{act}$ near \Hctherm{} increase by factors of only \qtyrange{1.2}{1.6}{}; consequently, $V_\text{act}/V$ decreases by approximately \SI{90}{\%}.
The saddle-point magnetization configurations show that the region involved in reversal becomes increasingly localized as particle size increases.
Altogether, the weak growth of $V_\text{act}$ with particle size and the increasing localization of reversal are consistent with the persistent $\Hc-\Hctherm$ separation for the non-ellipsoidal particles.

Thermal effects change the relative benefits of particle geometry and $K_2$.
At 5 and \SI{10}{nm}, elongating an equiaxed particle along the easy axis reduces \Hctherm{} even though it increases \Hc{}. From 20 to \SI{50}{nm}, aspect ratio affects \Hctherm{} much less than \Hc{} for the non-ellipsoidal particles, but it remains important for the spheroids.
The influence of $K_2$ on \Hctherm{} also differs from its influence on \Hc{}, demonstrating that $K_2$ can substantially enhance thermal stability even when \Hc{} is nearly unchanged. From 10 to \SI{50}{nm}, $K_2$ typically increases $\mun\Hctherm$ by approximately \qtyrange{0.3}{0.45}{T}, and this increase generally does not grow with particle size, even though its effect on \Hc{} grows strongly with size for most non-ellipsoidal shapes. For all shapes at \qtyrange{5}{10}{nm}, and for the spheroids and dodecahedron up to \SI{50}{nm}, the $K_2$-induced increase in \Hc{} remains small. In these cases, the enhancement of \Hctherm{} therefore arises predominantly from the $K_2$-induced change in the field dependence of the energy barrier below \Hc{}. This contrast is most pronounced at \SI{5}{nm}, where $K_2$ increases $\mun\Hctherm$ by \qtyrange{0.28}{0.59}{T} while changing $\mun\Hc$ by less than \SI{0.01}{T}.

At a particle size of approximately \SI{58}{nm}, comparable to the smooth platelet-shaped \Ndfeb{} grains studied experimentally by Girt et al. and Crew et al. \cite{girt2001coercivity,girt2001optimization,crew2002magnetic}, rounding increases \Hc{} by only about \SI{5}{\%} or less for both rectangular-prism orientations, with and without $K_2$, whereas it increases \Hctherm{} by almost \SI{20}{\%}. Thus, the benefit of rounding is substantially enhanced when thermal effects are included. Our rectangular prism was chosen to have the same aspect ratio as these experimental grains, and their high measured \Hc{} is qualitatively consistent with the strong thermal benefit of rounding found here.

Overall, our results explain the physical mechanisms through which particle size, shape, magnetocrystalline anisotropy, and thermally assisted reversal act together to determine the coercive field and reversal mechanism.
Maximizing the coercive field requires balancing the competing size dependences of thermally assisted and incoherent reversal, reducing local demagnetizing-field-driven nucleation by rounding sharp geometric features, and harnessing positive $K_2$ to further increase resistance to reversal.

\begin{acknowledgments}

We thank George Lertzman-Lepofsky for training and assistance with the simulations; the Physics of Functional Materials group at the University of Vienna, especially Claas Abert and Dieter Suess, for access to magnum.pi, guidance on the simulations, and helpful discussions; and the Department for Integrated Sensor Systems at the University for Continuing Education Krems for guidance on the simulations and helpful discussions, with particular thanks to Johann Fischbacher for helpful comments on the paper. We also acknowledge the Natural Sciences and Engineering Research Council of Canada (NSERC) for financial support.

\end{acknowledgments}

\section*{Data Availability}
The data that support the findings of this study are available from the corresponding author upon reasonable request.

\appendix
\makeatletter
\let\orig@seccntformat\@seccntformat
\renewcommand{\@seccntformat}[1]{%
  \def\@tempa{#1}\def\@tempb{section}%
  \ifx\@tempa\@tempb
    Appendix~\csname the#1\endcsname:\enspace
  \else
    \orig@seccntformat{#1}%
  \fi}
\makeatother

\section{\nohang External Field Angle and Direction Dependence\label{app:angle}}

A small angle $\alpha$ between the external field and the easy axis is necessary to prevent inaccurate results from the numerical solver. If $\alpha$ is exactly zero and the magnetization is perfectly aligned along the easy axis, there is zero torque on the magnetization; the external field required to reverse it may therefore be artificially increased.
This appendix examines the deviation of the simulated switching field from the Stoner-Wohlfarth model, Eq.~\ref{eq:HSW}, as a function of $\alpha$, in order to choose an $\alpha$ that agrees with Eq.~\ref{eq:HSW} within reason while being small enough to assert that the field is aligned with the easy axis.

\begin{figure}[tbph]
    \includegraphics[width=0.48\textwidth]{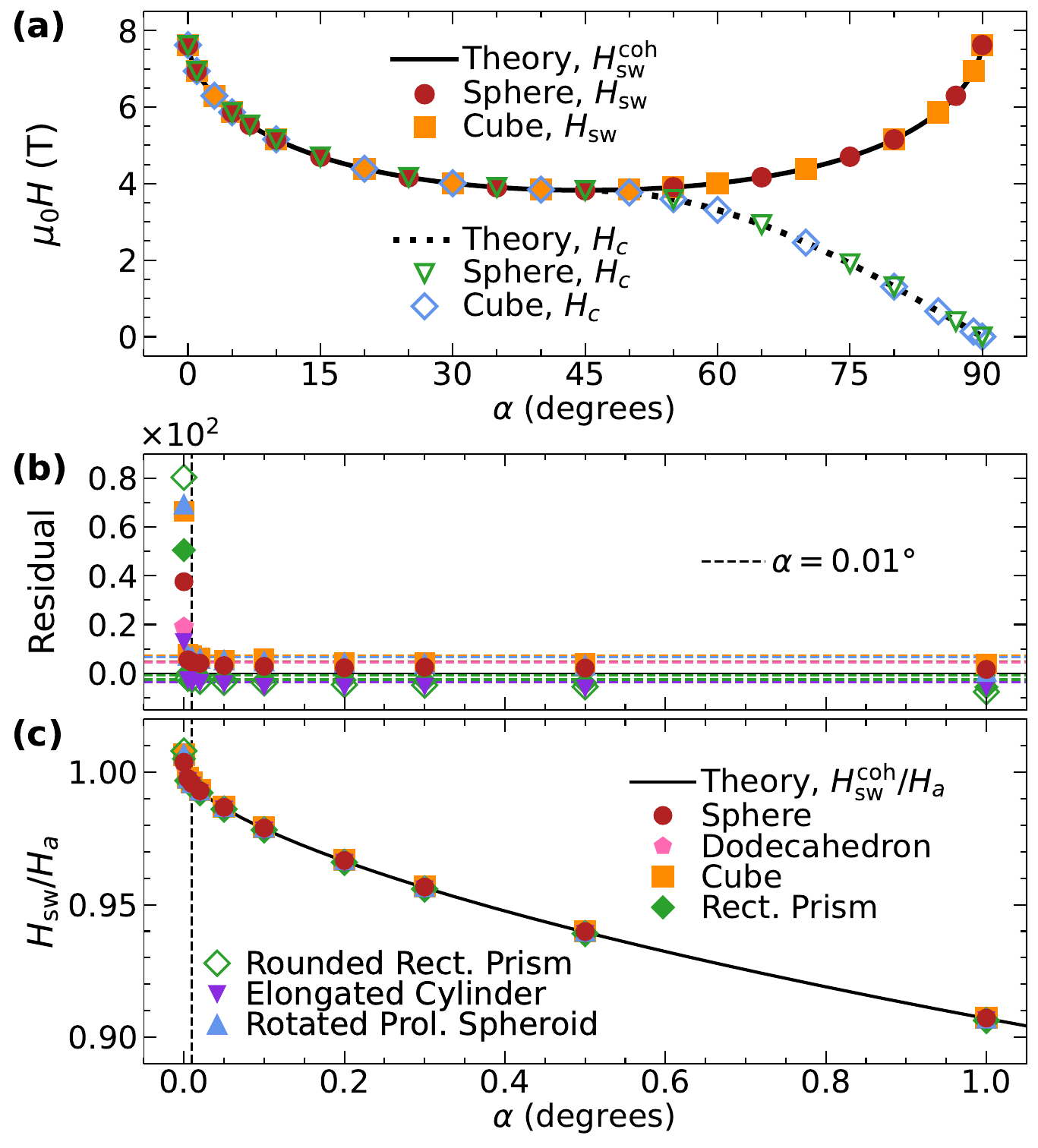}
    \caption{(a)~Switching field, \Hsw{}, and coercive field, \Hc{}, of the \SI{5}{nm} sphere and cube as a function of the external field angle $\alpha$, along with \HSW{} from Eq.~\ref{eq:HSW} and the theoretical \Hc{} for coherent rotation. (c)~\Hsw{} for a selection of \SI{5}{nm} shapes and \HSW{} at small $\alpha$, normalized by \Ha{}, with (b)~corresponding residuals, $(\Hsw-\HSW)/\Ha$, scaled by 100.
    }
    \label{fig:angle}
\end{figure}

Figure~\ref{fig:angle}(a) shows the simulated \Hsw{} and \Hc{} for the coherently rotating \SI{5}{nm} sphere and cube at angles from $\alpha=\SI{0}{\degree}$ to \SI{90}{\degree}. A mesh size of $0.2\Bloch$ was used for the highest accuracy.
\HSW{} is also plotted for $0\leq\alpha\leq\SI{90}{\degree}$, along with $\Hc=\Ha \sin{(2\alpha)}/2$ for $\alpha \geq \SI{45}{\degree}$.
Both particles align well with the theoretical models.

Figure~\ref{fig:angle}(c) shows \Hsw{} for a selection of \SI{5}{nm} shapes at small angles, up to $\alpha=\SI{1}{\degree}$, and Fig.~\ref{fig:angle}(b) shows the corresponding residuals: the deviation from \HSW{}, scaled by 100. A mesh size of $0.2\Bloch$ was used for each shape to increase accuracy (see the Mesh Size Dependence section of the Supplemental Material~\cite{supplemental}).
Since coherently rotating particles of each shape type align with the model, we confirm that the Stoner-Wohlfarth model can be applied to shapes beyond spheroids.
As $\alpha$ increases from 0 to \SI{1}{\degree}, the deviation from \HSW{} decreases sharply and then settles near zero.
The largest deviation occurs at $\alpha=\SI{0}{\degree}$; at the next plotted angle, \SI{0.005}{\degree}, the residual is already one to two orders of magnitude smaller. By \SI{0.01}{\degree}, the residual is comparable to that at \SI{0.005}{\degree}.

From these results, we chose to perform all other simulations with a field tilt of $\alpha=\SI{0.01}{\degree}$.
In terms of absolute difference, $\mun\Hsw - \mun\HSW$, the shapes in Fig.~\ref{fig:angle}(c) have deviations between \SI{-0.6}{mT} and \SI{5}{mT} from the Stoner-Wohlfarth model at \SI{0.01}{\degree}.
In terms of percent error, $(\Hsw - \HSW)/\HSW\cdot100$, they have deviations between \SI{-0.008}{\%} and \SI{0.07}{\%}.

For shapes that are not symmetric in the $xy$-plane, the azimuthal direction of the small field tilt must also be specified. We tilt the field toward the easiest in-plane shape-anisotropy axis, which corresponds to $N_\perp$ in \Kshape{} (Eq.~\ref{eq:Kshape}) and is therefore included in \Ha{} through Eq.~\ref{eq:Ha}. A tilt in a different in-plane direction can change \Hsw{} and \Hc{}. If the shape is symmetric in the $xy$-plane, all azimuthal tilt directions are equivalent.

We examined the choice of azimuthal tilt direction using the \SI{5}{nm} rectangular prism, for which $x$ is the easiest and $y$ is the hardest in-plane axis. Using $\alpha=\SI{0.01}{\degree}$, the field was tilted toward the $x$ direction, toward the $y$ direction, or halfway between them. Simulations were performed with and without precession, with $\alphaG=1$ in both cases.
At a sweep time of \SI{10}{\micro s}, the standard value used throughout the article, the hard-axis-tilted simulations exhibited a greater sweep-rate dependence than the easy-axis-tilted simulations considered in the Time Dependence section of the Supplemental Material~\cite{supplemental}.
To reduce these dynamic effects in the comparison, all six cases were simulated using a sweep time of \SI{100}{\micro s}. The resulting coercive fields are compared in Table~\ref{tab:tilt-direction} with a prediction from the three-dimensional extension of the Stoner-Wohlfarth coherent-rotation model developed by Donahue and Porter \cite{donahue2002analysis}. We applied their model using the same $K_1$, $M_s$, $N_x$, $N_y$, and $N_z$ as in our simulations. This static model tracks the pre-switching local energy minimum as the external field changes and identifies the switching field at which this minimum merges with a saddle point and loses stability.

\begin{table}[tbph]
    \centering
    \begin{tabular}{lccc}
        \toprule
        Field tilt & No precession & Precession & 3D model \\
        \midrule
        $x$ & \SI{6.977}{T} & \SI{6.977}{T} & \SI{6.979}{T} \\
        Diagonal ($45^\circ$) & \SI{6.984}{T} & \SI{6.983}{T} & \SI{6.986}{T} \\
        $y$ & \SI{7.017}{T} & \SI{7.019}{T} & \SI{7.012}{T} \\
        \bottomrule
    \end{tabular}
    \caption{Simulated coercive fields, with and without precession ($\alphaG=1$), and switching fields calculated with the three-dimensional generalized Stoner-Wohlfarth model of Donahue and Porter \cite{donahue2002analysis} for the \SI{5}{nm} rectangular prism and three azimuthal directions of the $\alpha=\SI{0.01}{\degree}$ field tilt. The simulated \Hc{} and \Hsw{} are equal to the reported precision. All simulations used a mesh size of $0.2\Bloch$ and a sweep time of \SI{100}{\micro s}.}
    \label{tab:tilt-direction}
\end{table}

As shown in Appendix~\ref{app:demag}, the $xz$-plane is the preferred coherent-rotation plane because $N_x$ is the minimum in-plane demagnetizing factor. When the field is tilted toward the $x$-axis, the external field lies in this plane, and the usual two-dimensional Stoner-Wohlfarth model is the corresponding $xz$ cross-section of the three-dimensional model. Using $N_x=0.13202$, both calculations predict $\mun\HSW=\SI{6.9793}{T}$ (Table~\ref{tab:Kshape}). The simulated \Hc{} values agree well with this value both with and without precession. Likewise, for the diagonal field tilt, the simulated values agree well with the three-dimensional prediction. For both tilt directions, the deviations from the model are smaller than \SI{0.04}{\%}.

Changing the azimuthal direction of the field tilt changes the Zeeman energy and therefore the position and curvature of the pre-switching local energy minimum. It can consequently shift the external field at which the local minimum loses stability without changing the direction of the unstable mode. When the external field is tilted in the $y$ direction, the three-dimensional model predicts that the state becomes unstable in the $x$ direction at $\mun\HSW=\SI{7.012}{T}$. If the magnetization were constrained to the $yz$-plane, the Stoner-Wohlfarth model would use the larger in-plane demagnetizing factor, $N_y=0.34024$, and predict $\mun\HSW=\SI{7.313}{T}$. The latter value does not apply because the magnetization is free to leave the $yz$-plane.
With the standard sweep time of \SI{10}{\micro s}, the simulated values were \SI{7.027}{T} without precession and \SI{7.054}{T} with precession. Increasing the sweep time to \SI{100}{\micro s} reduced them to \SI{7.017}{T} and \SI{7.019}{T}, respectively, placing both within \SI{0.10}{\%} of the three-dimensional model prediction. The larger deviation from the static model at \SI{10}{\micro s} is predominantly a finite-sweep-time effect.

The static three-dimensional model predicts \Hsw{}, but it does not predict the subsequent time-dependent path. With precession excluded, the magnetization rotates through the easier $x$ direction regardless of the field-tilt direction. Sun and Wang show that finite LLG precession produces dynamical trajectories that need not follow the steepest-energy-descent path \cite{sun2005fast}. In our simulations with precession included, the magnetization first moves in an $x$-like direction at the onset of switching and subsequently precesses, passing close to the $y$-axis at $\overline{m_z}=0$, regardless of the field-tilt direction. Thus, the field-tilt direction can change \Hc{} without changing the qualitative reversal trajectory, and similar trajectories do not imply identical switching fields.

Additional tests were performed with the initial magnetization tilted toward the $x$-axis, toward the $y$-axis, or halfway between them, while the external field either used the same tilted axis or remained along the $z$-axis. When the same tilted axis was used, the initial magnetization and reverse field were antiparallel. In all cases, before switching, the magnetization relaxed close to the $+z$-axis, and any remaining transverse component was determined by the external field rather than by the initial magnetization tilt. Changing the initial magnetization direction altered $\mun\Hc$ by at most \SI{0.03}{T}, or less than \SI{0.5}{\%}, and did not qualitatively change the magnetization trajectory.

\section{\nohang Shape Anisotropy Calculation\label{app:demag}}

\subsection{Calculation of Demagnetizing Factors}

Magnetometric demagnetizing factors, obtained by averaging the demagnetizing field over the particle volume, are the appropriate factors for our simulations \cite{chen2002demagnetizing}. Except for the two rounded prisms, the demagnetizing factors in Table~\ref{tab:Kshape} were calculated using \texttt{DemagCal} \cite{demagcal}, which implements analytical and numerical solutions for uniformly magnetized geometries. We used its corresponding solutions for general prisms \cite{prism}, ellipsoids \cite{ellipsoid}, and cylinders \cite{cylinder}. As a basic consistency check, we also used the same micromagnetic method described below to verify the demagnetizing factors obtained with \texttt{DemagCal} \cite{demagcal} for these geometries.

For the two rounded prisms, we instead determined the demagnetizing factors by micromagnetic calculations in which the magnetization was constrained to remain spatially uniform. Although the factors can be extracted from either the volume-averaged demagnetizing field or the magnetostatic energy, we used the energy reported by the solver.

For a uniformly magnetized particle, the volume-averaged demagnetizing field satisfies
\begin{equation}
\langle \mathbf H_d \rangle_V = -M_s\mathbf N\mathbf m,
\end{equation}
where $M_s$ is the saturation magnetization, $\mathbf m$ is the unit magnetization vector, and $\mathbf N$ is the demagnetizing tensor defined by volume averaging. For non-ellipsoidal particles, the local demagnetizing field generally varies throughout the volume even when the magnetization is uniform.

Taking $x$, $y$, and $z$ along the principal axes of $\mathbf N$, the tensor is diagonal:
\begin{equation}
\mathbf N =
\left(\begin{array}{ccc}
N_x & 0 & 0 \\
0 & N_y & 0 \\
0 & 0 & N_z
\end{array}\right).
\end{equation}
We use the SI normalization, for which
\begin{equation}
N_x+N_y+N_z=1.
\end{equation}

The magnetostatic energy of a uniformly magnetized particle of volume $V$ is \cite{donahue2002analysis}
\begin{equation}
E_d = \frac{\mu_0 M_s^2 V}{2}
\left(N_xm_x^2+N_ym_y^2+N_zm_z^2\right),\label{eq:Edemagappendix}
\end{equation}
where $m_x$, $m_y$, and $m_z$ are the components of $\mathbf m$.

We perform three calculations with the uniform magnetization fixed along the principal axes: $\mathbf m=(1,0,0)$, $(0,1,0)$, and $(0,0,1)$. The corresponding demagnetizing energies $E_x$, $E_y$, and $E_z$ give
\begin{equation}
N_x=\frac{2E_x}{\mu_0M_s^2V},\qquad
N_y=\frac{2E_y}{\mu_0M_s^2V},\qquad
N_z=\frac{2E_z}{\mu_0M_s^2V}.
\end{equation}
Only the demagnetizing contribution to the energy is used in this extraction, and the magnetization is not allowed to relax into a nonuniform configuration.

As a numerical consistency check, we verify that $N_x+N_y+N_z$ approaches unity upon mesh refinement. Deviations from unity indicate numerical or discretization errors.

\subsection{Derivation of the Shape Anisotropy Constant}

We now use these demagnetizing factors to derive Eq.~\ref{eq:Kshape} for coherent rotation between the positive and negative $z$-axes. First, we write the uniform normalized magnetization as $\mathbf{m}=(\sin\theta\cos\phi,\sin\theta\sin\phi,\cos\theta)$. Taking the magnetocrystalline easy axis to be $z$, we then add the uniaxial magnetocrystalline anisotropy energy to the magnetostatic energy in Eq.~\ref{eq:Edemagappendix}:
\begin{equation}
\begin{split}
E &= K_1 V \sin^2\theta + K_2 V \sin^4\theta \\
  &\quad + \frac{\mun M_s^2 V}{2} \big( N_x \sin^2\theta\cos^2\phi
    + N_y \sin^2\theta\sin^2\phi \\
  &\quad + N_z - N_z\sin^2\theta \big),
\end{split}
\end{equation}
where we used $\cos^2\theta = 1-\sin^2\theta$.
Dropping the constant term $\mun M_s^2 N_z V/2$, as is conventional for anisotropy energies, and dividing by $V$ gives the combined magnetocrystalline and shape anisotropy energy density, 
\begin{equation}
\begin{split}
\frac{E_\text{a}}{V} &= \left[ K_1 + \frac{\mun M_s^2}{2}
  \left( N_x \cos^2\phi + N_y \sin^2\phi - N_z \right) \right] \sin^2\theta \\
  &\quad + K_2 \sin^4\theta.
\end{split}
\label{eq:shape-energy-angles}
\end{equation}
Since the $K_1$, $K_2$, and $N_z$ terms are independent of $\phi$, minimizing
Eq.~\ref{eq:shape-energy-angles} over all in-plane azimuthal angles amounts to
minimizing
\begin{equation}
N_x\cos^2\phi + N_y\sin^2\phi = N_x + (N_y - N_x)\sin^2\phi.
\label{eq:minimizing}
\end{equation}
For $N_y > N_x$, the minimum occurs at $\phi = 0$ or $\pi$ (rotation through the $x$-axis), while for $N_x > N_y$, it occurs at $\phi = \pi/2$ or $3\pi/2$ (rotation through the $y$-axis). For $N_x = N_y$, all in-plane directions are equivalent.
In each case, the minimum value of Eq.~\ref{eq:minimizing} can be written as
\begin{equation}
    N_\perp = \min(N_x, N_y),
\end{equation}
which is the $N_\perp$ in Eq.~\ref{eq:Kshape}.
After minimization over $\phi$, Eq.~\ref{eq:shape-energy-angles} becomes
\begin{equation}
\begin{split}
\frac{E_\text{a}(\theta)}{V}
  &= \left[K_1 + \frac{\mun M_s^2}{2}(N_\perp - N_z)\right]\sin^2\theta
     + K_2\sin^4\theta \\
  &= \Ku\sin^2\theta + K_2\sin^4\theta.
\end{split}
\label{eq:coherent-energy-path}
\end{equation}

This derivation shows why Eq.~\ref{eq:Kshape} uses the minimum in-plane demagnetizing factor and identifies the corresponding preferred coherent-rotation plane. The effects of the field-tilt direction on the switching field and the subsequent LLG trajectory are examined in Appendix~\ref{app:angle}.

\section{\nohang Coherent Rotation with Second Magnetocrystalline Anisotropy Constant $\mathbf{K_2}$\label{app:K2}}

Magnetocrystalline anisotropy terms of higher order than the $K_1$ term have previously been incorporated into coherent-rotation models of magnetization reversal \cite{kronmuller2003micromagnetism,bonet1999three}. More generally, coherent-rotation switching has been formulated for arbitrary anisotropy energy functions \cite{thiaville1998extensions}. Here, we consider the influence of the second uniaxial magnetocrystalline anisotropy constant, $K_2$, on both the reversal energy barrier and the Stoner-Wohlfarth switching field. We first derive the zero-field and field-dependent energy barriers and the corresponding thermally reduced coercive field, \Hctherm{}, for an external field applied along the easy axis. We then examine the $K_2$-dependent energy landscape and apply the parametric construction of Stoner and Wohlfarth \cite{stoner1948a} to derive the $K_2$-dependent switching field as a function of field angle, without assuming that $K_2/\Ku$ is small. Finally, we briefly discuss higher-order anisotropy terms and why they are neglected under the room-temperature conditions considered in this work.

\subsection{Energy Barriers and Thermally Reduced Coercivity}

Let $\mathcal{E}\equiv E/V$ denote the energy density of a coherently rotating particle of volume $V$. Including $K_2$, the uniaxial magnetocrystalline anisotropy energy density is
\cite{coey2010magnetism,buschow1986new,durst1986determination,
collings2023generalized,mushnikov2007magnetic,sagawa1985magnetic,
buschow2003magnetic,bolzoni1987first}
\begin{equation}
    \mathcal{E}_\text{MCA} = K_1\sin^2\theta+K_2\sin^4\theta,\label{eq:uniaxial-energy-K2}
\end{equation}
where $\theta$ is the angle between the magnetization and the positive easy axis.
For coherent rotation from the positive to negative magnetocrystalline anisotropy easy axis, shape anisotropy contributes to the quadratic term, giving $\Ku=K_1+\Kshape$ (Appendix~\ref{app:demag}, Eq.~\ref{eq:coherent-energy-path}).
Defining $\alpha$ as the angle between the negative easy axis and the external magnetic field and $H>0$ as the magnitude of the external magnetic field, the total energy density is therefore
\begin{equation}
    \mathcal{E}(\theta)  = \Ku\sin^2\theta+K_2\sin^4\theta+\mun M_s H\cos(\alpha+\theta).
    \label{eq:K2-total-energy}
\end{equation}

For $\Ku>0$ and $K_2>0$, the maximum along the zero-field coherent-rotation path remains at $\theta=\SI{90}{\degree}$. The zero-field energy barrier is therefore
\begin{equation}
    \Delta E_0=(\Ku+K_2)V. \label{eq:K2-zero-field-barrier}
\end{equation}

For a reverse field applied along the easy axis ($\alpha=\SI{0}{\degree}$) below the switching field, the initial state $\theta=0$ remains a metastable energy minimum. The saddle point occurs at an intermediate angle $\theta_s$, where Eq.~\ref{eq:K2-total-energy} is maximum along the coherent-rotation path. This angle satisfies
\begin{equation}
    \mun M_s H = 2\cos\theta_s
    \left( \Ku+2K_2\sin^2\theta_s \right).
    \label{eq:K2_saddle}
\end{equation}
The energy barrier for coherent rotation is the difference between the saddle-point and metastable-state energies,
\begin{equation}
    \Delta E(H) = V\left[ \mathcal{E}(\theta_s)-\mathcal{E}(0) \right].
    \label{eq:K2_barrier_definition}
\end{equation}
Defining $c=\cos\theta_s$ and using Eq.~\ref{eq:K2_saddle} gives
\begin{equation}
    \frac{\Delta E(H)}{V} = (1-c)^2
    \left[ \Ku+K_2-2K_2c-3K_2c^2 \right].
    \label{eq:K2_barrier}
\end{equation}

Setting Eq.~\ref{eq:K2_barrier} equal to $25\kB T$ determines $c=\cos\theta_s$, and hence the saddle-point angle $\theta_s$, for thermally assisted reversal in a measurement time of \SI{1}{s}. The external field associated with this saddle point, \Hctherm{}, is then obtained from Eq.~\ref{eq:K2_saddle}:
\begin{equation}
    \mun\Hctherm = \frac{2c}{M_s} \left[ \Ku+2K_2(1-c^2) \right].
    \label{eq:Hctherm_K2}
\end{equation}
For $K_2=0$, Eqs.~\ref{eq:K2_barrier} and \ref{eq:Hctherm_K2} reduce to the coherent-rotation result given in Eq.~\ref{eq:Hctherm-coherent}.

\subsection{Energy Landscape and Stoner-Wohlfarth Switching}

We next consider the switching field for an external field applied at an arbitrary angle $\alpha$. For this derivation, it is convenient to resolve the external field into
\begin{equation}
    H_x=H\sin\alpha,
    \qquad
    H_z=-H\cos\alpha ,
\end{equation}
so that Eq.~\ref{eq:K2-total-energy} can equivalently be written as
\begin{equation}
    \mathcal{E}(\theta) = \Ku\sin^2\theta+K_2\sin^4\theta-\mun M_s
    \left[ H_x\sin\theta+H_z\cos\theta \right].
    \label{eq:K2-energy-components}
\end{equation}

For a given field angle $\alpha$, an equilibrium orientation satisfies $\partial\mathcal{E}/\partial\theta=0$, while stability of a metastable minimum requires $\partial^2\mathcal{E}/\partial\theta^2>0$.
At an instability where the metastable minimum disappears, the second derivative becomes zero. The equilibrium and loss-of-stability conditions are therefore
\begin{equation}
    \begin{split}
        \frac{\partial\mathcal{E}}{\partial\theta}
        ={}&
        2\Ku\sin\theta\cos\theta
        +4K_2\sin^3\theta\cos\theta\\
        &-\mun M_s
        \left[
            H_x\cos\theta-H_z\sin\theta
        \right]
        =0 ,
    \end{split}
    \label{eq:1storderderiv}
\end{equation}
and
\begin{equation}
    \begin{split}
        \frac{\partial^2\mathcal{E}}{\partial\theta^2}
        ={}&
        2\Ku\left(\cos^2\theta-\sin^2\theta\right)\\
        &+4K_2
        \left(
            3\sin^2\theta\cos^2\theta-\sin^4\theta
        \right)\\
        &+\mun M_s
        \left[
            H_x\sin\theta+H_z\cos\theta
        \right]
        =0.
    \end{split}
    \label{eq:2ndorderderiv}
\end{equation}
In most cases considered below, this loss of stability directly produces irreversible switching; we denote the corresponding field and magnetization angle by \Hsw{} and $\theta_\text{sw}$, respectively. An exception occurs for $\alpha=\SI{0}{\degree}$ and $K_2>\Ku/4$, for which the first loss of stability instead leads to another metastable state before a second
instability produces irreversible switching.

\begin{figure}[tbph]
    \includegraphics[width=0.48\textwidth]{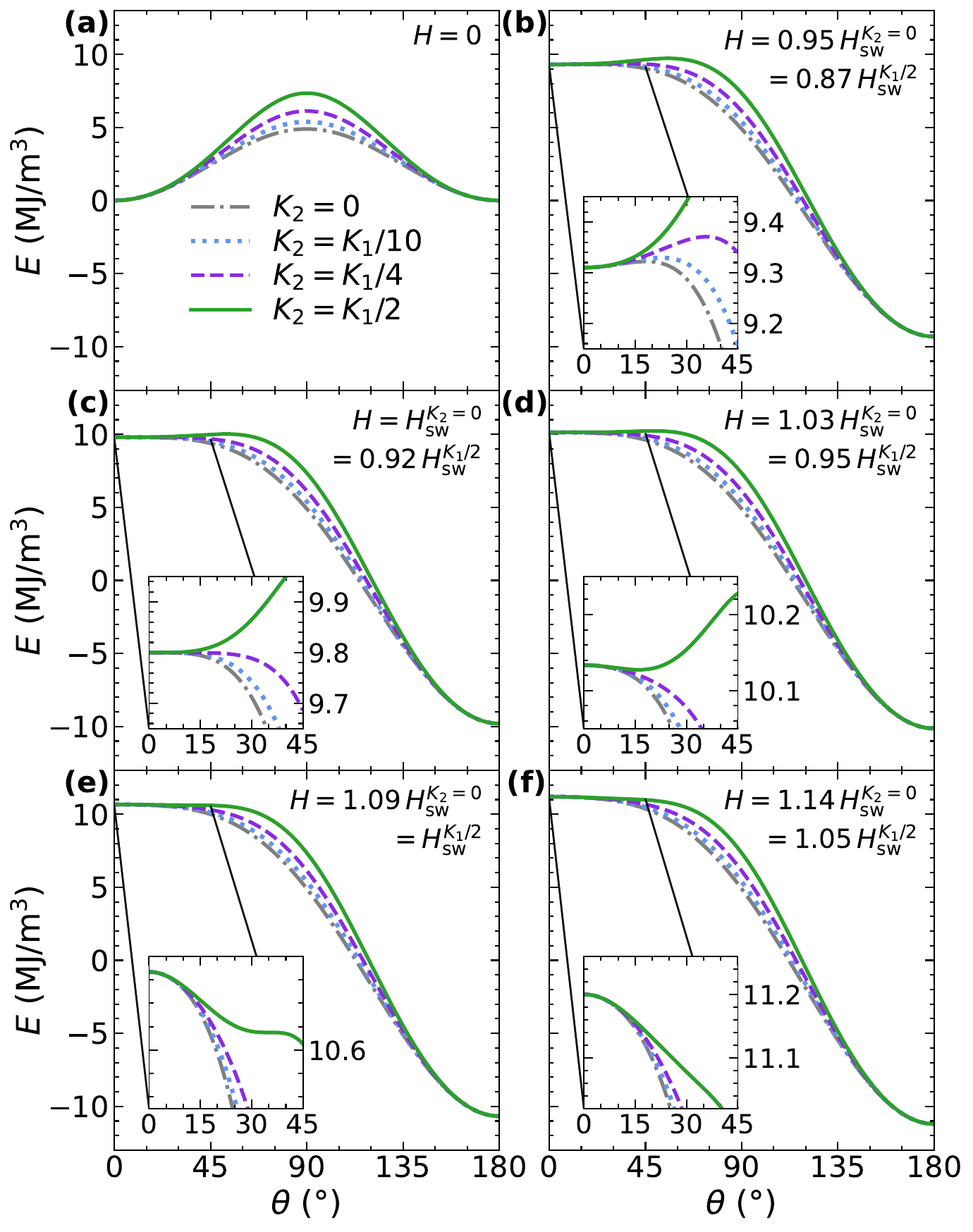}
    \caption{Energy density as a function of magnetization angle, $\mathcal{E}(\theta)$, for a magnetic field applied along the negative easy axis ($\alpha=\SI{0}{\degree}$) for various $K_2$ values, with $K_u=K_1$.
The field magnitude is increased from (a) $H=0$ to (b) $H=0.95\Hsw^{K_2=0}$ to (c) $H=\Hsw^{K_2=0}$ to (d) $H=0.95\Hsw^{K_2=K_1/2}$ to (e) $H=\Hsw^{K_2=K_1/2}=1.09\Hsw^{K_2=0}$ to (f) $H=1.05\Hsw^{K_2=K_1/2}$, where $\Hsw^{K_2=0}=2K_1/(\mun M_s)$.
}
    \label{fig:K2-energy}
\end{figure}

The effect of $K_2$ for switching with $\alpha=\SI{0}{\degree}$ can be seen directly in the energy density plotted in Fig.~\ref{fig:K2-energy}. For $K_2\leq K_u/4$, the metastable minimum at $\theta=\SI{0}{\degree}$, visible in Fig.~\ref{fig:K2-energy}(a,b), flattens when $H=2K_u/(\mun M_s)$, as shown in Fig.~\ref{fig:K2-energy}(c). At this field, Eqs.~\ref{eq:1storderderiv} and \ref{eq:2ndorderderiv} are satisfied and the state becomes unstable. Because no other metastable minimum is available, the magnetization switches directly to the opposite easy-axis direction, $\theta=\SI{180}{\degree}$. Thus,
\begin{equation}
    \Hsw(\alpha=0) = \frac{2K_u}{\mun M_s}, \quad K_2\leq K_u/4.\label{eq:Hsw-K2-easy-small}
\end{equation}
When $K_2>K_u/4$, the state at $\theta=\SI{0}{\degree}$ loses stability at the same field, but this first instability does not produce irreversible switching. Instead, the magnetization rotates into a local minimum, shown in Fig.~\ref{fig:K2-energy}(d). At a larger field, this remaining minimum flattens and disappears (Fig.~\ref{fig:K2-energy}(e)), as Eqs.~\ref{eq:1storderderiv} and \ref{eq:2ndorderderiv} are satisfied once again at a nonzero $\theta_\text{sw}$. At this field, the magnetization switches irreversibly toward $\theta=\SI{180}{\degree}$. This two-regime easy-axis behaviour has been described previously \cite{asti1980theory,kronmuller2003micromagnetism}; the larger irreversible switching field is derived below.

Equations~\ref{eq:1storderderiv} and \ref{eq:2ndorderderiv} cannot conveniently be solved directly to obtain \Hsw{} as a function of $\alpha$. We therefore follow the indirect solution procedure of Stoner and Wohlfarth \cite{stoner1948a}. For a fixed field angle $\alpha$, they noted that directly solving their equilibrium condition, analogous to Eq.~\ref{eq:1storderderiv}, for $\theta(H,\alpha)$ leads to a troublesome quartic polynomial. Instead, they evaluated $H$ for selected values of $\theta$ at each $\alpha$. Here, we similarly treat the switching angle $\theta_\text{sw}$ as the independent parameter and solve the equilibrium and loss-of-stability conditions, Eqs.~\ref{eq:1storderderiv} and \ref{eq:2ndorderderiv}, for the corresponding switching field and field angle.
Solving these equations gives
\begin{equation}
    \begin{split}
        \mun M_s H_x  & = 2\sin^3(\theta_\text{sw}) \left[ K_u-4K_2+6K_2\sin^2(\theta_\text{sw}) \right],\\
        \mun M_s H_z  & = -2\cos^3(\theta_\text{sw}) \left[ K_u+6K_2\sin^2(\theta_\text{sw}) \right],
    \end{split}\label{eq:Hx,Hz}
\end{equation}
and the magnitude and angle of the corresponding switching field are
\begin{equation}
    \begin{split}
        \Hsw(\theta_\text{sw}) &= \sqrt{H_x^2+H_z^2},\\
        \alpha(\theta_\text{sw}) &= \tan^{-1}\frac{H_x}{-H_z}.
    \end{split}\label{eq:parametric}
\end{equation}
$-H_z$ appears in the denominator of the $\tan^{-1}$ function because $H_z=-H\cos{(\alpha)}$ and $\alpha$ is measured from the negative $z$-axis.
We evaluate $\theta_\text{sw}$ from \SI{0}{\degree} to \SI{90}{\degree} and retain the solutions corresponding to the field-angle range $\alpha\in[\SI{0}{\degree},\SI{90}{\degree}]$. For $K_2\leq K_u/4$, the full $\theta_\text{sw}$ range contributes; the $K_2>K_u/4$ case is discussed below.
Each triplet corresponding to irreversible switching has a direct physical meaning: for a field applied at fixed $\alpha$ and increased in magnitude, \Hsw{} is the field at which the magnetization switches, and $\theta_\text{sw}$ is its angle immediately before this switch.

For a field applied along the easy axis, $\alpha=\SI{0}{\degree}$, $H_x=H\sin{\alpha}=0$. Setting $H_x=0$ in Eq.~\ref{eq:Hx,Hz} gives two possible instability conditions. The first is $\theta_\text{sw}=\SI{0}{\degree}$, which gives $H=2K_u/(\mun M_s)$. For $K_2\leq K_u/4$, this loss of stability produces irreversible switching, as discussed above. For $K_2>K_u/4$, however, it is only the first instability, which leads to reversible rotation of the magnetization into the metastable minimum shown in Fig.~\ref{fig:K2-energy}(d). In this regime, $H_x=0$ also has a nonzero solution,
\begin{equation}
    \sin^2\theta_\text{sw} = \frac{4K_2-K_u}{6K_2} = \frac{2}{3}-\frac{K_u}{6K_2}, \quad K_2>K_u/4,\label{eq:theta_sw_K2}
\end{equation}
corresponding to the disappearance of this metastable minimum and the subsequent irreversible switch toward the opposite easy axis. Substituting Eq.~\ref{eq:theta_sw_K2} into Eq.~\ref{eq:Hx,Hz} gives the corresponding easy-axis irreversible switching field,
\begin{equation}
    \Hsw(\alpha=0) = \frac{4K_2}{3\sqrt{6}\,\mun M_s} \left( 2+\frac{K_u}{K_2} \right)^{3/2}, \qquad K_2>K_u/4.\label{eq:Hsw-K2-easy-large}
\end{equation}
These expressions agree with the easy-axis coherent-rotation results of Kronm\"uller and F\"ahnle \cite{kronmuller2003micromagnetism}. For $K_u=K_1$ and $K_2=K_1/2$, they give $\theta_\text{sw}=\sin^{-1}(\sqrt{1/3})\approx\SI{35.3}{\degree}$ and $\Hsw\approx1.09\,\Hsw^{K_2=0}$, consistent with Fig.~\ref{fig:K2-energy}(e).

\begin{figure}[tbph]
    \includegraphics[width=0.48\textwidth]{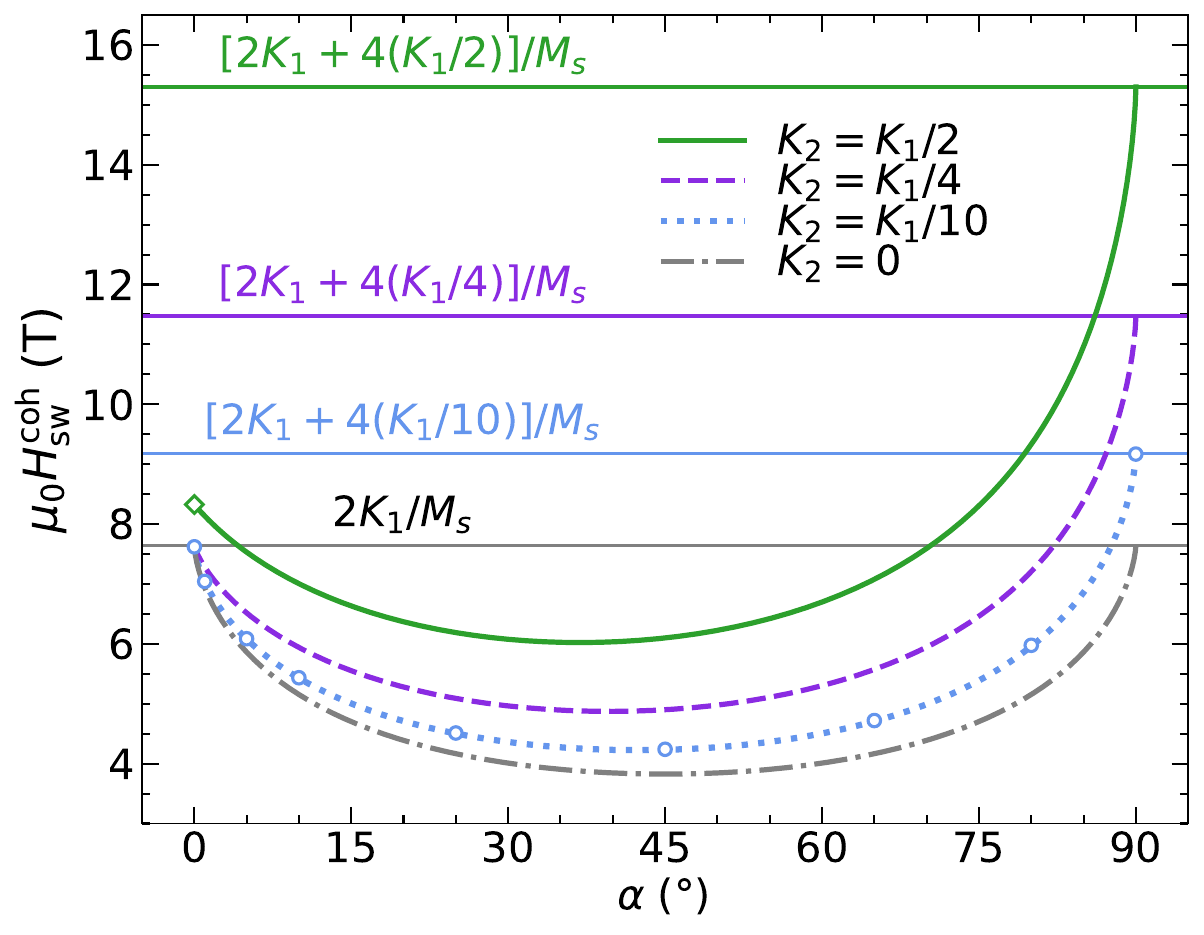}
    \caption{\HSW{} as a function of $\alpha$ from Eq.~\ref{eq:parametric} for $K_u=K_1=\SI{4.9}{MJ/m^3}$ and various $K_2$ values. For each $K_2$, a horizontal line is plotted at $H=(2K_1 + 4K_2)/(\mun M_s)$, corresponding to the hard-axis switching field at $\alpha=\SI{90}{\degree}$. At $\alpha=\SI{0}{\degree}$, $\HSW=2K_1/(\mun M_s)$ for $K_2 \leq K_1/4$. For $K_2 > K_1/4$, the magnetization first becomes unstable at this field but irreversibly switches at the larger \HSW{} given by Eq.~\ref{eq:Hsw-K2-easy-large}. %
Micromagnetic simulations of the coherently rotating \SI{5}{nm} sphere for selected $K_2$ and $\alpha$ values are plotted as open markers.
    }
    \label{fig:Hsw-alpha}
\end{figure}

Since the Stoner-Wohlfarth model describes coherent rotation, we denote the calculated switching field by \HSW{} in the remainder of the article.
Figure~\ref{fig:Hsw-alpha} shows the resulting $\HSW(\alpha)$ curves. 
For $K_2=0$, Eq.~\ref{eq:parametric} reduces to the conventional Stoner-Wohlfarth result in Eq.~\ref{eq:HSW}. For $0<K_2\leq K_u/4$, the easy-axis switching field remains $\HSW=2K_u/(\mun M_s)$, while \HSW{} increases relative to the $K_2=0$ case at nonzero field angles and reaches
\begin{equation}
    \Ha^{K_2} = \frac{2K_u+4K_2}{\mun M_s}\label{eq:Ha-K2}
\end{equation}
for a field along the hard axis ($\alpha=\SI{90}{\degree}$), consistent with Refs.~\cite{durst1986determination,buschow1986new,skomski1999permanent}.
For $K_2>K_u/4$, the easy-axis irreversible switching field also increases according to Eq.~\ref{eq:Hsw-K2-easy-large}.

For room-temperature \Ndfeb{}, we use $K_2=\SI{0.65}{MJ/m^3}\approx0.13K_1$ \cite{skomski1999permanent}. This satisfies $K_2\leq K_u/4$ for all particle shapes considered in this work. Consequently, $K_2$ does not change \HSW{} at $\alpha=\SI{0}{\degree}$ and produces only a small increase at the field angle $\alpha=\SI{0.01}{\degree}$ used in our simulations.
For each shape, its corresponding \Ku{} value from Table~\ref{tab:Kshape} was inputted in Eqs.~\ref{eq:Hx,Hz} and \ref{eq:parametric}, and the parametric solution at $\alpha=\SI{0.01}{\degree}$ was used to obtain \HSW{}. At this angle, $\HSW/\Ha=0.9953336$ for $K_2=0$.
For $K_2=\SI{0.65}{MJ/m^3}$, the shape dependence of \Ku{} gives $\HSW/\Ha$ values ranging from 0.9962800 for the prolate spheroid to 0.9965162 for the oblate spheroid.
Micromagnetic simulations of the coherently rotating \SI{5}{nm} sphere, included in Fig.~\ref{fig:Hsw-alpha}, follow the calculated $\HSW(\alpha)$ curves for representative $K_2$ values both above and below $K_u/4$, validating the analytical switching field used in this work. For the embedded Stoner-Wohlfarth picture discussed in Sec.~\ref{sec:K2}, \Ku{} is replaced by $K_1$, since the local demagnetizing field is already included explicitly in the total effective field. The distinction between \HSW{} and \Hc{} at field angles above \SI{45}{\degree}, including the effect of finite $K_2$, is shown in the Supplemental Material~\cite{supplemental}.

\subsection{Anisotropy Terms Beyond $\mathbf{K_2}$}

For completeness, the magnetocrystalline anisotropy energy of tetragonal \Ndfeb{} can contain terms beyond those retained in Eq.~\ref{eq:uniaxial-energy-K2}. To sixth order, these include the next uniaxial term $K_3\sin^6(\theta)$ and basal-plane terms with azimuthal dependence, such as $K_2'\cos(4\phi)\sin^4(\theta)$ and $K_3'\cos(4\phi)\sin^6(\theta)$ \cite{herbst1991R,collings2023generalized,coey2010magnetism,mushnikov2007magnetic,sagawa1985magnetic,buschow2003magnetic,bolzoni1987first,skomski2008simple}.
The coefficients of these higher-order terms are small for \Ndfeb{} near room temperature compared with $K_1$ and $K_2$ \cite{bolzoni1987first}, and basal-plane anisotropy is negligible under these conditions \cite{zhong1993on}.
We therefore retain $K_2$ as the leading correction to the $K_1$-only anisotropy while neglecting still higher-order terms.

At lower temperatures, the anisotropy constants of \Ndfeb{} change substantially and the material undergoes a spin-reorientation transition to an easy-cone state \cite{kronmuller2003micromagnetism,mushnikov2007magnetic,buschow1986new,toga2016monte}.
Higher-order uniaxial and basal-plane terms can become more important at low temperatures and modify the detailed angular dependence of the anisotropy.

\bibliography{refs.bib}

\end{document}


\title{Supplemental Material\\Role of Size and Shape in Reversal of Single Permanent Magnetic Particles}

\author{Juliana Lisik}
\email[Contact author: ]{jbesler@sfu.ca}
\affiliation{Department of Physics, Simon Fraser University, Burnaby, British Columbia, Canada}

\author{Afan Terko}
\affiliation{Department of Physics, Simon Fraser University, Burnaby, British Columbia, Canada}

\author{Thomas Schrefl}
\email[Contact author: ]{thomas.schrefl@donau-uni.ac.at}
\affiliation{Department for Integrated Sensor Systems, University for Continuing Education Krems, Wiener Neustadt, Austria}

\author{Erol Girt}
\email[Contact author: ]{egirt@sfu.ca}
\affiliation{Department of Physics, Simon Fraser University, Burnaby, British Columbia, Canada}

\date{\today}

\maketitle

The Supplemental Material begins with the Time Dependence and Mesh Size Dependence sections referred to in the main text, which validate the numerical choices described there. The remaining sections use the same numbering and titles as the main text; each adds material to the corresponding section of the main text.

\renewcommand{\thefigure}{S\arabic{figure}}
\renewcommand{\thetable}{S\arabic{table}}

\section*{Numerical Validation}

\subsection*{Time Dependence}

\begin{figure}[tbph]
    \includegraphics[width=0.5\textwidth]{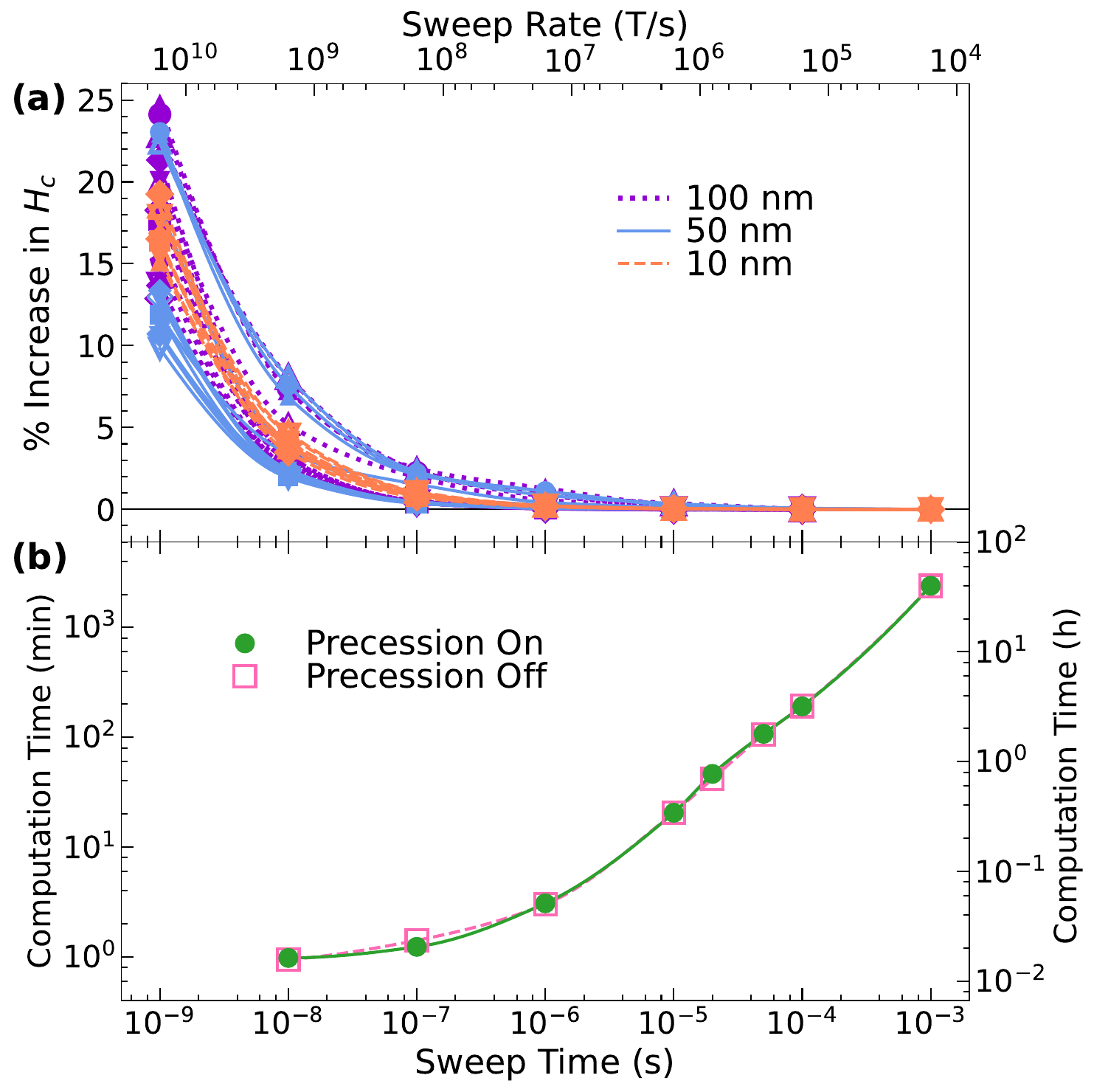}
    \caption{(a) Percent increase in \Hc{} for the 10, 50, and \SI{100}{nm} sizes of all shapes and (b) computation time for the \SI{10}{nm} sphere with LLG precession on and off, both as a function of magnetic field sweep time for a \SI{16}{T} field range (top axis: sweep rate).
For the 10 and \SI{50}{nm} particles, percent increase is calculated relative to \Hc{} at \SI{1}{ms}; for the \SI{100}{nm} particles, it is calculated relative to \Hc{} at \SI{100}{\micro s}.
    }
    \label{supfig:timedep}
\end{figure}

\begin{figure}[tbph]
    \includegraphics[width=0.48\textwidth]{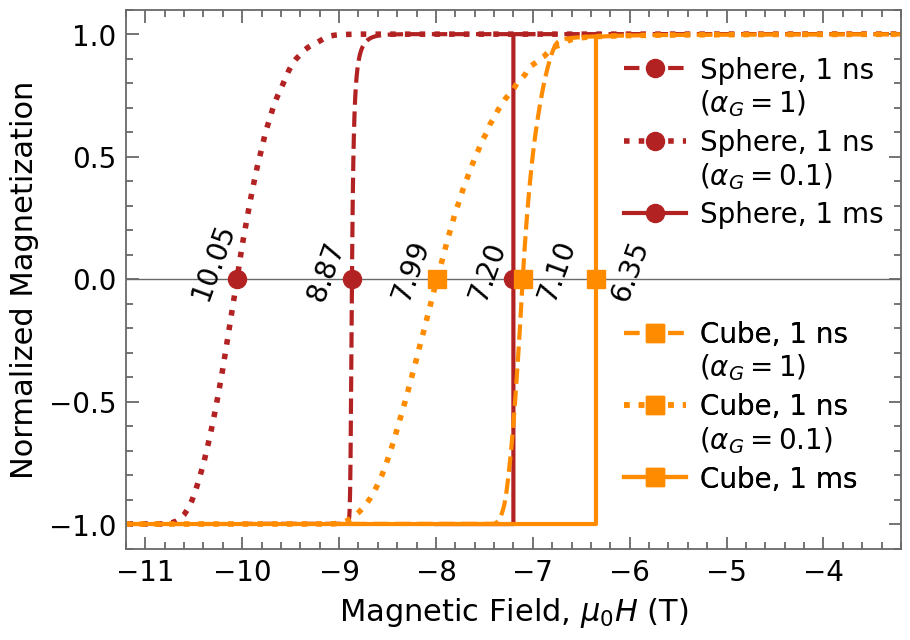}
    \caption{Normalized magnetization versus external magnetic field for the \SI{50}{nm} sphere and cube at sweep times of \SI{1}{ns} and \SI{1}{ms}, defined for a \SI{16}{T} field range. The \SI{1}{ns} curves are shown for $\alphaG=1$ and 0.1; the \SI{1}{ms} curves are shown for $\alphaG=1$, as these data overlap the $\alphaG=0.1$ data.
    }
    \label{supfig:timedep-m(h)}
\end{figure}

The coercive field of a magnetic system depends on the sweep rate of the magnetic field \cite{sharrock1994time}. In this work, we are interested in quasi-static magnetization reversal. Thus, we must use a sweep rate that avoids dynamic effects on \Hc{}.
For all shapes at sizes of 10, 50, and \SI{100}{nm}, Fig.~\ref{supfig:timedep}(a) shows the percent increase in \Hc{} as a function of the magnetic field sweep rate $R$, expressed as the time required to sweep a \SI{16}{T} field interval. The 10 and \SI{50}{nm} results span \SI{1}{ns} to \SI{1}{ms} and are referenced to \Hc{} at \SI{1}{ms}. Because a \SI{1}{ms} sweep time was very computationally expensive for the \SI{100}{nm} particles, those results span \SI{1}{ns} to \SI{100}{\micro s} and are referenced to \Hc{} at \SI{100}{\micro s}. All data in Fig.~\ref{supfig:timedep} were obtained using a Gilbert damping parameter of $\alphaG=1$.
Representative \mH{} curves for the \SI{50}{nm} sphere and cube are shown in Fig.~\ref{supfig:timedep-m(h)}. They illustrate the magnetization lag at a \SI{1}{ns} sweep time and its dependence on \alphaG{}, alongside the nearly square loops obtained at \SI{1}{ms}.
\Hc{} decreases as the sweep time increases because the magnetic moments in the particle have more time to react to the changing magnetic field. For short sweep times, the magnetization lags behind the field, but for long sweep times, the magnetization has enough time to settle into its energy minimum.

\begin{figure}[tbph]
    \includegraphics[width=0.48\textwidth]{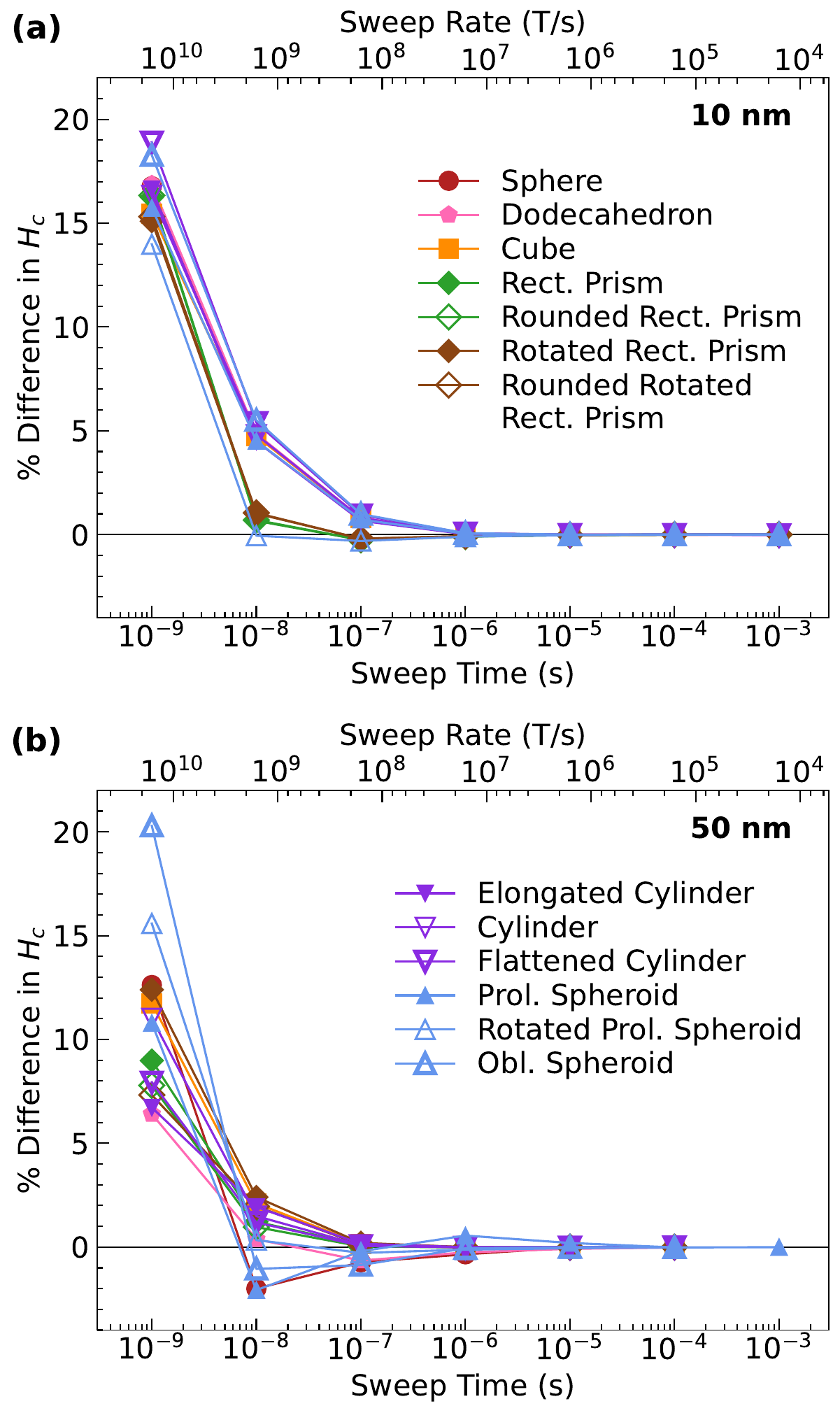}
    \caption{
Percent difference in \Hc{} due to the Gilbert damping parameter for the (a) 10 and (b) \SI{50}{nm} sizes of all shapes as a function of magnetic field sweep time for a \SI{16}{T} field range (top axis: sweep rate). Percent difference is calculated as $[H_c(\alphaG=0.1)-H_c(\alphaG=1)]/\{[H_c(\alphaG=0.1)+H_c(\alphaG=1)]/2\}\times100$. %
    }
    \label{supfig:timedepdamping}
\end{figure}

The maximum percent increases in Fig.~\ref{supfig:timedep}(a) for sweep times of \SI{1}{\micro s}, \SI{10}{\micro s}, and \SI{100}{\micro s} are 1.3, 0.4, and \SI{0.08}{\%}, respectively. %
Figure~\ref{supfig:timedep}(b) shows an example of the computation time as a function of the sweep time for the \SI{10}{nm} sphere.
In this example, increasing the sweep time from 10 to \SI{100}{\micro s} increases the computation time by approximately ten times.
To optimize the computation time while still obtaining coercive field values within \SI{0.4}{\%} of the slowest completed reference sweep, the sweep rate corresponding to \SI{10}{\micro s} per \SI{16}{T}, $R=\SI{1.6e6}{T/s}$, was used for all simulations in the article outside this section. For the \SI{10}{nm} sphere, we confirmed that \Hc{} at \SI{10}{\micro s} is within \SI{0.03}{\%} of \Hc{} in the truly quasi-static case where the external field is held at a value until the magnetization settles and subsequently stepped down.

The stronger dynamical effect of the more realistic value $\alphaG=0.1$ at short sweep times is illustrated by the \SI{1}{ns} curves in Fig.~\ref{supfig:timedep-m(h)}. Sweep-rate comparisons between $\alphaG=0.1$ and 1 for the 10 and \SI{50}{nm} data sets are shown in Fig.~\ref{supfig:timedepdamping}. At short sweep times, reducing \alphaG{} to 0.1 increases \Hc{}, whereas at longer sweep times, \alphaG{} has little effect on \Hc{}. At the sweep rate used throughout the article, corresponding to \SI{10}{\micro s} per \SI{16}{T}, the direct comparison of the two damping parameters in Sec.~\ref{sec:Hc} shows that their effect on \Hc{} is at most \SI{0.18}{\%} over the full set of particle sizes and shapes.

Figure~\ref{supfig:timedep}(a) was constructed to show the general trend of the time dependence of \Hc{}, especially that \Hc{} is effectively converged by a sweep time of \SI{10}{\micro s} for all shapes and sizes, and thus individual shapes are not emphasized. However, it is interesting to note that \Hc{} of the four \SI{50}{nm} spheroids (the higher group of blue solid-line curves) has a significantly sharper decrease with sweep time than the non-ellipsoidal \SI{50}{nm} shapes (the lower group of blue solid-line curves), while there is no clear distinction for the 10 or \SI{100}{nm} particles.

To explore this observation, we analyzed the switching duration, defined as the time taken to reverse from $\overline{m_z}=0.9$ to $\overline{m_z}=-0.9$. The following results were obtained with $\alphaG=1$.
At \SI{10}{nm}, where many shapes rotate coherently or quasi-coherently (Table~III in the main text), the switching durations are similar across shapes: the average over all shapes is approximately \SI{7}{ps} at a \SI{1}{ns} sweep time and \SI{13}{ps} at \SI{1}{ms}. These short durations are consistent with Coey's description of coherent reversal as an inherently fast process \cite{coey2010magnetism}.
At \SI{50}{nm}, the spheroids, which reverse by curling, switch faster than shapes reversing by nucleation and expansion. For example, the switching durations of the sphere and cube are approximately 7 and \SI{29}{ps}, respectively, at a \SI{1}{ns} sweep time, and 26 and \SI{68}{ps} at \SI{1}{ms}. The significantly longer switching duration of the domain wall motion inherent in the nucleation-and-expansion mode compared with the coherently rotating \SI{10}{nm} particles is also consistent with Coey \cite{coey2010magnetism}.

\begin{figure}[tbph]
    \includegraphics[width=0.5\textwidth]{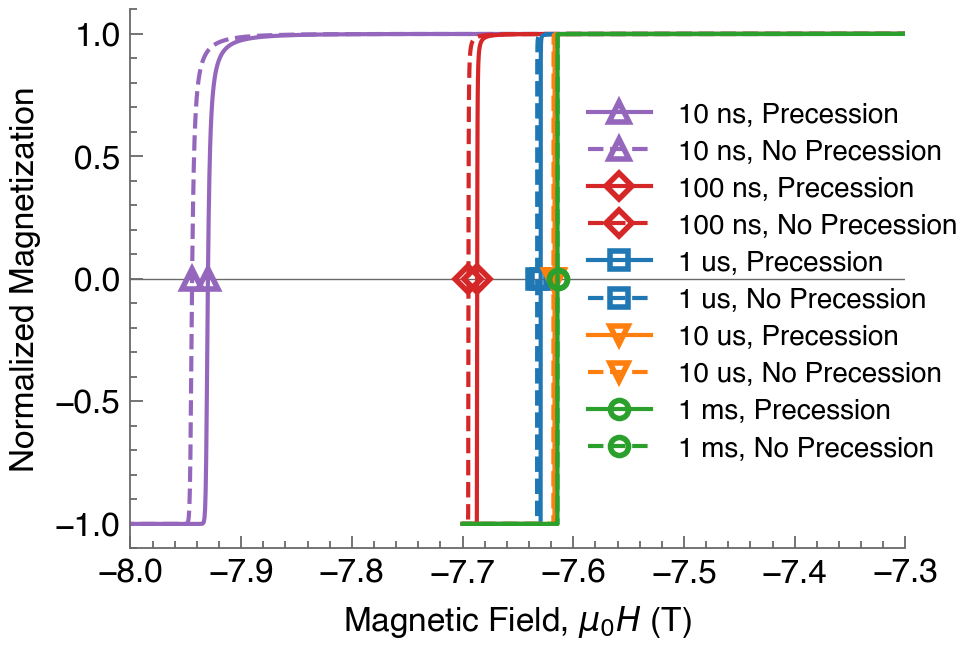}
    \caption{Normalized magnetization as a function of external magnetic field for the \SI{10}{nm} sphere. The magnetic field was applied linearly in time from \SI{8}{T} to \SI{-8}{T} over the sweep times in the legend. The solid lines represent LLG precession turned on ($\alphaG=1$), and the dashed lines represent LLG precession turned off. In the legend, \SI{}{us} represents \SI{}{\micro s}.}
    \label{supfig:LLG}
\end{figure}

The precession term in the LLG equation is another important aspect of time dependence to explore.
A common method for quasi-static simulations (when the system is given enough time to reach its equilibrium state) is minimizing the Gibbs free energy with the steepest-descent method, and this is equivalent to integrating the LLG equation without the precession term \cite{fischbacher2018micromagnetics,abert2019micromagnetics}.
Here we look at the influence of the precession term in the case of $\alphaG=1$.
Figure~\ref{supfig:LLG} compares the magnetization reversal of \SI{10}{nm} spheres for different magnetic field sweep times with and without the precession term. The magnetic field sweep time is defined for a magnetic field range of \SI{16}{T}, as in Fig.~\ref{supfig:timedep}. The magnetization as a function of field is rounder for shorter sweep times, due to the magnetization lagging behind the field, and becomes square for longer times. Since \SI{10}{nm} is below the coherent rotation size, a square loop with a switching field of $\mun\HSW{}=\SI{7.61}{T}$ is expected from the Stoner-Wohlfarth model.
Especially for shorter sweep times, Fig.~\ref{supfig:LLG} shows that turning the precession term off makes the system less reactive, increasing the coercive field.
The discrepancy between the coercive field with and without precession decreases for longer times.
At \SI{10}{\micro s}, the sweep time chosen above, the percent difference of the coercive field with and without precession is below \SI{0.1}{\%}, which is a negligible difference for all analysis performed in this article.
However, turning precession off does not reduce the computation time (Fig.~\ref{supfig:timedep}(b)). Thus, we retained precession in the LLG simulations of the main article so that they solve the full LLG equation.
The calculations performed here without precession serve as comparisons with energy minimization via the steepest-descent method.

\subsubsection*{Multiple Nucleation Sites}

\begin{figure}[tbph]
    \includegraphics[width=0.48\textwidth]{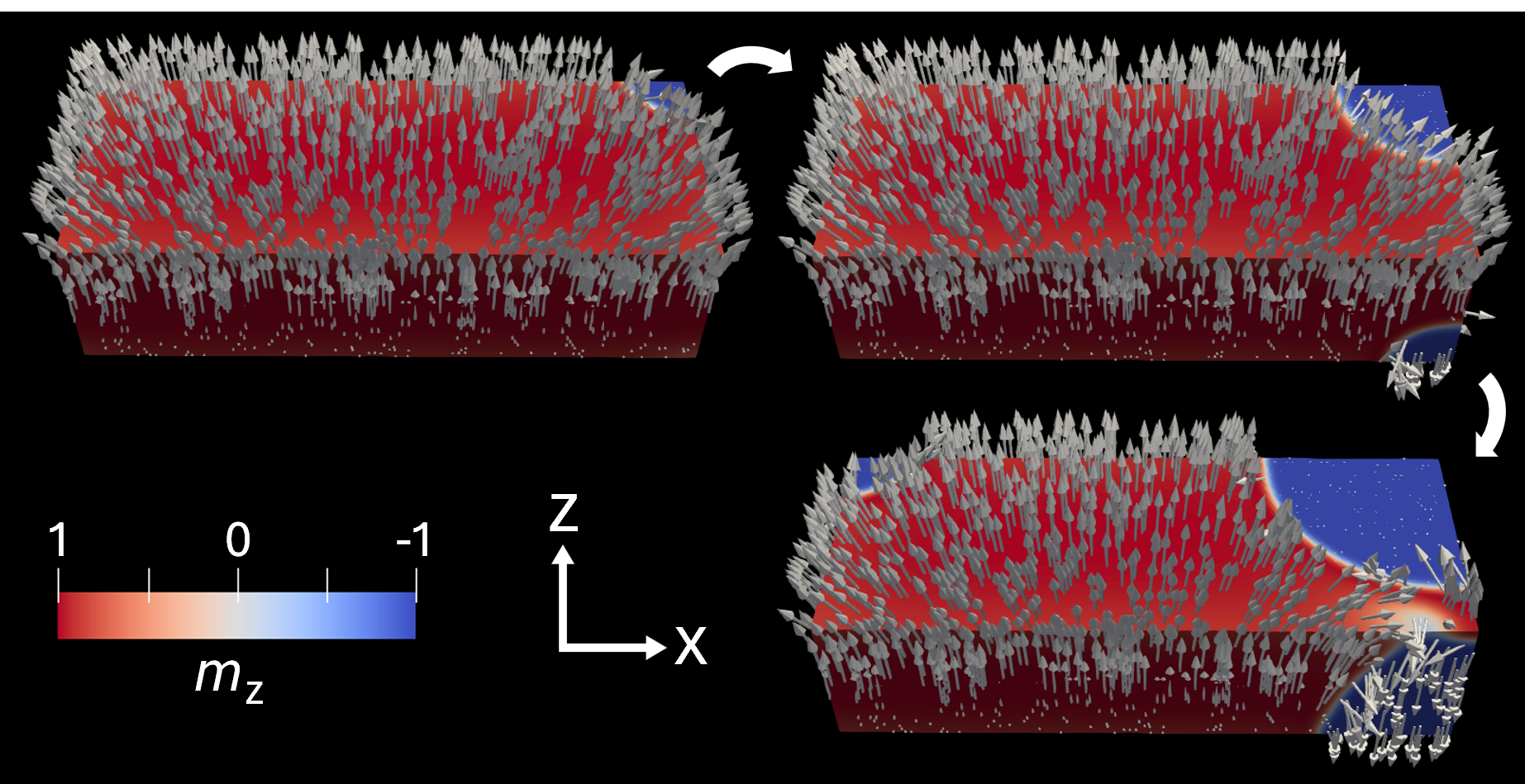}
    \caption{Three selected steps throughout reversal of the \SI{75}{nm} rectangular prism with $\alphaG=1$ to exemplify nucleation-and-expansion with secondary nucleation sites.
    }
    \label{supfig:mult-nuc-sites}
\end{figure}

Increasing the precessional dynamics by reducing $\alphaG$ from 1 to 0.1 often induces primary or secondary nucleation sites at multiple symmetry-equivalent locations on a particle. Multiple sites can also occur for $\alphaG=1$, as demonstrated in Fig.~\ref{supfig:mult-nuc-sites} for the \SI{75}{nm} rectangular prism, where secondary corners nucleate as the domain wall propagates. Changing between uniform and graded meshes can likewise alter the appearance or disappearance of additional symmetry-equivalent sites for some particles, as discussed further in Sec.~\ref{subsec:description}.
Additional nucleation sites often occur on opposite sides of the particle, consistent with a reduction in magnetostatic energy. Forster et al.~\cite{forster2003energy} noted, however, that nucleation at two sites requires the formation of two domain walls and therefore a larger domain-wall energy, so this configuration does not represent the minimum-energy reversal path.

The number of nucleation sites depends strongly on the magnetic-field sweep rate. At a sweep time of \SI{1}{ns}, the \SI{50}{nm} cube nucleates at all corners rather than at the single corner observed at \SI{1}{ms}, while the \SI{50}{nm} cylinder nucleates around both rims rather than at a localized spot on one rim. Similarly, the \SI{100}{nm} rectangular prism nucleates simultaneously at the middle of all transverse edges and at all corners at sweep times of 1 and \SI{10}{ns}, whereas only the middle of one transverse edge nucleates at \SI{1}{ms}. At the intermediate sweep time of \SI{10}{\micro s} used throughout the article, some particles exhibit two primary nucleation sites and/or secondary sites that appear during domain-wall propagation.

When two nucleation sites form on roughly opposite sides of a particle, the resulting domain walls each need to propagate through only about half the particle before meeting, which can substantially reduce the switching duration. This helps explain why the switching duration reported above for the \SI{50}{nm} cube decreases by roughly a factor of two from the \SI{1}{ms} to \SI{1}{ns} sweep time.

Thus, the multiplicity of nucleation sites can be a dynamical effect. At short sweep times, the magnetization lags behind the changing field, so nucleation occurs at a larger field magnitude and the nucleation condition can be satisfied at several symmetry-equivalent weak spots. Increasing the sweep time suppresses these additional sites. Nevertheless, the sweep-rate convergence in Fig.~\ref{supfig:timedep}(a) shows that these changes in nucleation-site multiplicity have little effect on the reported \Hc{} values. For $\alphaG=1$, the nucleation field is also at most \SI{0.006}{\%} below \Hc{} in the simulations reported in the main text, showing that once nucleation begins, reversal proceeds with essentially no further increase in field.

\subsection*{Mesh Size Dependence}

In order to accurately describe magnetic systems in micromagnetics, where atomic magnetic moments are replaced by a continuous spatial function for magnetization, the spatial discretization of the system must be small enough to resolve the structure of domain walls \cite{fischbacher2018micromagnetics,hubert1998magnetic,abert2019micromagnetics}.
If the mesh size of the simulated magnetic material is larger than the domain wall width, the exchange energy of the domain wall is underestimated.
The characteristic length for the domain-wall width is $\sqrt{\Aex/K}$, where $K$ is an anisotropy constant. %
It describes the thickness of the magnetization transition region between domains, where magnetic moments can deviate from the magnetization direction in the bulk of a domain \cite{lewis2013perspectives}.
Several characteristic lengths of the form $\sqrt{\Aex/K}$ are used in the literature. For a given system, the dominant energy term yields the smallest length, which ultimately determines the width of the transition region and, consequently, the required mesh size \cite{kronmuller2003micromagnetism}.

The magnetostatic exchange length, $\sqrt{\Aex/K_d}$, where $K_d=\mun M_s^2/2$ is the stray field energy constant, describes the importance of the exchange energy compared to the magnetostatic energy. In soft magnetic materials, $K_d$ dominates magnetocrystalline anisotropy, and the exchange energy is primarily balanced by the magnetostatic energy \cite{hubert1998magnetic}. In the literature, both $\sqrt{\Aex/(\mun M_s^2/2)}$ and $\sqrt{\Aex/(\mun M_s^2)}$ are used as definitions of the exchange length \cite{coey2010magnetism,bance2014grain,fischbacher2018micromagnetics,kovacs2023physics,rave1998corners,zhao2019coercivity}. For \Ndfeb{}, these definitions give \SI{2.79}{nm} and \SI{1.97}{nm}, respectively.

For permanent magnets, the magnetocrystalline anisotropy dominates. $\sqrt{\Aex/K_1}$ (\SI{1.28}{nm} for \Ndfeb{}) is a measure of the importance of the exchange energy compared to the magnetocrystalline anisotropy energy. It is known as the magnetocrystalline exchange length \cite{lewis2013perspectives,zhao2019coercivity,hubert1998magnetic} or the Bloch wall parameter $\Bloch$, where the Bloch wall width is $\delta_\text{B}=\pi\Bloch$ \cite{fischbacher2018micromagnetics,kovacs2023physics,hubert1998magnetic}. In this article, we use the term Bloch wall parameter (\Bloch) to avoid any ambiguity from using the term exchange length.

An exchange length using the total effective anisotropy constant, $K_\text{eff}$, can also be defined \cite{abert2019micromagnetics}. While this could be a very relevant characteristic length during magnetization reversal, $K_\text{eff}$ depends on the magnetization state and is difficult to calculate for incoherent configurations. A calculation of $K_\text{eff}$ for a uniformly magnetized system, such as $\Ku=K_1+\Kshape$, only provides an approximation of the exchange length $\sqrt{\Aex/K_\text{eff}}$ throughout the reversal process.

Some other finite-element simulation studies of magnetization reversal in \Ndfeb{} have used mesh sizes of $\sqrt{\Aex/(\mun M_s^2)}/2$ (\SI{0.985}{nm}) \cite{bance2014grain}, $\Bloch=\sqrt{\Aex/K_1}$ (\SI{1.28}{nm}) \cite{kovacs2023physics}, and \SI{1.5}{nm} \cite{fischbacher2017on}. Rave et al. \cite{rave1998corners} concluded that a discretization smaller than $\sqrt{\Aex/(\mun M_s^2/2)}$ is sufficient for permanent magnetic materials and that, for \Ndfeb{}, the switching field is virtually independent of the discretization for cell sizes less than or equal to $0.456\sqrt{\Aex/(\mun M_s^2/2)}=\SI{1.27}{nm}$.

\begin{figure}[tbph]
    \includegraphics[width=0.48\textwidth]{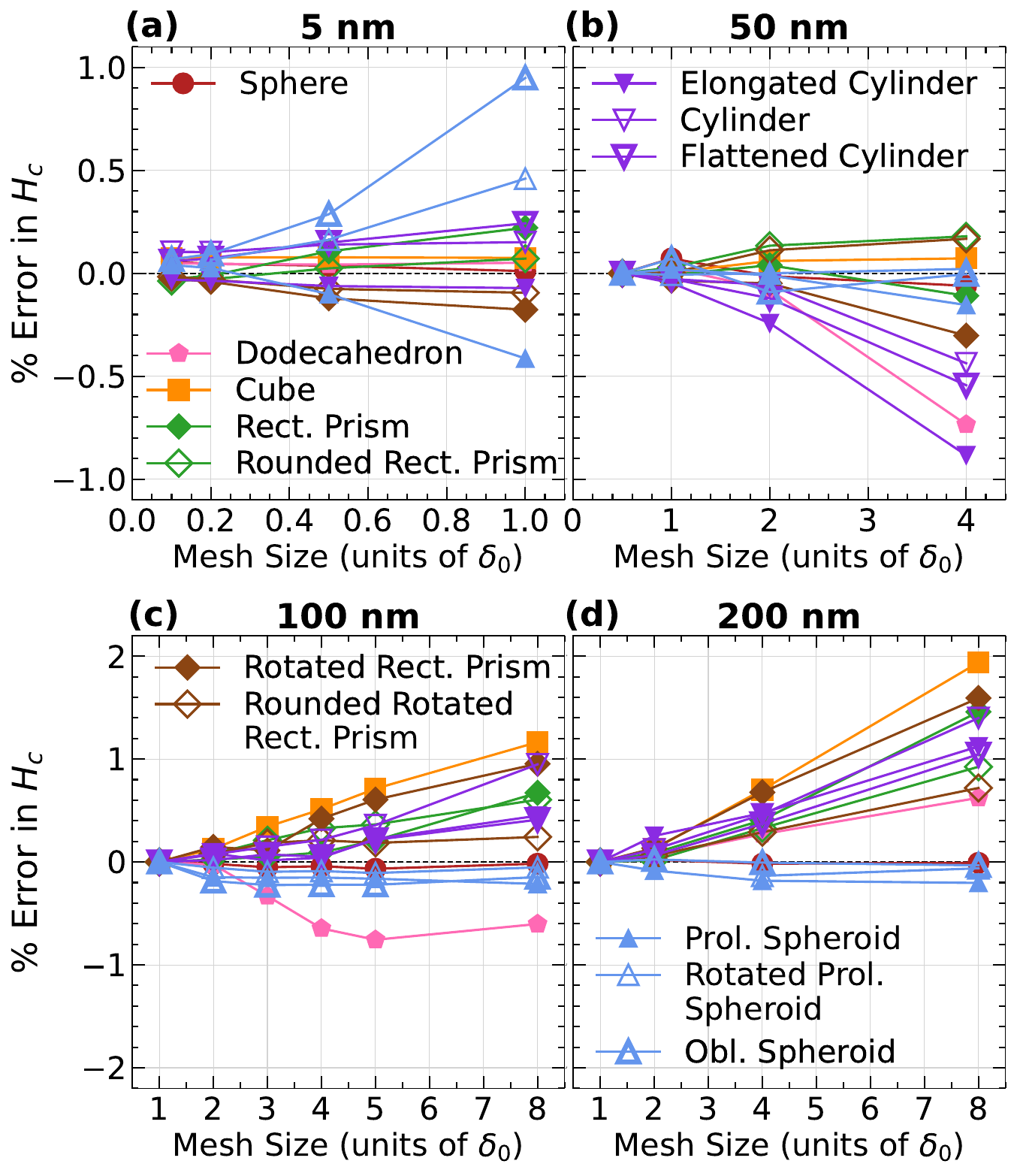}
    \caption{Percent error of the coercive field as a function of mesh size for all (a) 5, (b) 50, (c) 100, and (d) \SI{200}{nm} shapes, where mesh size is in units of $\Bloch=\SI{1.28}{nm}$. Percent error was calculated for (a) as $[H_c-\HSW]/\HSW\cdot100$, for (b) as $[H_c-H_c(0.5\Bloch)]/H_c(0.5\Bloch)\cdot100$, and for (c) and (d) as $[H_c-H_c(\Bloch)]/H_c(\Bloch)\cdot100$. For (d), a graded mesh with $a=1.13$ was used for $\Hc(\Bloch)$.
        }
    \label{supfig:meshsize}
\end{figure}

To decide on the mesh size for this work, we started with the Bloch wall parameter, $\Bloch=\sqrt{\Aex/K_1}=\SI{1.28}{nm}$, as this is the smallest exchange length of those discussed above.
We then explored the effect of mesh size on the coercive field for different particle shapes and sizes.
Figure~\ref{supfig:meshsize} shows the percent error in \Hc{} as a function of mesh size in units of $\Bloch$.
For the \SI{5}{nm} particles in Fig.~\ref{supfig:meshsize}(a), the mesh size is decreased from $\Bloch$. The reference value used to calculate percent error in Fig.~\ref{supfig:meshsize}(a) is the Stoner-Wohlfarth switching field for coherent rotation, \HSW{}, from Table~I in the main text.
For all shapes, Fig.~\ref{supfig:meshsize}(a) shows that \Hc{} experiences practically no change as the mesh size is increased from $0.1\Bloch$ to $0.2\Bloch$. Moreover, \Hc{} for both mesh sizes is within \SI{0.10}{\%} of \HSW{}. As mesh size is increased to $0.5\Bloch$ and \Bloch{}, the maximum percent error magnitude increases to \SI{0.29}{\%} and \SI{0.95}{\%}, respectively. Throughout the article, unless otherwise specified, we used $0.2\Bloch$ as the mesh size for the \SI{5}{nm} particles to obtain \Hc{} as close as possible to \HSW{}.

A closer look at Fig.~\ref{supfig:meshsize}(a) shows that six of the thirteen \SI{5}{nm} shapes (sphere, dodecahedron, cube, rounded rectangular prism, rounded rotated rectangular prism, and elongated cylinder) maintain \Hc{} within \SI{0.10}{\%} of \HSW{} for mesh sizes from $0.1\Bloch$ all the way to $\Bloch$.
The percent error in \Hc{} of three additional shapes (rectangular prism, cylinder, and flattened cylinder) increases slightly with mesh size
to \qtyrange{0.15}{0.24}{\%} at $\Bloch$.
For the rotated rectangular prism, \Hc{} decreases slightly with mesh size
to \SI{-0.18}{\%} at $\Bloch$.
The largest change in \Hc{} with mesh size occurs for the three non-spherical spheroids (prolate spheroid, rotated prolate spheroid, and oblate spheroid).
As the mesh size is increased to \Bloch{}, \Hc{} of the prolate spheroid decreases to \SI{-0.41}{\%} of \HSW{} and \Hc{} of the rotated prolate and oblate spheroids increases to \SI{0.46}{\%} and \SI{0.95}{\%} of \HSW{}, respectively.
However, these errors are still small: \SI{0.95}{\%} of \HSW{} of the oblate spheroid is only \SI{0.065}{T}.
We calculated the demagnetizing factors of the \SI{5}{nm} meshes using \texttt{magnum.pi} and found that they are increasingly underestimated with increasing mesh size.
This produces error in \Kshape{} that maps to \Ha{}, explaining the deviation from \HSW{} in Fig.~\ref{supfig:meshsize}(a). Generally, for shapes with a negative \Kshape{} (rectangular prism, rounded rectangular prism, flattened cylinder, rotated prolate spheroid, oblate spheroid), this results in \Hc{} above \HSW{}; for shapes with a positive \Kshape{} (rotated rectangular prism, rounded rotated rectangular prism, elongated cylinder, and prolate spheroid), this results in \Hc{} below \HSW{}.

Figure~\ref{supfig:meshsize}(b) shows the percent error in \Hc{} for the \SI{50}{nm} shapes as mesh size is increased from $0.5\Bloch$ to $4\Bloch$. The reference value used to calculate percent error is \Hc{} at the smallest plotted mesh size, $0.5\Bloch{}$. For all shapes, when the mesh size is increased from $0.5\Bloch$ to \Bloch{}, the percent error in \Hc{} does not surpass \SI{0.07}{\%}. Meanwhile, this reduces the memory usage to about \SI{25}{\%} and the simulation time by more than a factor of 100. When mesh size is increased to $2\Bloch$ and $4\Bloch$, the maximum \Hc{} percent error magnitudes increase to \SI{0.24}{\%} and \SI{0.88}{\%}, respectively. For these reasons, we used a mesh size of \Bloch{} for all \SI{50}{nm} simulations in the article, unless otherwise specified.

Figures~\ref{supfig:meshsize}(c) and~\ref{supfig:meshsize}(d) show the percent error in \Hc{} for the 100 and \SI{200}{nm} shapes, respectively, as mesh size is increased from \Bloch{} to $8\Bloch$. In both cases, the reference value is \Hc{} at \Bloch{}. \Bloch{} is the mesh size used for all \SI{100}{nm} simulations in the article; mesh sizes below \Bloch{} are not feasible for the \SI{100}{nm} shapes due to impractical computational requirements. For the \SI{200}{nm} shapes, even a mesh size of \Bloch{} is no longer computationally feasible with our resources. For this reason, the reference \Hc{} at \Bloch{} in Fig.~\ref{supfig:meshsize}(d) is calculated using a graded mesh with a mesh size of \Bloch{} at the surface and an expansion factor of $a=1.13$, which is introduced later in this section. 
\Hc{} of the four spheroids, especially the sphere, is minimally affected by increasing mesh size: the percent error magnitude never exceeds \SI{0.22}{\%} for either size.
The non-ellipsoidal shapes of both sizes, excluding the \SI{100}{nm} dodecahedron, share a common trend of \Hc{} increasing nearly monotonically with mesh size.
Even so, across the entire plotted range from \Bloch{} to $8\Bloch$, the percent error reaches a maximum of only \SI{1.2}{\%} for \SI{100}{nm} and \SI{1.9}{\%} for \SI{200}{nm}.
Finally, the \SI{100}{nm} dodecahedron is unique; \Hc{} decreases with increasing mesh size up to $5\Bloch$, but from $5\Bloch$ to $8\Bloch$, \Hc{} slightly increases to \SI{0.60}{\%} below the reference value at \Bloch{}.

        Fischbacher et al. \cite{fischbacher2018micromagnetics} found that increasing the mesh size from 1.3 to \SI{4}{nm} of a \Ndfeb{} cube with a \SI{100}{nm} edge length increases \Hc{} by approximately \SI{0.7}{\%}. These mesh sizes correspond approximately to \Bloch{} and $3\Bloch$. Our \SI{100}{nm} cube has a smaller edge length of about \SI{81}{nm}, and with the same increase in mesh size, we observe a similar increase in \Hc{} of approximately \SI{0.34}{\%}. %

In order to simulate particles larger than \SI{100}{nm} with our available computational resources, we created uniform meshes with mesh sizes larger than \Bloch{} as well as graded meshes.
For the graded mesh, we used a geometric mesh where the mesh size, $h$, increases away from the surface according to a geometric sequence. The sequence is discretely defined in terms of the element index from the surface, $k$, by $h_k=h_0a^k$, where $a$ is the mesh expansion factor \cite{fischbacher2018micromagnetics}.
The equivalent continuous spatial field inputted into the mesh generator is a function of distance from the nearest surface, $d$:
\begin{equation}
h(d)=h_0+d(a-1).\label{eq:gradedmesh}
\end{equation}
At the surface ($d=0$), we set the mesh size of the first element to $h_0=\Bloch$. The second mesh element from the surface, which begins at $d=\Bloch$, has a mesh size of $h=\Bloch+\Bloch(a-1) = a\Bloch$, and the third mesh element from the surface, which begins at $d=\Bloch(a+1)$, has a mesh size of $h=\Bloch+\Bloch(a+1)(a-1) = a^2\Bloch$. Thus, the discrete geometric sequence $h_k=h_0a^k$ is recovered from Eq.~\ref{eq:gradedmesh}.
If we keep $h_0=\Bloch$ but set $a=1$, Eq.~\ref{eq:gradedmesh} creates a uniform mesh with a mesh size of \Bloch{}.

\begin{figure}[t]
    \includegraphics[width=0.48\textwidth]{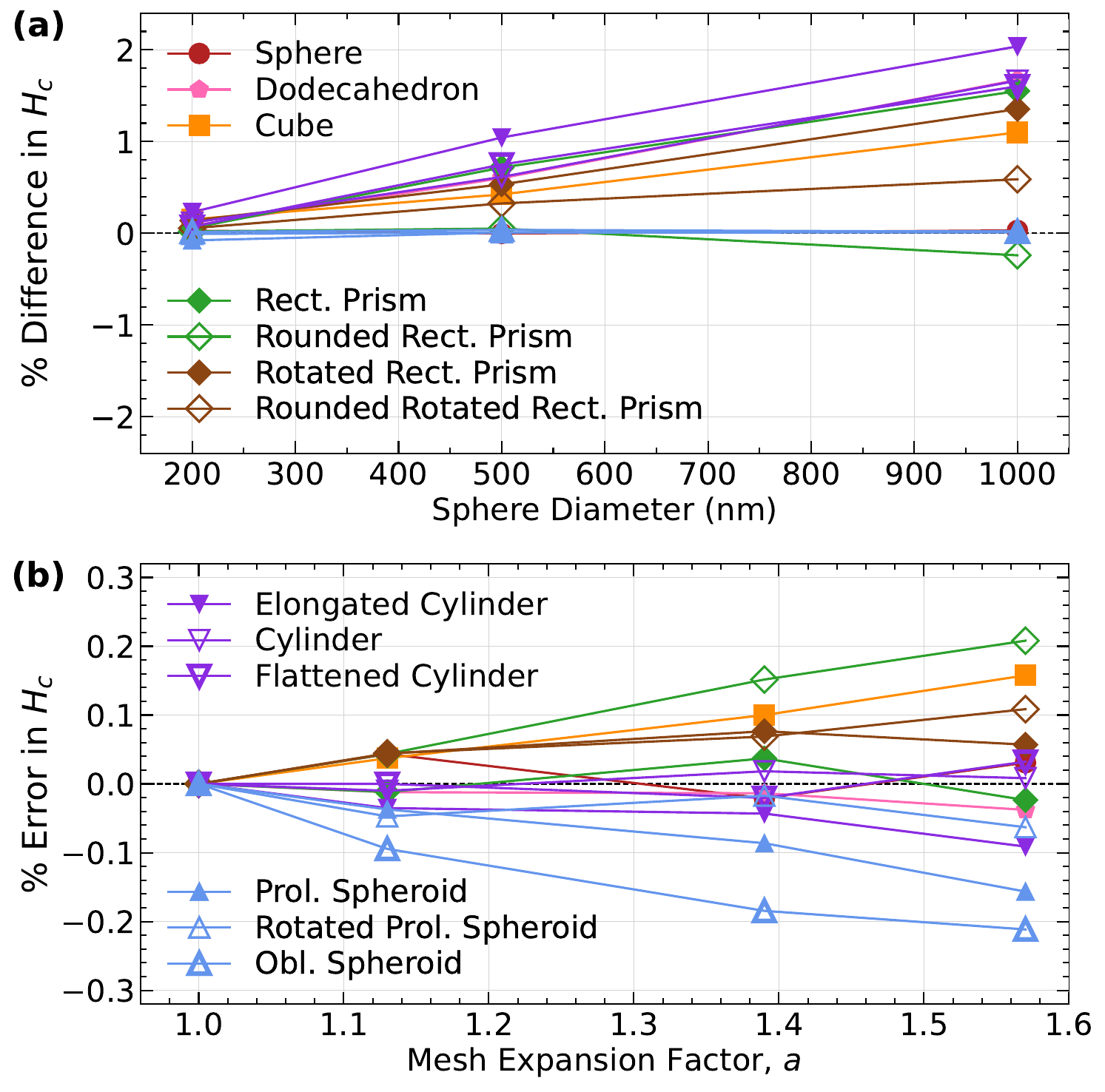}
    \caption{(a) Percent difference of the coercive field for uniform meshes with size $2\Bloch$, $5\Bloch$, and $8\Bloch$ compared to graded meshes with expansion factor $a=1.13$, 1.39, and 1.57 for sizes 200, 500, and \SI{1000}{nm}, respectively. (b) Percent error of the coercive field for the \SI{100}{nm} particles with mesh expansion factors of $a=1$, 1.13, 1.39, and 1.57. Percentages were calculated for (a) as $[H_c(\text{uniform})-H_c(\text{graded})]/\{[H_c(\text{uniform})+H_c(\text{graded})]/2\}\cdot100$ and for (b) as $[H_c-H_c($a=1$)]/H_c($a=1$)\cdot100$.
        }
    \label{supfig:gradedmesh}
\end{figure}

With the graded mesh given by Eq.~\ref{eq:gradedmesh}, the smallest mesh expansion factors, $a$, that we could simulate using our available computational resources for sizes 200, 500, and \SI{1000}{nm} were $a=1.13$, 1.39, and 1.57, respectively. On the other hand, the smallest uniform mesh sizes that we could simulate were $2\Bloch$, $5\Bloch$, and $8\Bloch$ for sizes 200, 500, and \SI{1000}{nm}, respectively.
Figure~\ref{supfig:gradedmesh}(a) shows the percent difference in \Hc{} between the graded and uniform meshes for the aforementioned sizes and mesh properties. %
For the large majority of cases, the uniform mesh has a larger \Hc{} than the graded mesh (positive percent difference in Fig.~\ref{supfig:gradedmesh}(a)), and this difference grows with size: up to \SI{0.23}{\%} at \SI{200}{nm} (uniform mesh with size $2\Bloch$, graded mesh with $a=1.13$) and up to \SI{2.0}{\%} at \SI{1000}{nm} (uniform mesh with size $8\Bloch$, graded mesh with $a=1.57$). Since the uniform mesh size and mesh expansion factor increase with size in our case, the larger percent difference for larger sizes could be caused by increased size, increased uniform mesh size, increased mesh expansion factor, or a combination.

To determine the significance of increasing the mesh expansion factor to $a=1.13$, 1.39, and 1.57, Fig.~\ref{supfig:gradedmesh}(b) shows the percent error in \Hc{} as a function of $a$ for the \SI{100}{nm} size. Note that $a=1$ is a uniform mesh with mesh size \Bloch{}. The percent error compared to the $a=1$ case either increases or decreases with $a$ by no more than \SI{0.21}{\%}.
This can be compared with Fig.~\ref{supfig:meshsize}(c), which includes the percent error in \Hc{} for the \SI{100}{nm} size due to increasing the uniform mesh size from \Bloch{} to $2\Bloch$, $5\Bloch$, and $8\Bloch$. The percent error increases with mesh size for most shapes by up to \SI{1.2}{\%}, does not change significantly for the spheroids, and decreases for larger mesh sizes for the dodecahedron.
From the \SI{100}{nm} results alone, we can conclude that graded meshes with a mesh size of \Bloch{} at the surface and $a$ values of 1.13, 1.39, and 1.57 produce more accurate \Hc{} values than uniform meshes with increased mesh sizes of $2\Bloch$, $5\Bloch$, and $8\Bloch$.
The \SI{100}{nm} results suggest that the increased percent difference in Fig.~\ref{supfig:gradedmesh}(a) with size is mainly caused by increasing the particle size and/or uniform mesh size rather than the mesh expansion factor.
For the 200, 500, and \SI{1000}{nm} sizes, we suggest that the graded meshes give more accurate \Hc{} results than the uniform meshes with increased mesh size. Throughout the article, we report results for both mesh types if there is a significant difference.

For the 40 and \SI{50}{nm} sizes, graded meshes with expansion factors of $a=1.20$ for \SI{40}{nm} and $a=1.40$ for \SI{50}{nm} were used for the energy barrier simulations in Sec.~IV\,G in the main text, and uniform meshes with a size of \Bloch{} were used for all other simulations. For the \SI{40}{nm} particles, the graded mesh produces an \Hc{} value that is between \SI{0.10}{\%} smaller and \SI{0.003}{\%} larger than that produced by the uniform mesh. For \SI{50}{nm}, \Hc{} of the graded mesh is between \SI{0.20}{\%} smaller and \SI{0.03}{\%} larger than that of the uniform mesh. These small differences justify the use of the graded meshes for the energy barrier simulations.

\setcounter{section}{2}
\section{Methodology\label{sec:methods}}                                   %
\subsection{Particle Geometry and Material}             %

Table~\ref{suptab:Kshape} reflects Table~I in the main text, now with $K_2=\SI{0.65}{MJ/m^3}$ included. The demagnetizing factors, \Kshape{}, \Ku{}, and \Ha{} are unchanged, while \HSW{} is recalculated using the $K_2$-dependent Stoner-Wohlfarth switching field from Appendix~C in the main text. For each shape, its corresponding \Ku{} value was used to evaluate the parametric solution at $\alpha=\SI{0.01}{\degree}$. For $K_2\leq \Ku/4$, \HSW{} is unchanged by $K_2$ at $\alpha=\SI{0}{\degree}$, whereas at $\alpha=\SI{0.01}{\degree}$ the ratio $\HSW/\Ha$ depends weakly on \Ku{} and therefore on particle shape.

\begin{table*}\centering
    \ra{1.0}
    \begin{tabular*}{\textwidth}{@{\extracolsep{\fill}} lccccccc }
        \toprule
        Shape Name & Aspect Ratio & $N_\perp$ & $N_z$ & \Kshape{} (MJ/m$^3$) & \Ku{} (MJ/m$^3$) & \mun\Ha{} (T) & \mun\HSW{} (T) \\
        \midrule
        Sphere & & 1/3 & 1/3 & 0 & 4.9 & 7.6491 & 7.6213 \\
        Dodecahedron & & 1/3 & 1/3 & 0 & 4.9 & 7.6491 & 7.6213 \\
        Cube & & 1/3 & 1/3 & 0 & 4.9 & 7.6491 & 7.6213 \\
        Rectangular Prism & $(a,b,c) = (20,8,5)$ & 0.13202 & 0.52774 & -0.40813 & 4.4919 & 7.0120 & 6.9874 \\ %
        Rounded Rect. Prism* & $(a,b,c) = (20,8,5)$ & 0.12993 & 0.52923 & -0.41183 & 4.4882 & 7.0062 & 6.9817 \\ %
        Rotated Rect. Prism & $(a,b,c) = (5,8,20)$ & 0.34024 & 0.13202 & 0.21475 & 5.1147 & 7.9843 & 7.9549 \\ %
        Rounded Rot. Rect. Prism* & $(a,b,c) = (5,8,20)$ & 0.33990 & 0.12990 & 0.21658 & 5.1166 & 7.9872 & 7.9577 \\ %
        Elongated Cylinder & $h/d=3$ & 0.43612 & 0.12777 & 0.31802 & 5.2180 & 8.1455 & 8.1153 \\ %
        Cylinder & $h/d=1$ & 0.34421 & 0.31158 & 0.03366 & 4.9337 & 7.7016 & 7.6736 \\
        Flattened Cylinder & $h/d=1/3$ & 0.21460 & 0.57080 & -0.36737 & 4.5326 & 7.0756 & 7.0507 \\
        Prolate Spheroid & $(a,b,c) = (1,1,3)$ & 0.44565 & 0.10871 & 0.34750 & 5.2475 & 8.1916 & 8.1611 \\
        Rotated Prolate Spheroid & $(a,b,c) = (3,1,1)$ & 0.10871 & 0.44565 & -0.34750 & 4.5525 & 7.1066 & 7.0816 \\
        Oblate Spheroid & $(a,b,c) = (3,3,1)$ & 0.18231 & 0.63539 & -0.46729 & 4.4327 & 6.9196 & 6.8955 \\
        \bottomrule
    \end{tabular*}
    \caption{{\textit{Reflecting Table~I in the main text, now with $K_2=\SI{0.65}{MJ/m^3}$ included.}} $N_\perp$, $N_z$, \Kshape{}, \Ku{}, \Ha{}, and \HSW{} for magnetization reversal from the positive to negative $z$-axis for \Ndfeb{} particles with the shapes in Fig.~1 in the main text. \HSW{} is the $K_2$-dependent Stoner-Wohlfarth switching field at $\alpha=\SI{0.01}{\degree}$ (Appendix~C in the main text).
        Demagnetizing factors were calculated analytically using \texttt{DemagCal} except for shapes marked by *, whose demagnetizing factors were calculated with micromagnetic simulations using \texttt{magnum.pi} (see Appendix~B in the main text).
        In the aspect ratio column, dimensions $(a,b,c)$ are aligned along the coordinate axes $(x,y,z)$, $h$ is height ($\parallel z$), and $d$ is diameter ($\perp z$).
        The magnetocrystalline anisotropy easy axis is the $z$-axis.
        \label{suptab:Kshape}}
\end{table*}

\section{Results and Discussion\label{sec:results}}                        %
\subsection{Coercive Field as a Function of Particle Size and Shape\label{sec:Hc}}  %

Here we report the sensitivity of \Hc{} to the damping parameter \alphaG{} for all studied particles.
For sizes up to \SI{50}{nm}, reducing \alphaG{} from 1 to 0.1 changes \Hc{} by at most \SI{0.09}{\%}. For larger sizes, the maximum change is \SI{0.18}{\%}, occurring for the spheroids; for non-ellipsoidal particles larger than \SI{50}{nm}, it is only \SI{0.012}{\%}.
We also confirmed that, for $\alphaG=0.1$, \Hsw{} is equal to \Hc{} within \SI{0.014}{\%}.
Thus, although lowering the damping parameter affects the details of the reversal mechanism by increasing precessional dynamics, the calculated switching and coercive fields remain effectively unchanged in the quasi-static regime considered here.

\setcounter{subsection}{2}
\subsection{Nucleation Sites and Reversal Modes as a Function of Particle Size and Shape\label{sec:nucsite}}  %

\subsubsection{Transition from Coherent to Incoherent Reversal\label{subsec:transition}}   %

The main text reports that, except for particles reversing by curling or curling-like modes, $\sigma$ remains below \SI{5}{\degree} up to $\overline{\theta}=\SI{25}{\degree}$ for both damping parameters. For $\alphaG=1$, the four spheroids and the dodecahedron are the shapes that, at some sizes with $\Hc>0.999\HSW$, do not satisfy this condition. For $\alphaG=0.1$, the flattened cylinder is added to this group; as discussed in Sec.~IV\,C\,2 of the main text, its small-size incoherent reversal develops into a localized curling mode resembling that of the oblate spheroid. The early nonuniformity of these particles is attributed to the close competition between curling and coherent rotation near the coherent-rotation size, where the curling nucleation field lies close to \HSW{}. Consistent with this, for sizes of \SI{10}{nm} and below for all of the shapes mentioned here, the condition is satisfied: $\sigma$ remains below \SI{5}{\degree} up to $\overline{\theta}=\SI{25}{\degree}$.

This close competition also affects how the coherent-rotation size, \Dcoh{}, is determined from our \Hc{} data. For spheroids, the curling nucleation field (Eq.~12 of the main text) equals \HSW{} at the theoretical coherent-rotation size and decreases continuously below it as particle size increases. Just above this size, \Hc{} therefore lies only slightly below \HSW{}, so \Dcoh{}, which is inferred by comparing \Hc{} to the threshold $0.999\HSW$, depends slightly on this choice.
This does not mean that the separation between \Dcoh{} and the size at which incoherent reversal first occurs that we discuss in the main text is an artifact of the chosen threshold. Incoherent reversal also occurs far below \Dcoh{}. For example, the \SI{10}{nm} rotated prolate spheroid reverses incoherently with $\alphaG=0.1$ ($\sigmax=\SI{64}{\degree}$), whereas its \Dcoh{} lies between 50 and \SI{60}{nm}.

\subsubsection{Descriptions of Reversal Modes\label{subsec:description}}                    %

Here we provide additional snapshots and information on the size-dependent reversal modes of each shape. This section is intended to be read alongside the main text rather than independently. We first identify differences between the uniform and graded meshes for the \qtyrange{100}{1000}{nm} particles if they exist and then describe differences that arise when the Gilbert damping parameter is reduced from $\alphaG=1$ to 0.1.

The \qtyrange{200}{1000}{nm} sizes were not feasible to simulate with a mesh size of $\Bloch=\SI{1.28}{nm}$. We used graded meshes with expansion factors $a=1.13$ for \SI{200}{nm}, 1.39 for \SI{500}{nm}, and 1.57 for \SI{1000}{nm} and uniform meshes with mesh size $2\Bloch$ for \SI{200}{nm}, $5\Bloch$ for \SI{500}{nm}, and $8\Bloch$ for \SI{1000}{nm}. For comparison, we also looked at the reversal of all \SI{100}{nm} particles with a graded mesh. The only difference between the \SI{100}{nm} graded and uniform meshes (mesh size \Bloch{}) is the addition or removal of symmetry-equivalent primary and secondary nucleation sites in some cases, which are mentioned here. %

Because reducing $\alphaG$ to 0.1 decreases the size at which incoherent reversal first arises, $\alphaG=0.1$ influences the transition regime between coherent and incoherent reversal. As mentioned in the main text, the lower damping parameter produces a more dynamic reversal process: magnetic moments can oscillate between reversed and unreversed orientations, and domain walls propagate less smoothly. Even so, in most cases, nucleation initiates at symmetry-equivalent sites for both damping parameters (e.g., a corner for a prism or a pole for a spheroid). In many cases, $\alphaG=0.1$ induces multiple primary (initial) or secondary (subsequent) sites at symmetry-equivalent locations on the particle. These differences are expected and, thus, in the regimes for which the incoherent mode is fully established, they are not pointed out in the descriptions below. If major differences exist, such as the primary site changing to a non-equivalent site, they are mentioned.

\paragraph{Spheroids}

\begin{figure}[bph]
    \includegraphics[width=0.48\textwidth]{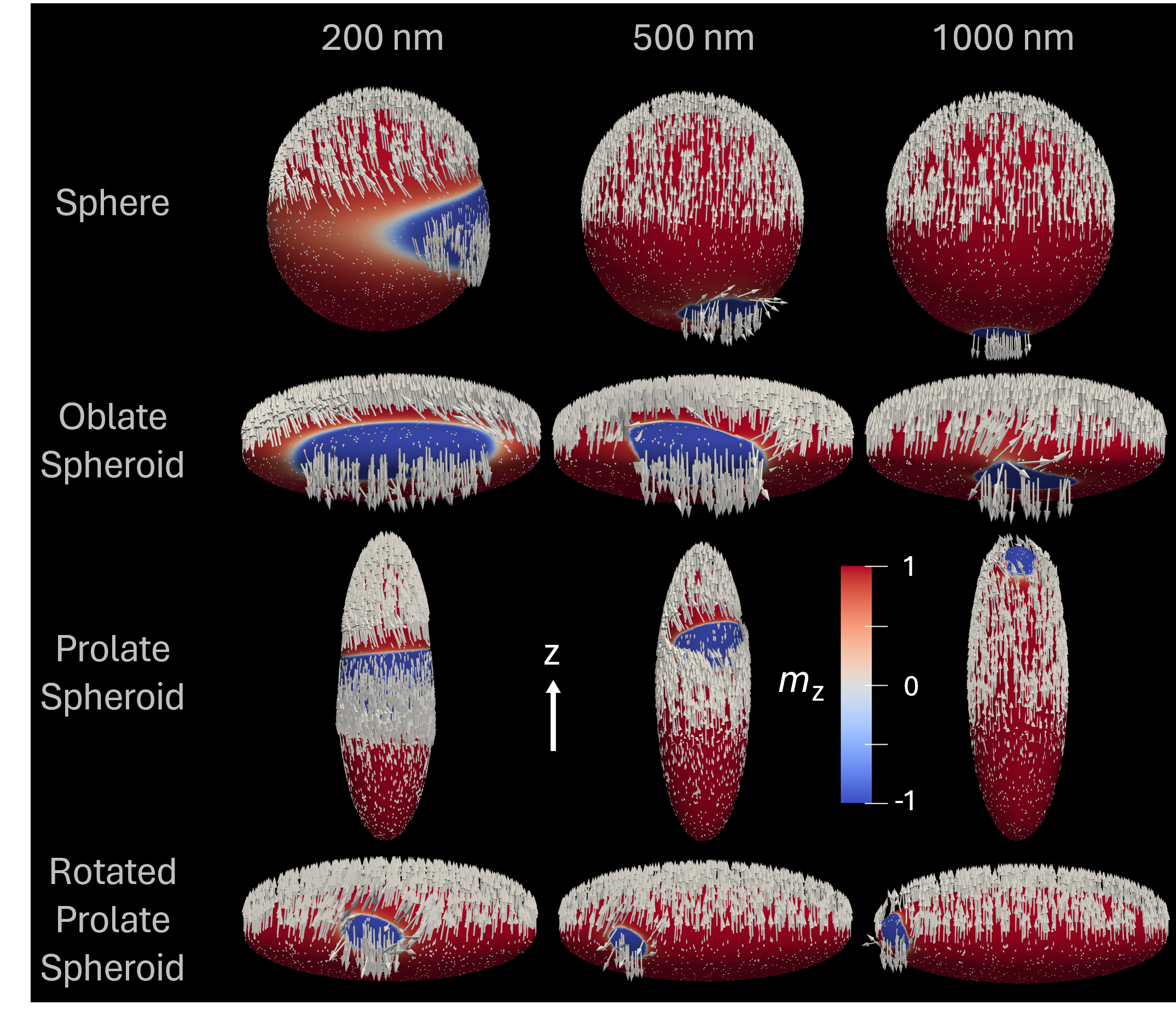}
    \caption{Initial nucleation snapshots of the 200, 500, and \SI{1000}{nm} sizes of the sphere, oblate spheroid, prolate spheroid, and rotated prolate spheroid with uniform meshes, revealing the change in position with size. The $z$-axis is up and the $xy$-plane is perpendicular to the page.
    }
    \label{supfig:spheroid-nuc-sites}
\end{figure}

{\textit{Oblate Spheroid:}} At \SI{200}{nm}, the nucleation begins at the equator, as shown in Fig.~\ref{supfig:spheroid-nuc-sites}, but the remainder of the reversal process depends on the mesh. With the graded mesh, the reversal proceeds as described for the \qtyrange{25}{100}{nm} range, with a central core along the $z$-axis being the last region to reverse. However, for the $2\Bloch$ uniform mesh, reversal concludes on the edge opposite the initial nucleation site, the same as the 19 and \SI{21}{nm} cases.
This appears to be due to a reduction in curling in the unreversed portion of the equator for the uniform mesh.
For \SI{500}{nm} with a $5\Bloch$ uniform mesh, we observe the same reversal process as the \SI{200}{nm} uniform mesh.
With the graded mesh, however, nucleation occurs almost simultaneously at the location shown in Fig.~\ref{supfig:spheroid-nuc-sites} and in the very center of the particle.
For the \SI{1000}{nm} oblate spheroid with an $8\Bloch$ uniform mesh, the nucleation site is shifted just below the equator, as shown in Fig.~\ref{supfig:spheroid-nuc-sites}, and reversal proceeds as described for the 200 and \SI{500}{nm} uniform meshes.
However, with the graded mesh, the nucleation site is shifted even further: approximately halfway between the equator and the central $z$-axis. The domain wall then propagates through the bulk of the particle without reaching the equator, creating a reversed core parallel to the $z$-axis. %

The particles marked in Table~III in the main text as rotating fully incoherently for $\alphaG=0.1$ but not for $\alphaG=1$, sizes 10, 15, and \SI{17}{nm}, begin by rotating coherently up to $\overline{\theta}=\SI{30}{\degree}$, \SI{13}{\degree}, and \SI{10}{\degree}, respectively.
After this, they nucleate at one spot on the equator and the domain wall completes its propagation on the opposite side.
From 19 to \SI{21}{nm}, particles with $\alphaG=0.1$ nucleate at multiple spots on the equator or the entire equator, leaving a core through the $z$-axis as the last to reverse. %
From 25 to \SI{50}{nm}, the equator is first to nucleate and sections in the center of the particle (not a central core all the way through the particle) are last.
Larger sizes, where we used a graded mesh for \SI{200}{nm} and above, reverse similarly to the $\alphaG=1$ case: equator first and central core last up until \SI{500}{nm}, and central core first and equator last at \SI{1000}{nm}.

\begin{figure}[bph]
    \includegraphics[width=0.48\textwidth]{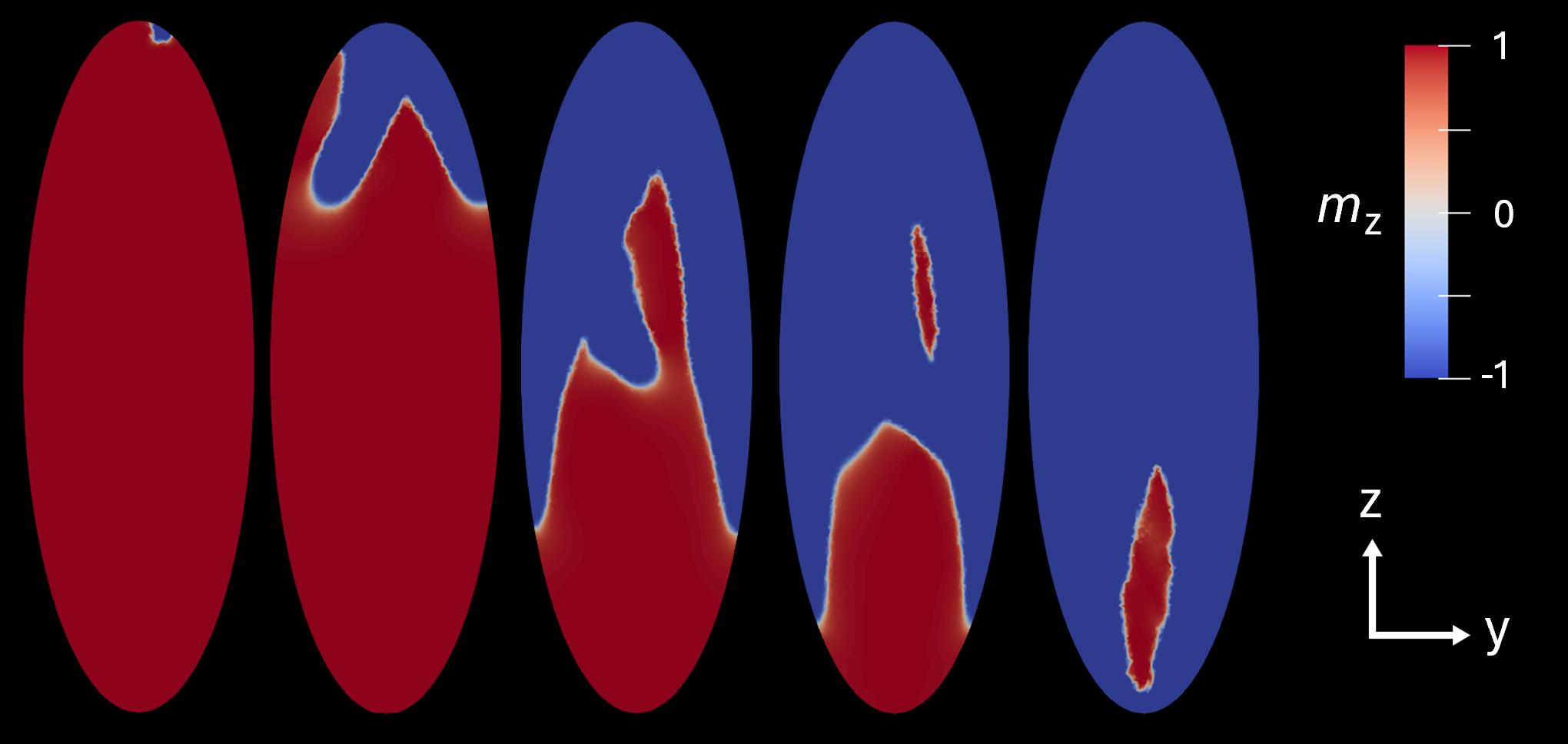}
    \caption{Five selected cross-sections through the central $yz$-plane of the $z$-component of the magnetization of the \SI{1000}{nm} prolate spheroid with a uniform mesh during reversal.
    }
    \label{supfig:prol-spher-1000}
\end{figure}

{\textit{Prolate Spheroid:}} As shown in Fig.~\ref{supfig:spheroid-nuc-sites} for the uniform meshes, the initial nucleation site shifts closer to the top pole as size increases from 200 to 500 to \SI{1000}{nm}. For the \SI{1000}{nm} particle with a graded mesh, the nucleation site still shifts toward the pole with respect to the \SI{500}{nm} case but not as much as for the uniform mesh shown in Fig.~\ref{supfig:spheroid-nuc-sites}.
During reversal in the 200, 500, and \SI{1000}{nm} particles with uniform meshes, a phenomenon called a magnetic ``drop" by Hertel and Kirschner \cite{hertel2004magnetization} appears, which is visible in the last two snapshots in Fig.~\ref{supfig:prol-spher-1000}. A ``drop" forms when the unreversed ``V" shape in the center of the particle pinches off, creating a substantial isolated group of unreversed magnetic moments. However, the particles with graded meshes have lower resolution near the center of the particle, and the ``V" shape is much less pronounced. Even so, a ``drop" is visible for the \SI{200}{nm} particle, though it is not fully isolated. No ``drops" are observed for the 500 and \SI{1000}{nm} particles with graded meshes.

The particles classified under incoherent reversal for $\alphaG=0.1$ but not for $\alphaG=1$, sizes 5 and \SI{10}{nm}, nucleate at one end after rotating coherently up to $\overline{\theta}=\SI{60}{\degree}$ and \SI{20}{\degree}, respectively.
        The transition from nucleation initiating at one end to the midsection occurs at 24 instead of \SI{25}{nm} for $\alphaG=0.1$.
From 30 to \SI{50}{nm}, the nucleation on the surface in the midsection of the particle takes the form of multiple stripes perpendicular to the $z$-axis. Otherwise, there is still a central core, though spotty, and a ``V" shape as the domain walls travel to the poles.
From 75 to \SI{500}{nm}, the only difference from the $\alphaG=1$ case is that the central core is spotty and the ``V" shape sometimes unclear. At \SI{1000}{nm} (graded mesh), the initial nucleation site is very close to one pole, as with the \SI{1000}{nm} uniform mesh when $\alphaG=1$.

{\textit{Rotated Prolate Spheroid:}} For \SI{200}{nm} and above, Fig.~\ref{supfig:spheroid-nuc-sites} shows that, for the case of uniform meshes, the nucleation site shifts toward the end of the particle as size increases. For the graded meshes, the same is true, though the \SI{200}{nm} nucleation site is already slightly shifted from the particle center and the 500 and \SI{1000}{nm} sites are much closer together than in the uniform mesh case. Furthermore, the \SI{200}{nm} and larger graded meshes have just one initial nucleation site while the uniform meshes have multiple. For the \SI{200}{nm} uniform mesh ($2\Bloch$), nucleation initiates simultaneously at two locations: the site shown in Fig.~\ref{supfig:spheroid-nuc-sites} and a mirrored spot on the side of the particle that is not visible.
The \SI{500}{nm} uniform mesh ($5\Bloch$) produces four nearly-simultaneous nucleation sites:
the nucleation site in Fig.~\ref{supfig:spheroid-nuc-sites} becomes mirrored across both the major and minor axes of the spheroid.
Like the \SI{200}{nm} case, the \SI{1000}{nm} uniform mesh ($8\Bloch$) has a second nucleation site mirrored across the major axis.

For $\alphaG=0.1$, the \SI{5}{nm} particle rotates coherently up to $\overline{\theta}=\SI{80}{\degree}$ and then the bulk magnetization nucleates by curling. The particles marked in Table~III in the main text as reversing fully incoherently for $\alphaG=0.1$ but not for $\alphaG=1$, sizes 10, 20, and \SI{45}{nm}, rotate coherently up to $\overline{\theta}=\SI{40}{\degree}$, \SI{30}{\degree}, and \SI{25}{\degree}, respectively.
After this, nucleation initiates at one or more spots on the sides of the particle.

{\textit{Sphere:}} As shown in Fig.~\ref{supfig:spheroid-nuc-sites} for the uniform meshes, at \SI{500}{nm}, nucleation initiates at a point on the surface below the equator, and at \SI{1000}{nm}, it initiates very close to the bottom pole. For both sizes, a portion of the equator is the last section to reverse. For the \SI{500}{nm} size, the initial nucleation site of the graded mesh is closer to the equator than that of the uniform mesh (Fig.~\ref{supfig:spheroid-nuc-sites}), though it still lies between the 200 and \SI{1000}{nm} locations.

The sizes classified in Table~III in the main text with fully incoherent reversal for $\alphaG=0.1$ but coherent rotation for $\alphaG=1$, 10 and \SI{19}{nm}, rotate coherently up to $\overline{\theta}=\SI{60}{\degree}$ and \SI{10}{\degree}, respectively. The \SI{10}{nm} sphere finishes the reversal process with its whole magnetization curling.
The \SI{19}{nm} sphere nucleates at one spot on the equator, then a second spot (see Fig.~6 in the main text), and the domain wall completes its propagation at another spot on the equator.
        The \qtyrange{20}{25}{nm} spheres nucleate at multiple spots on the equator, and a central core is last to reverse for 20 and \SI{25}{nm} while a spot on the equator is last to reverse for \SI{21}{nm}. %
For 30 and \SI{40}{nm}, the initial nucleation on the surface near the equator has a stripe pattern, with stripes perpendicular to the $z$-axis, but continues the same as the $\alphaG=1$ case.
From 50 to \SI{100}{nm}, the central core is quite spotty; for \SI{200}{nm}, it is much more solid, like the $\alphaG=1$ case. The 500 and \SI{1000}{nm} reversal processes are similar to the $\alphaG=1$ case for graded meshes.

\paragraph{Dodecahedron}

For the \SI{1000}{nm} particle with a uniform mesh, nucleation occurs at a vertex, whereas with the graded mesh, the nucleation site is on an edge.

With $\alphaG=0.1$, the magnetization of the \SI{10}{nm} dodecahedron rotates quasi-coherently up to $\overline{\theta}\approx\SI{50}{\degree}$ before a large portion of the particle nucleates. From 15 to \SI{21}{nm}, nucleation initiates at one or more vertices around the perimeter and secondary vertices may also nucleate during reversal, similar to the \SI{19}{nm} sphere with $\alphaG=0.1$ shown in Fig.~6 in the main text. In this range, the domain wall propagation is difficult to classify as moving from one side to the opposite side of the particle or leaving a central core as last to reverse.
Starting at \SI{25}{nm}, reversal is generally the same as the $\alphaG=1$ case.

\paragraph{Prisms and Cylinders}

{\textit{Cube:}} With $\alphaG=0.1$, incoherent reversal begins at \SI{7}{nm} instead of \SI{9}{nm}. At \SI{7}{nm}, the magnetization rotates quasi-coherently up to $\overline{\theta}\approx\SI{40}{\degree}$. %
Starting at \SI{9}{nm}, reversal generally proceeds as described for $\alphaG=1$.

{\textit{Rectangular Prism:}} For the \SI{100}{nm} particle with a uniform mesh, nucleation initiates at the middle of a long transverse edge. For the graded mesh, nucleation occurs simultaneously on two long transverse edges, both touching the same $xy$-face.

With $\alphaG=0.1$, the \SI{5}{nm} particle rotates coherently up to $\overline{\theta}\approx\SI{50}{\degree}$ and the reversal is similar to the 7 and \SI{10}{nm} sizes with $\alphaG=1$. At \SI{7}{nm}, reversal initiates on one end rather than a central region.
From 40 to \SI{500}{nm}, the primary nucleation site for $\alphaG=0.1$ remains the same as for $\alphaG=1$, yet secondary nucleation sites occur on long transverse edges between the corner and midpoint of the edge. At \SI{1000}{nm}, the primary nucleation sites are shifted slightly toward the corner from the midpoint of a long transverse edge.

{\textit{Rounded Rectangular Prism:}} The \SI{5}{nm} particle with $\alphaG=0.1$ rotates coherently up to $\overline{\theta}\approx\SI{45}{\degree}$ and then nucleates on one end.
From 75 to \SI{200}{nm}, the primary nucleation site near the corner is unchanged from the $\alphaG=1$ case, but secondary nucleation sites occur at spots along both transverse edges.

{\textit{Rotated Rectangular Prism:}} For the \SI{1000}{nm} particle with a uniform mesh, nucleation initiates at a corner. However, for the graded mesh, the nucleation site is slightly shifted from the corner toward a short transverse edge (an $x$ edge).

For $\alphaG=0.1$, the 5 and \SI{6}{nm} particles rotate quasi-coherently up to $\overline{\theta}\approx\SI{40}{\degree}$ and \SI{30}{\degree}, respectively, and then nucleate at one end. The \SI{7}{nm} particle nucleates at one end rather than in a central region.

{\textit{Rounded Rotated Rectangular Prism:}} For $\alphaG=0.1$, reversal of the 5 and \SI{6}{nm} particles begins with coherent rotation up to $\overline{\theta}\approx\SI{30}{\degree}$ and \SI{20}{\degree}, respectively, followed by nucleation on one end. At \SI{7}{nm}, nucleation initiates on one end rather than in a central region.

{\textit{Elongated Cylinder:}} With $\alphaG=0.1$, for 5, 6, and \SI{7}{nm}, rotation is coherent up to $\overline{\theta}\approx\SI{25}{\degree}$, \SI{15}{\degree}, and \SI{10}{\degree}, respectively, and then nucleation occurs at one end. Nucleation also occurs at one end for the \SI{10}{nm} particle rather than at both ends, as in the $\alphaG=1$ case.

{\textit{Cylinder:}} With $\alphaG=0.1$, the 7, 10, and \SI{11}{nm} particles rotate quasi-coherently up to $\overline{\theta}\approx\SI{60}{\degree}$, \SI{30}{\degree}, and \SI{25}{\degree}, respectively. For 7 and \SI{10}{nm}, they nucleate on one rim, while for \SI{11}{nm}, nucleation initiates at a spot on both rims simultaneously. At 12 and \SI{15}{nm}, only one spot on one rim nucleates initially.

 {\textit{Flattened Cylinder:}} When $\alphaG=0.1$, the \SI{10}{nm} particle rotates quasi-coherently up to $\overline{\theta}\approx\SI{30}{\degree}$, followed by nucleation of a large region through the particle extending from the center to a region on the rim. From 13 to \SI{15}{nm}, reversal is nearly identical to the \SI{20}{nm} size with $\alphaG=1$: nucleation initiates at a spot on one rim and the domain wall propagates to the opposite side of the particle. At \qtyrange{20}{30}{nm}, the reversal process for $\alphaG=0.1$ is similar to the process for the \qtyrange{25}{30}{nm} particles with $\alphaG=1$: multiple spots around one or both rims nucleate and a central core is last to reverse. From 40 to \SI{200}{nm}, the bulk magnetization no longer curls, as with $\alphaG=1$, yet simultaneous nucleation of multiple spots on the rims induced by the lower damping parameter causes a central core to be last or nearly last to reverse.

\subsection{Transverse Demagnetizing Field\label{sec:Hdperp}}                       %

\subsubsection{Corner-to-Edge Shift in Nucleation Site\label{subsec:nucsiteshift}}           %

\begin{figure}[tbph]
    \includegraphics[width=0.48\textwidth]{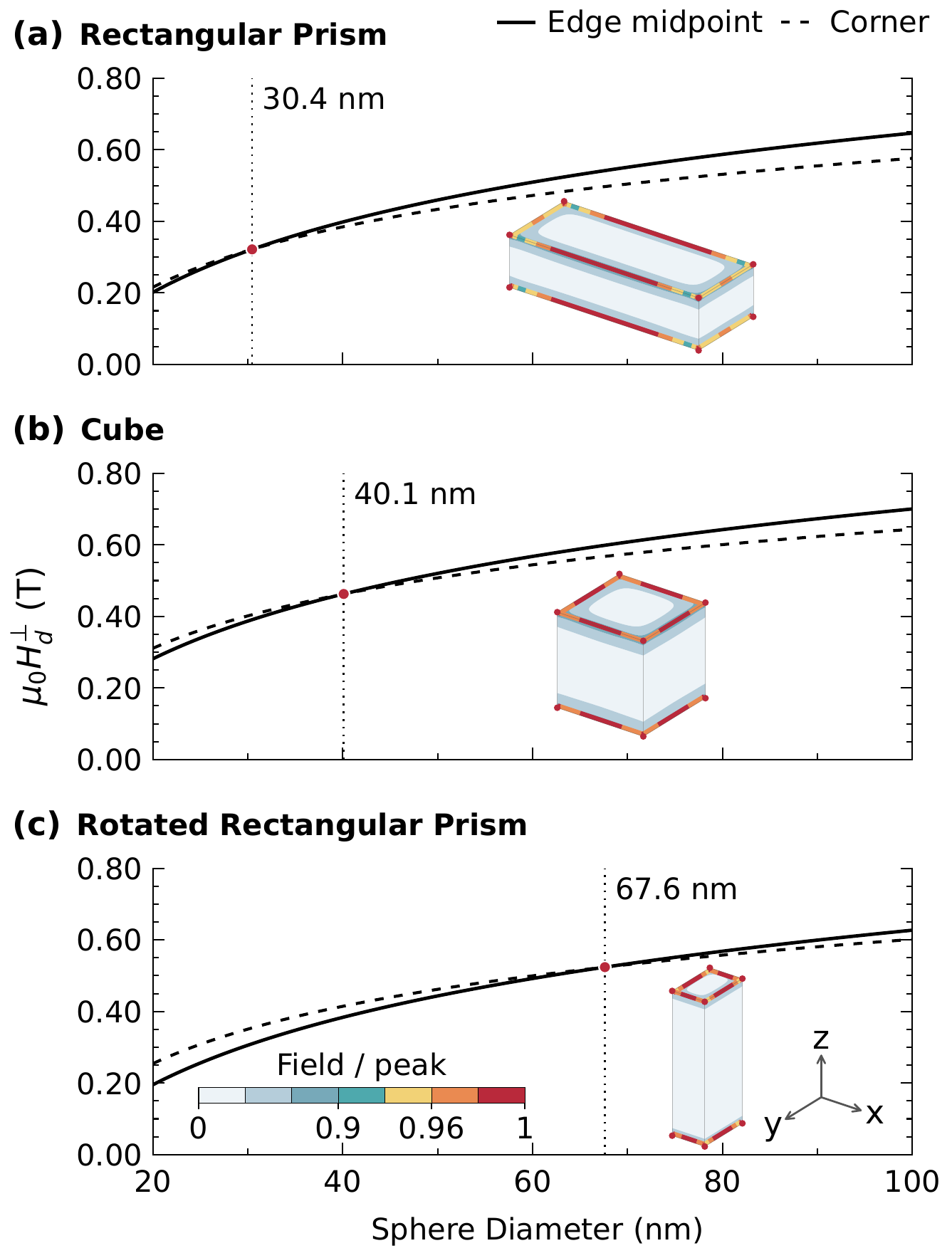}
    \caption{
The solid and dashed black curves show the analytical local transverse demagnetizing field, \Hdperp{}, near the midpoint of the longest edge perpendicular to the $z$-axis and near a corner, respectively, for the (a) rectangular prism ($(20,8,5)$), (b) cube, and (c) rotated rectangular prism ($(5,8,20)$) uniformly magnetized along the $+z$-axis. The evaluation locations lie on a smaller, concentric rectangular prism whose edges are displaced diagonally inward by \SI{2.79}{nm} from the corresponding particle edges and whose corners are a diagonal distance of \SI{3.42}{nm} from the particle corners. The vertical dotted lines indicate the sizes at which \Hdperp{} at the edge midpoint and corner are equal: \SI{30.4}{nm}, \SI{40.1}{nm}, and \SI{67.6}{nm}, respectively. Insets show the analytical \Hdperp{} distribution on the surface of each shape normalized by its peak value.
     \label{supfig:HdperpCrossover}
}
\end{figure}

To further examine the competition between corner and edge nucleation discussed in Sec.~IV\,D\,1 in the main text, we used the analytical demagnetizing field of a rectangular prism uniformly magnetized along the $+z$-axis. As in Fig.~11 in the main text, \Hdperp{} was evaluated on a smaller, concentric rectangular prism whose edges are displaced diagonally inward by \SI{2.79}{nm} from the corresponding particle edges, resulting in its corners being a diagonal distance of \SI{3.42}{nm} from the particle corners. We compared \Hdperp{} near a corner with \Hdperp{} at the midpoint of the longest edge perpendicular to the $z$-axis.

Figure~\ref{supfig:HdperpCrossover} shows these values as a function of particle size (the diameter of a sphere with equivalent volume) for the rectangular prism ($(a,b,c)=(20,8,5)$), cube, and rotated rectangular prism ($(a,b,c)=(5,8,20)$). For each aspect ratio, there is a crossover size above which \Hdperp{} is larger at the edge midpoint than near the corner. The crossover increases from \SI{30.4}{nm} for the rectangular prism, to \SI{40.1}{nm} for the cube, to \SI{67.6}{nm} for the rotated rectangular prism. %

These crossover sizes do not quantitatively predict the simulated transitions. The rectangular prism changes from corner to edge nucleation between 75 and \SI{100}{nm}, the cube between 500 and \SI{700}{nm}, and the rotated rectangular prism continues to nucleate at a corner up to \SI{1000}{nm}. The crossover sizes do, however, reproduce the ordering of the transition sizes observed in the micromagnetic simulations as elongation along the $z$-axis increases. Therefore, the location with the larger \Hdperp{} at this fixed evaluation distance is not, by itself, sufficient to determine the nucleation site.

To include the total effective field and the local Stoner-Wohlfarth switching criterion, we also applied a simplified single-particle implementation of the embedded Stoner-Wohlfarth model described in Sec.~II\,C of the main text.
The analytical demagnetizing field of a uniformly magnetized prism was evaluated over the entire surface of the inset prism described above, rather than only at the corners and edge midpoints. We used the simplified exchange field used by Kovacs et al. \cite{kovacs2023physics}, defined as $\vec{M}/l^2$, where $\vec{M}$ is the magnetization vector in units of \SI{}{A/m} and $l$ is a dimensionless phenomenological parameter. We constrained $\vec{M}$ to $M_s$ in the $+z$ direction and used the optimized $l=1.24$ from Kovacs et al. %
As the reverse external field was increased, the total effective field was evaluated at each location, and the first location at which its magnitude exceeded the Stoner-Wohlfarth switching field corresponding to its local field angle was identified as the predicted nucleation site.

\begin{figure*}[t]
    \includegraphics[width=\textwidth]{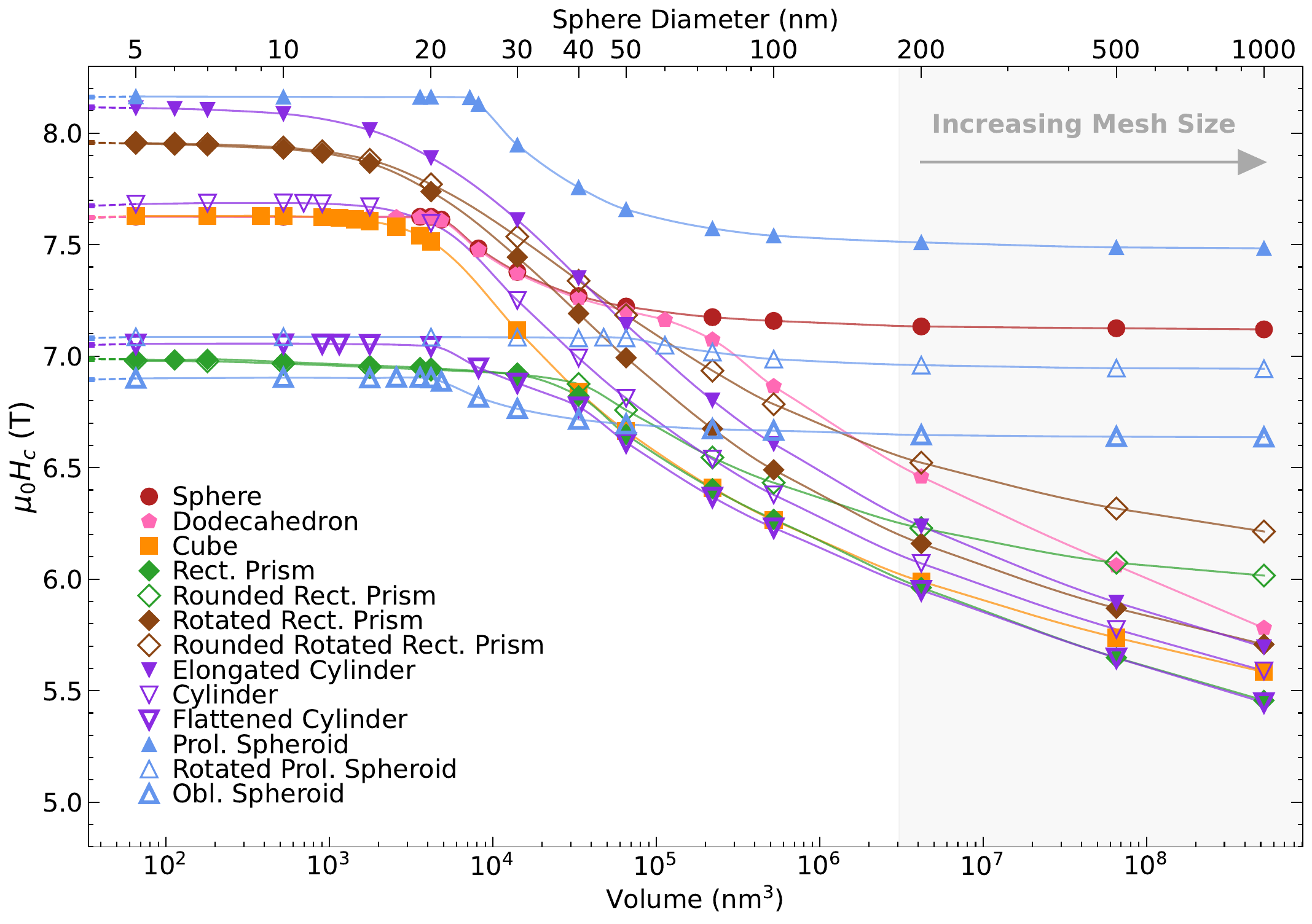}
    \caption{{\textit{Reflecting Fig.~3 in the main text, now with $K_2=\SI{0.65}{MJ/m^3}$ included.}} Simulated coercive field of single \Ndfeb{} particles with $K_2=\SI{0.65}{MJ/m^3}$ as a function of volume (bottom axis) and sphere-equivalent diameter (top axis), both on logarithmic scales, for each shape in Fig.~1 in the main text.
        Dashed lines extend from the leftmost data point of each shape to the Stoner-Wohlfarth switching field, $\mun\HSW$ (Table~\ref{suptab:Kshape}), on the $y$-axis.
        Solid curves connecting data points are guides for the eye.
        Sizes of 200, 500, and \SI{1000}{nm} (shaded region) use graded meshes with expansion factors $a=1.13$, 1.39, and 1.57, respectively.
    }
    \label{supfig:HcVSsize}
\end{figure*}

For the three rectangular-prism aspect ratios from 50 to \SI{1000}{nm}, the model underestimates the simulated \Hc{} by \qtyrange{1.5}{5.4}{\%}, with an average difference of \SI{3.0}{\%}. It also consistently identifies either a corner or the midpoint of a longer edge perpendicular to the $z$-axis as the most susceptible nucleation site in the \qtyrange{20}{1000}{nm} range. However, it does not quantitatively reproduce the simulated corner-to-edge transition sizes. For the rectangular prism, the model selects the midpoint of an $x$ edge throughout the investigated size range, while for the cube it selects the midpoint of an $x$ or $y$ edge throughout. For the rotated rectangular prism, it selects a corner at 20 and \SI{30}{nm} and the midpoint of a $y$ edge from \SI{40}{nm} onward. It also does not reproduce the smaller edge-to-corner transition observed for the rectangular prism.

Thus, both the analytical \Hdperp{} calculation and the embedded Stoner-Wohlfarth model identify the geometric sites susceptible to nucleation. The analytical calculation reproduces the ordering of the three aspect ratios, while neither quantitatively predicts the particle sizes at which the nucleation site changes. This discrepancy may arise from the simplified demagnetizing and exchange fields used in the model and from magnetization nonuniformities that develop before reversal \cite{exl2019magnetic}.

\setcounter{subsection}{5}

\subsection{Effect of Second Magnetocrystalline Anisotropy Constant $K_2$\label{sec:K2}}  %

\subsubsection{Coercive Field}

Figure~\ref{supfig:HcVSsize} presents the full size dependence of \Hc{} for all thirteen particle shapes with $K_2=\SI{0.65}{MJ/m^3}$, complementing the $K_2=0$ results shown in Fig.~3 of the main text.

\subsubsection{Nucleation Sites and Reversal Modes}

\begin{table*}[t]
    \centering
    \small
    \renewcommand{\arraystretch}{1}
    \setlength{\tabcolsep}{2.5pt}
    \newcommand{\sym}[1]{\rlap{~${#1}$}}
    \newcommand{\weakrow}[4]{#1 & \textit{#2} & \textit{#3} & \textit{#4}}
    \begin{tabular*}{\textwidth}{@{} p{0.322\textwidth} @{\hspace{0.02\textwidth}} p{0.322\textwidth} @{\hspace{0.02\textwidth}} p{0.322\textwidth} @{}}
        \toprule
        \begin{tabular}[t]{@{}l @{\hspace{0pt}} r @{\hspace{5pt}} r @{\hspace{5pt}} r@{}}
            Shape       & \multicolumn{1}{c}{Size} & \multicolumn{1}{c}{$\sigma_\text{max}$ (\SI{}{\degree})} & \multicolumn{1}{c}{$\sigma_\text{max}$ (\SI{}{\degree})} \\
                        & \multicolumn{1}{c}{(nm)} & \multicolumn{1}{c}{$\alphaG=1$}                          & \multicolumn{1}{c}{$\alphaG=0.1$}                        \\ \midrule
            Sphere
                        &  5  & 0.001              & 0.001              \\
                        & 10  & 0.008               & 66                \\  
                        & 19  & 0.18                 & 72    \\
                        & 20  & 13\sym{\dagger}   & 66    \\  
                        & 21  & 72\sym{\dagger}   & 67    \\  
\weakrow{}{25}{59\sym{\dagger}}{68} \\ 

            \cmidrule(lr){1-4}
            Dodeca-
                        &  5  & 0.15               & 0.29               \\
            hedron      & 10  & 1.3\sym{*}         & 60                 \\
                        & 15  & 4.5\sym{*/\dagger}   & 63                 \\ 
                        & 17  & 16\sym{\dagger}    & 66                 \\ %
                        & 19  & 36\sym{\dagger}    & 66                 \\ %
\weakrow{}{25}{67\sym{\dagger}}{71} \\

            \cmidrule(lr){1-4}
            Cube
                        &  5  & 0.57               & 2.2                \\
                        &  7  & 1.2\sym{*}         & 19                \\
                        &  9  & 7.5\sym{\dagger}   & 45                 \\ %
                        & 10  & 9.0\sym{\dagger}    & 58                 \\ %
                        & 12  & 19\sym{\dagger}    & 60                 \\ %
\weakrow{}{17}{64\sym{\dagger}}{67} \\ 

            \cmidrule(lr){1-4}
            Rectangular  &  5  & 1.3\sym{*}                & 38                \\
            Prism           &  7  & 11\sym{\dagger}        & 69                 \\
\weakrow{}{10}{41\sym{\dagger}}{66} \\ 
\weakrow{}{15}{62\sym{\dagger}}{73} \\   
\weakrow{}{20}{77\sym{\dagger}}{77} \\ 

        \end{tabular} &
        \begin{tabular}[t]{@{}l @{\hspace{0pt}} r @{\hspace{5pt}} r @{\hspace{5pt}} r@{}}
            Shape       & \multicolumn{1}{c}{Size} & \multicolumn{1}{c}{$\sigma_\text{max}$ (\SI{}{\degree})}  &  \multicolumn{1}{c}{$\sigma_\text{max}$ (\SI{}{\degree})}  \\
                        & \multicolumn{1}{c}{(nm)} &  \multicolumn{1}{c}{$\alphaG=1$}  &  \multicolumn{1}{c}{$\alphaG=0.1$}  \\ \midrule

            Rounded      &  5  & 1.8\sym{*}                & 59                 \\
            Rectangular       &  7  & 12\sym{\dagger}        & 56                 \\
\weakrow{Prism}{10}{41\sym{\dagger}}{66} \\   %
\weakrow{}{15}{60\sym{\dagger}}{74} \\    
\weakrow{}{20}{77\sym{\dagger}}{78} \\ 

            \cmidrule(lr){1-4}

            Rotated  &  5  & 1.7\sym{*}        & 50                 \\
            Rectangular       &  6  & 3.2\sym{*/\dagger}        & 51                 \\
\weakrow{Prism}{7}{17\sym{\dagger}}{56} \\  %
\weakrow{}{10}{45\sym{\dagger}}{60} \\ %
\weakrow{}{15}{77\sym{\dagger}}{67} \\ 

            \cmidrule(lr){1-4}
            Rounded      &  5  & 1.8\sym{*}                & 45                 \\
            Rotated  &  6  & 3.4\sym{*/\dagger}        & 52                 \\
            Rectangular  &  7  & 16\sym{*/\dagger}        & 54                 \\ %
\weakrow{Prism}{10}{40\sym{\dagger}}{67} \\ %
\weakrow{}{15}{78\sym{\dagger}}{73} \\ 

            \cmidrule(lr){1-4}
            Elongated      &  5  & 2.4\sym{*}                & 47                \\
            Cylinder    &  6  & 3.7\sym{*/\dagger}        & 59                  \\  
\weakrow{}{7}{22\sym{*/\dagger}}{54} \\ %
\weakrow{}{10}{49\sym{\dagger}}{77} \\ %
\weakrow{}{15}{81\sym{\dagger}}{79} \\ 

            \cmidrule(lr){1-4}
            Cylinder
                        &  5  & 0.56               & 2.0                \\
                        &  7  & 1.2\sym{*}         & 7.6               \\   
                        & 10  & 3.0\sym{*/\dagger} & 62                 \\
                        & 11  & 5.4\sym{*/\dagger}   & 59                 \\   
                        & 12  & 22\sym{\dagger}    & 55                 \\
                        & 15  & 54\sym{\dagger}    & 65                 \\ %
\weakrow{}{20}{74\sym{\dagger}}{66} \\

        \end{tabular} &
        \begin{tabular}[t]{@{}l @{\hspace{0pt}} r @{\hspace{5pt}} r @{\hspace{5pt}} r@{}}
            Shape       & \multicolumn{1}{c}{Size} & \multicolumn{1}{c}{$\sigma_\text{max}$ (\SI{}{\degree})}  &  \multicolumn{1}{c}{$\sigma_\text{max}$ (\SI{}{\degree})}  \\
                        & \multicolumn{1}{c}{(nm)} &  \multicolumn{1}{c}{$\alphaG=1$}  &  \multicolumn{1}{c}{$\alphaG=0.1$}  \\ \midrule

            Flattened       &  5  & 0.43               & 1.7                \\
            Cylinder    & 10  & 3.8\sym{*/\dagger}         & 67                 \\
                        & 13  & 26\sym{\dagger}    & 74                 \\ %
                        & 15  & 41\sym{\dagger}    & 75                 \\ %
                        & 20  & 73\sym{\dagger}    & 64                 \\
\weakrow{}{25}{59\sym{\dagger}}{65} \\ %

            \cmidrule(lr){1-4}

            Prolate
                        &  5  & 0.006              & 13                \\     %
            Spheroid      & 10  & 0.23               & 55                 \\
                        & 19  & 62\sym{\dagger}    & 79                 \\  
                        & 24  & 73\sym{\dagger}    & 71                 \\   
\weakrow{}{25}{72\sym{\dagger}}{71} \\ 

            \cmidrule(lr){1-4}
            Rotated
                             &  5  & 0.002              & 38               \\         
            Prolate       & 10  & 0.020              & 65                 \\
            Spheroid    & 20  & 0.25        & 63                 \\
                        & 45  & 4.2\sym{*/\dagger}   & 73                 \\    
                        & 50  & 80\sym{\dagger}    & 75                 \\
\weakrow{}{60}{80\sym{\dagger}}{73} \\
            \cmidrule(lr){1-4}
            Oblate
                        &  5  & 0.006              & 0.28               \\
            Spheroid      & 10  & 0.10               & 59                 \\
                     & 15  & 0.80               & 71                 \\
                        & 17  & 1.5\sym{*/\dagger}   & 72                \\    %
                        & 19  & 70\sym{\dagger}    & 73                 \\    
                        & 21  & 74\sym{\dagger}    & 70                 \\
\weakrow{}{25}{65\sym{\dagger}}{73} \\

        \end{tabular} \\
        \bottomrule
    \end{tabular*}
    \caption{{\textit{Reflecting Table~III in the main text, now with $K_2=\SI{0.65}{MJ/m^3}$ included.}} For selected particles with \Hc{} above $0.98\HSW$, the maximum standard deviation of the angles between local magnetic moments and the $+z$-axis, \sigmax{}, is recorded for damping parameters $\alphaG=1$ and 0.1. \sigmax{} is evaluated from the beginning of reversal through whichever occurs later: $\overline{\theta}=\SI{90}{\degree}$ or $\overline{m_z}=0$.
          For this range, particles are marked by no symbol for coherent rotation ($\sigmax < \SI{1}{\degree}$), $*$ for quasi-coherent rotation ($\sigmax \geq \SI{1}{\degree}$ but reversal appears coherent to the eye), $\dagger$ for incoherent reversal, and $*/\dagger$ for difficult to classify as quasi-coherent or incoherent.
The entries in italics represent particles with \Hc{} below $0.999\HSW$.
    }
    \label{suptab:coh-check}
\end{table*}

Table~\ref{suptab:coh-check} reflects Table~III in the main text, here with $K_2=\SI{0.65}{MJ/m^3}$ included.
The entries in italics represent particles with $\Hc<0.999\HSW$.
At the external field tilt of \SI{0.01}{\degree} used in the simulations, $\HSW/\Ha=0.99533$ for $K_2=0$, while for $K_2=\SI{0.65}{MJ/m^3}$ it ranges from 0.99628 to 0.99652 across the particle shapes because of their different \Ku{} values.
The particles that have $\Hc<0.999\HSW$ when $K_2=0$ but have $\Hc>0.999\HSW$ when $K_2$ is included are the \SI{15}{nm} cylinder, the \SI{20}{nm} flattened cylinder, the \SI{12}{nm} cube, the \SI{12}{nm} cylinder, and the \SI{7}{nm} rounded rotated rectangular prism. The corresponding increases in $\Hc/\HSW$ are \SI{0.574}{\%}, \SI{0.314}{\%}, \SI{0.272}{\%}, \SI{0.252}{\%}, and \SI{0.011}{\%} (negligible), respectively.
Taken over each shape as a whole, these small changes shift the smallest size satisfying $\Hc<0.999\HSW$ only for the cube, cylinder, flattened cylinder, and rounded rotated rectangular prism; however, the change for the \SI{7}{nm} rounded rotated rectangular prism is negligible and reflects the proximity of that particle to the operational $0.999\HSW$ threshold.

Overall, the trends in \sigmax{} are very similar with and without $K_2$. The symbols classifying the reversal mode are included only for the $\alphaG=1$ case. Only three minor classification differences occur relative to $K_2=0$: the \SI{7}{nm} rectangular prism and rounded rectangular prism change from $*/\dagger$ to $\dagger$, and the \SI{11}{nm} cylinder changes from $\dagger$ to $*/\dagger$. Since $*/\dagger$ denotes particles that are difficult to classify as reversing quasi-coherently ($*$) or incoherently ($\dagger$), these borderline changes do not affect our conclusions.

The broad reversal mechanisms remain unchanged when $K_2$ is included; below, we list the size-dependent differences in nucleation site and reversal trajectory, using the $K_2=0$ descriptions in Sec.~IV\,C\,2 of the main text as the baseline.
The nucleation of the sphere is identical with and without $K_2$, which is not surprising from the nearly unchanged \Hc{} results for the spheroids.
The three other spheroids also have very similar reversal processes when $K_2$ is included, and the small differences are listed here. In the localized curling regime, the prolate spheroid switches from nucleation at the top pole to nucleation in the midsection of the particle at 24 instead of \SI{25}{nm}.
For the \SI{1000}{nm} prolate spheroid without $K_2$, the nucleation site is very close to one pole for the uniform mesh and roughly halfway between the pole and the equator for the graded mesh. However, when $K_2$ is included for the graded mesh, the nucleation site is very close to one pole.
For the \SI{1000}{nm} rotated prolate spheroid with a graded mesh, $K_2$ induces a new nucleation site (near the equator) just after the first nucleation site (near one pole).
For the \SI{500}{nm} oblate spheroid with a graded mesh, there are two nearly simultaneous nucleation sites without $K_2$, but with $K_2$, only one nucleation site (at the equator) exists.

For non-ellipsoidal particles, despite the differences in \Hc{}, the nucleation processes are nearly identical with and without $K_2$ except for the differences listed here.
Without $K_2$, the rectangular prism changes from nucleating at the middle of an edge to a corner between 20 and \SI{30}{nm} and back to the middle of an edge between 75 and \SI{100}{nm}. With $K_2$, however, the \SI{30}{nm} rectangular prism is in a transitional stage, nucleating halfway between the middle of the edge and the corner, before shifting fully to the corner at \SI{40}{nm}. Additionally, the final transition from corner back to edge nucleation is delayed to a larger size, occurring between 100 and \SI{200}{nm}.
The cube changes from nucleating at the corner to the middle of an edge between 500 and \SI{700}{nm} without $K_2$, yet with $K_2$, nucleation still occurs at the corner at \SI{1000}{nm}.
The \SI{75}{nm} cube nucleates at one corner without $K_2$ but at two corners simultaneously with $K_2$ included.
Lastly, the flattened cylinder exhibits a localized curling mode where a central core through the middle and part of one rim are the last sections to reverse; this mode exists from 25 to \SI{30}{nm} without $K_2$ and from 25 to \SI{40}{nm} with $K_2$.

\subsection{Thermal Effects\label{sec:thermal}}                                      %

Here we expand on the fits of Sharrock's model (Eq.~2 of the main text) to the simulated $\Delta E(\Hext)$ curves for $K_2=0$ and on the \Vact{} estimates. As reported in the main text, Sharrock's model describes the \SI{5}{nm} energy barrier curves well over the entire field range, with $n$ close to the theoretical value of 2 for coherent rotation and $\alpha=\SI{0}{\degree}$.
As particle size increases and reversal becomes less coherent, Sharrock's model with a constant $n$ no longer provides an appropriate description of $\Delta E(\Hext)$ over the entire field range, consistent with Suess et al. \cite{suess2007reliability}.
For example, at \SI{20}{nm}, full-range fits yield $n\approx\qtyrange{4}{6}{}$ for most shapes, substantially larger than the typical $1.5\leq n\leq 2$ range.
However, when the fit is restricted to the upper half of the field range, $0.5\Hc\leq\Hext\leq\Hc$, Sharrock's model describes $\Delta E(\Hext)$ well, with fitted $n$ values generally within the $1.5\leq n\leq 2$ range reported elsewhere \cite{bance2015thermal,suess2011calculation,skomski2003nanomagnetics}. Since $\Hctherm>0.5\Hc$ for all particles of \SI{10}{nm} or larger, while the \SI{5}{nm} energy barrier curves are well described over the entire field range, Sharrock's model provides a useful local description of $\Delta E(\Hext)$ in the field range containing \Hctherm{}.

We showed in the main text that there is a persistent separation between \Hctherm{} and \Hc{} for the non-ellipsoidal particles over the size range \qtyrange{20}{50}{nm}. In this range, the particle volume $V$ increases by a factor of approximately 16, whereas the activation volume \Vact{} for two representative shapes, the rectangular prism and flattened cylinder, increases relatively weakly. The local-slope estimate of \Vact{} (Eq.~4 of the main text) gives an increase from 63 to \SI{81}{nm^3} for the rectangular prism (a factor of 1.3) and from 71 to \SI{99}{nm^3} for the flattened cylinder (a factor of 1.4). The magnetization-change estimate (Eq.~5 of the main text) gives increases from 60 to \SI{70}{nm^3} (a factor of 1.2) and from 56 to \SI{90}{nm^3} (a factor of 1.6), respectively. Although the two estimates differ quantitatively for some sizes, both show that \Vact{} grows far more slowly than the particle volume.

\section*{Appendix C: Coherent Rotation with Second Magnetocrystalline Anisotropy Constant $\mathbf{K_2}$}
\subsection*{2. Energy Landscape and Stoner-Wohlfarth Switching}

\begin{figure}[tbph]
    \includegraphics[width=0.48\textwidth]{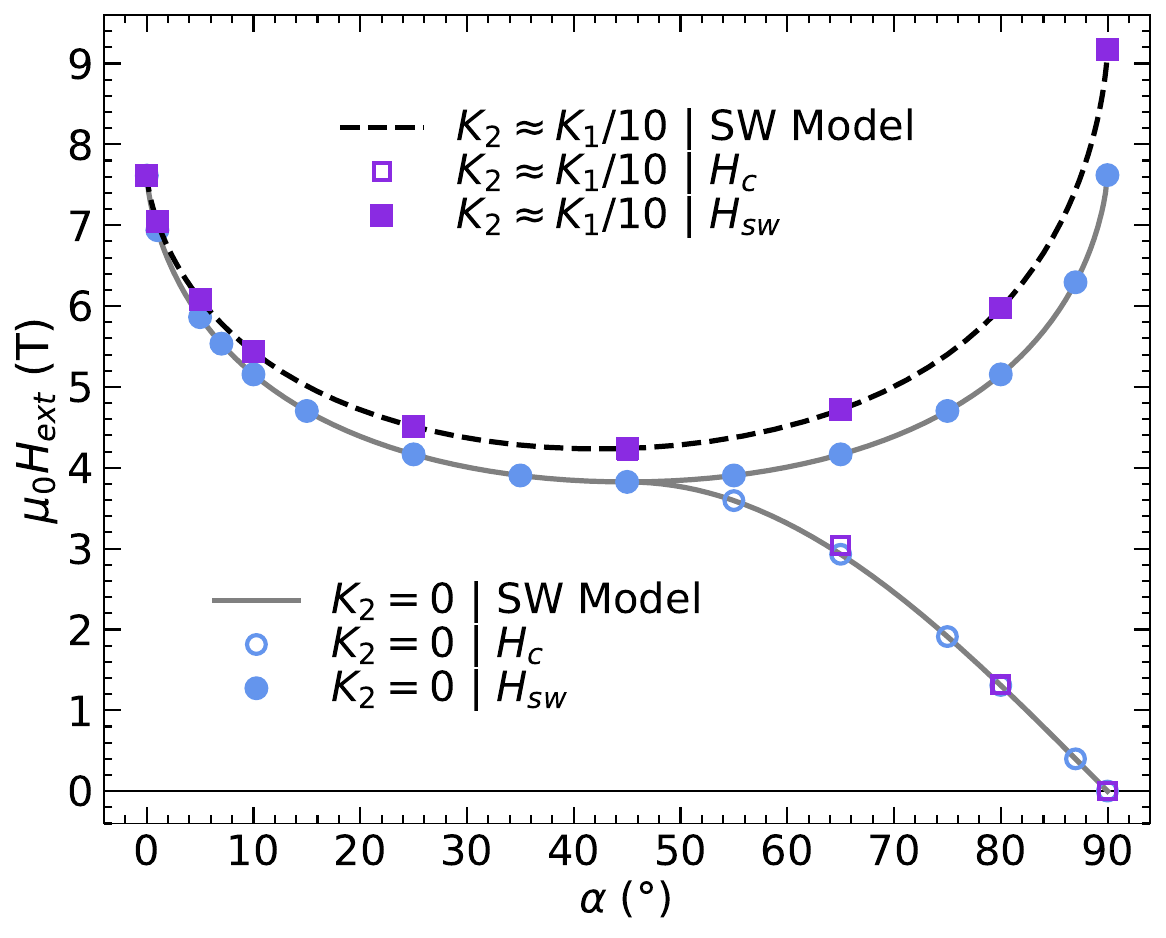}
    \caption{Switching field and coercive field of a \SI{5}{nm}-diameter, coherently rotating sphere with $K_1=\SI{4.9}{MJ/m^3}$ as a function of the angle $\alpha$ between the magnetic field and the easy axis, for $K_2=0$ and $K_2=\SI{0.5}{MJ/m^3}\approx K_1/10$. For $K_2=0$, the conventional Stoner-Wohlfarth switching field (Eq.~7 in the main text) and \Hc{} (Eq.~8 in the main text for $\alpha\geq\SI{45}{\degree}$) are plotted with a solid grey line; for $K_2=\SI{0.5}{MJ/m^3}$, the $K_2$-dependent Stoner-Wohlfarth switching field from Eq.~C14 in Appendix~C of the main text is plotted with a dashed black line. %
    }
    \label{supfig:K2-angle}
\end{figure}

This section supplements Appendix~C\,2 of the main text.
Figure~\ref{supfig:K2-angle} shows simulated \Hsw{} and \Hc{} for a coherently rotating \SI{5}{nm} sphere with $K_2=0$ and $K_2=\SI{0.5}{MJ/m^3}\approx K_1/10$ over the \qtyrange{0.01}{89.99}{\degree} field-angle range. The corresponding Stoner-Wohlfarth switching fields are also shown, together with the theoretical \Hc{} for $K_2=0$ from Eq.~8 of the main text for $\alpha\geq\SI{45}{\degree}$. For each $K_2$, \Hsw{} and \Hc{} are effectively equal at field angles below \SI{45}{\degree}; above \SI{45}{\degree}, \Hsw{} increases toward the hard-axis switching field while \Hc{} decreases toward zero. The simulations with $K_2=\SI{0.5}{MJ/m^3}$ show a small increase in \Hc{} relative to the $K_2=0$ case at large field angles.

\bibliography{refs.bib}